\documentclass[11pt]{article}
\usepackage[dvipsnames]{xcolor}
\definecolor{Gred}{RGB}{219, 50, 54}
\definecolor{Ggreen}{RGB}{60, 186, 84}
\definecolor{Gblue}{RGB}{72, 133, 237}
\definecolor{Gyellow}{RGB}{247, 178, 16}
\definecolor{ToCgreen}{RGB}{0, 128, 0}
\definecolor{myGold}{RGB}{231,141,20}
\definecolor{myBlue}{rgb}{0.19,0.41,.65}
\definecolor{myPurple}{RGB}{175,0,124}

\usepackage[margin=1in]{geometry}
\usepackage{amsmath}
\usepackage{amsthm}
\usepackage{amssymb}

\usepackage{braket}
\usepackage{mathtools}

\usepackage{enumitem}
\usepackage{bbm}
\usepackage{booktabs}
\usepackage{tabularray}
\usepackage{array}
\usepackage{multirow}
\usepackage{float}

\usepackage{dsfont}
\usepackage{color}
\usepackage{tikz}
\usepackage{turnstile}
\usepackage{comment}

\usepackage{bm}

\usepackage[T1]{fontenc}

\usepackage{times}
\AtBeginDocument{\DeclareFontShape{T1}{ptm}{m}{scit}{<->ssub*ptm/m/sc}{}}

\usepackage{setspace}
\usepackage[framemethod=TikZ]{mdframed}
\usepackage{multicol}
\usepackage[utf8]{inputenc}

\usepackage[scr=rsfs]{mathalpha}

\usepackage{upgreek}

\usepackage[linesnumbered,ruled,vlined]{algorithm2e}
\SetKwInput{KwInput}{Input}
\SetKwInput{KwOutput}{Output}
\SetKw{Return}{return}
\SetKw{Abort}{abort}
\SetKwFunction{HeterodynePreprocess}{HeterodynePreprocessing}
\SetAlgoNoEnd
\SetKwInput{Promise}{Promise}
\SetKwInput{KwRequire}{Require}
\SetKwInput{KwEnsure}{Ensure}
\SetKwProg{Fn}{Function}{:}{} 

\usepackage{authblk}

\usepackage[hyperfootnotes=false]{hyperref} 
\hypersetup{
      colorlinks=true,
  citecolor=ToCgreen,
  linkcolor=Sepia,
  filecolor=Gred,
  urlcolor=Gred
  }
\usepackage[capitalize]{cleveref}

\newcommand{\Tr}{\operatorname{Tr}}
\newcommand{\op}{\mathrm{op}}
\newcommand{\F}{\mathrm{F}}
\newcommand{\Dtr}{D_{\mathrm{tr}}}
\newcommand{\E}{\mathbb E}
\newcommand{\KL}{D_{\mathrm{KL}}}
\newcommand{\TV}{D_{\mathrm{TV}}}
\newcommand{\cN}{\mathcal N}
\newcommand{\JO}[1]{\mathcal J_{\Omega}\!\left(#1\right)}
\newcommand{\Id}{I}
\newcommand{\Sp}{\operatorname{Sp}}
\newcommand{\Oth}{\operatorname{O}}

\newcommand{\diag}{\operatorname{diag}}
\newcommand{\norm}[1]{\lVert #1 \rVert}
\newcommand{\Unif}{\operatorname{Unif}}
\newcommand{\argmin}{\operatorname*{arg\,min}}

\newcommand{\Sphere}{\mathbb{S}}
\newcommand{\floor}[1]{\left\lfloor #1 \right\rfloor}

\theoremstyle{plain}
\newtheorem{theorem}{Theorem}
\newtheorem{lemma}[theorem]{Lemma}
\newtheorem{proposition}[theorem]{Proposition}

\newtheorem{definition}[theorem]{Definition}

\theoremstyle{remark}
\newtheorem{remark}[theorem]{Remark}

\title{Heterodyne Is All You Need: Optimal and Robust\\ Single-Copy Non-Adaptive Gaussian State Learning}
\author[1, 2]{Bo-Syun Pan \thanks{\texttt{b12202041@ntu.edu.tw}}}
\author[2]{Zhihan Zhang \thanks{\texttt{zzhang10@caltech.edu}}}
\author[2]{Senrui Chen \thanks{\texttt{csenrui@gmail.com}}}
\author[2]{John Preskill \thanks{\texttt{preskill@caltech.edu}}}
\affil[1]{\small \textit{Department of Physics, National Taiwan University, Taipei 106319, Taiwan}}
\affil[2]{\small \textit{Institute for Quantum Information and Matter, Caltech, Pasadena, CA 91125, USA}}

\begin{document}
\maketitle

\begin{abstract}

Gaussian states are ubiquitous models of bosonic systems and central resources for quantum technologies, making their efficient characterization an important task. Non-adaptive Gaussian measurements simplify implementation by avoiding feedback, but their optimal sample complexity remains unresolved for multimode systems. Here we show that, for $n\geq 2$ modes, heterodyne detection achieves optimal sample complexity for three Gaussian state learning tasks among all single-copy, non-adaptive Gaussian measurements: pure-state tomography, mixed-state tomography, and learning the nearest pure state of a mixed Gaussian input. Surprisingly, for learning $n$-mode mixed Gaussian states with covariance $\norm{\Sigma}_{\mathrm{op}}\leq E$ to $\varepsilon$ trace-distance accuracy, the optimal number of copies transitions from $\widetilde{\Theta}(E/\varepsilon^{2})$ for $n=1$ to $\Theta(n^{3}E^{2}/\varepsilon^{2})$ for $n\geq2$; thus the energy dependence is linear only in the single-mode case.
Our protocols expand the toolkit of experimentally accessible methods for bosonic-state learning, while our lower bounds provide a benchmark for assessing the benefits of more demanding measurement schemes.
    
\end{abstract}
\newpage
\tableofcontents
\section{Introduction}

Bosonic (or continuous-variable) systems describe a wide range of physical degrees of freedom, from optical and microwave photons to phonons in mechanical resonators. A particularly important class of bosonic states is the family of \emph{Gaussian states}, whose Wigner functions are Gaussian. This family includes coherent, thermal, and squeezed states, which arise naturally from standard optical preparation procedures and quadratic dynamics, and serve as the building blocks of quantum information processing.
In quantum computation, Gaussian states serve as resources for Gaussian boson sampling \cite{Hamilton2017, Madsen2022} and measurement-based quantum computation \cite{Weedbrook2012a, Menicucci2006}.
In quantum communication, they support quantum key distribution \cite{Weedbrook2004, Grosshans2003, Jouguet2013}, teleportation and dense coding \cite{Braunstein1998, Braunstein2000, Weedbrook2012a}.
They also enhance quantum sensing, with applications in distributed sensing \cite{Guo2020} and gravitational-wave detection \cite{Tse2019, Ganapathy2023}.

Efficient characterization of these Gaussian resources is essential for validating their preparation while limiting experimental costs, particularly as the number of modes grows. This motivates the task of \emph{quantum state tomography}: reconstructing a classical description of an unknown state to a prescribed accuracy, typically measured in trace distance, from measurements on independently prepared copies. The minimum number of copies required is the \emph{sample complexity}. Recent work has substantially clarified the sample complexity of Gaussian state tomography, establishing near-optimal protocols whose sample complexity is nearly or entirely independent of the state's energy \cite{Bittel2026, Chen2026a, Chen2026b, Chen2026c}. These protocols, however, require joint operations across multiple copies, non-Gaussian measurements, or adaptive measurement choices based on earlier outcomes.

An experimentally accessible alternative is to use \emph{single-copy, non-adaptive Gaussian measurements}: each copy is measured separately using a Gaussian measurement, and all measurement settings are chosen before any data are collected. This class encompasses experimentally feasible homodyne and heterodyne measurements, whose definitions are provided in \cref{sec:preliminaries-main}. 
The optimal sample complexity within this measurement class remains incompletely understood, particularly for multimode systems. Heterodyne-based protocols achieve cubic dependence on the number of modes and quadratic dependence on energy \cite{Bittel2026}, while adding randomized homodyne measurements can reduce the energy dependence to nearly linear in the single-mode setting \cite{Chen2026a}. This single-mode advantage raises a central question: is the quadratic energy cost of heterodyne detection avoidable for unknown multimode state?

A second question concerns the role of purity. A purity promise can reduce the sample complexity of Gaussian state tomography under Gaussian measurements \cite{Chen2026a}, but exact purity is rarely available experimentally.
At the same time, recovering the full set of mixed-state parameters is often unnecessary if one only wishes to characterize the underlying pure resource.
This motivates an analogue of \emph{agnostic tomography}, studied extensively for qubit systems, in which one seeks an approximation within a specified state class even when the unknown state lies outside that class \cite{Grewal2026, Arulandu2026a, Chen2025b}.

In this work, we characterize the sample complexity of three learning tasks under single-copy, non-adaptive Gaussian measurements: mixed-state tomography, pure-state tomography, and \emph{nearest-pure-state learning}. The third task seeks the nearest pure state to an unknown Gaussian state, providing an agnostic alternative to pure-state tomography that accommodates thermal noise without requiring full mixed-state reconstruction. As summarized in \cref{tab:main_result}, we establish matching upper and lower bounds in all relevant parameters for all three tasks when $n\ge2$, and for pure-state tomography also when $n=1$. Our upper bounds are achieved by heterodyne measurements followed by a unified, computationally efficient classical procedure, with only the covariance reconstruction step depending on the learning task and purity promise. For general mixed states, the optimal energy dependence changes from nearly linear at $n=1$ to quadratic for every $n\ge2$. Thus, the single-mode homodyne advantage is exceptional: in the multimode regime, heterodyne detection already achieves the optimal sample complexity among all single-copy, non-adaptive Gaussian measurements.

\section{Preliminaries}
\label{sec:preliminaries-main}
We briefly review the background on bosonic Gaussian states and Gaussian measurements.
\paragraph{Bosonic system.} An $n$-mode bosonic system has Hilbert space $\mathcal{H} = L^2(\mathbb{R}^n)$ and $2n$ quadrature operators $\hat{R} = (\hat{x}_1, \ldots, \hat{x}_n,  \hat{p}_1, \ldots, \hat{p}_n)^\mathsf{T}$ satisfying the canonical commutation relations $[\hat{R}_j, \hat{R}_k] = i (\Omega_n)_{jk}$, where $\Omega_n = \begin{pmatrix} 0_n & I_n \\ -I_n & 0_n \end{pmatrix}$. The mean and covariance of a bosonic quantum state $\rho$ are defined by
\begin{align}
    \mu_i = \Tr[\hat{R}_i \rho ], \quad
    \Sigma_{ij} = \frac{1}{2}\Tr[\{\hat{R}_i, \hat{R}_j\} \rho] - \mu_i \mu_j.
\end{align}
\paragraph{Bosonic Gaussian state.}
A Gaussian state is a quantum state whose Wigner function is a Gaussian distribution. It is uniquely determined by its mean and covariance and is denoted by $\rho(\mu, \Sigma)$. A $2n\times 2n$ positive definite matrix $\Sigma$ is the covariance matrix of a Gaussian state if and only if $\Sigma + i \Omega_n/2 \succeq 0$. The state is pure if and only if $\Omega_n^\mathsf{T} \Sigma \Omega_n = \frac{1}{4}\Sigma^{-1}$. Familiar examples include coherent states, squeezed states, and thermal states.
\paragraph{Energy constraint.}
Throughout the paper, we assume that the unknown state $\rho$ obeys the energy constraint $\norm{\Sigma}_\op \leq E$, following \cite{Chen2026a}. This constraint leaves the displacement $\mu$ unrestricted. Physically, $\norm{\Sigma}_\op$ describes the largest quadrature variance attainable by applying a passive Gaussian transformation to $\rho(\mu, \Sigma)$. This quantity is large for highly squeezed or high-temperature states and small for states close to the vacuum. It also controls the maximal single-mode energy of a zero-mean Gaussian state $\rho(0, \Sigma)$. 

For comparison, several Gaussian tomography results constrain the expected total oscillator energy $\mathcal{E}(\rho)$ \cite{Bittel2025, Bittel2026, Chen2026b}. In our covariance convention,
\begin{equation}
    \mathcal{E}(\rho)\coloneq \frac12\Tr\left(\hat R^{\mathsf{T}}\hat R \rho\right)
=\frac{\operatorname{Tr}\Sigma+\|\mu\|_2^2}{2},
\qquad
\|\Sigma\|_{\op}
\le \operatorname{Tr}\Sigma
\le 2n\|\Sigma\|_{\op}.
\end{equation}
These relations connect our covariance constraint with conventional total-energy constraints.

\paragraph{Gaussian measurements.}
Performing a Gaussian measurement on $\rho(\mu, \Sigma)$ is equivalent to sampling from $\mathcal{N}(\mu, \Sigma + M)$, where $M$ is the seed covariance chosen by the experimenter, subject to $M + i \Omega_n/2 \succeq 0$. Two important examples are \textbf{heterodyne measurement} and \textbf{homodyne measurement}, whose seed covariances are given by
\begin{equation}
M_{\rm heterodyne} = \frac{1}{2}I_{2n}, \qquad M_{\rm homodyne} = \lim_{a \to \infty} \frac{1}{2}K\diag(a^{-1}I_n, a I_n)K^\mathsf{T}, \qquad K\in \Oth(2n) \cap \Sp(2n).
\end{equation}

\section{Results}

We consider two learning objectives for Gaussian states. The first is standard \emph{Gaussian state tomography}: given $N$ copies of an unknown Gaussian state $\rho$, output a classical description of an estimate $\widehat{\rho}$ satisfying $\Dtr(\rho,\widehat{\rho})\leq \varepsilon$ with probability at least $1-\delta$. We distinguish between arbitrary mixed Gaussian states and states for which $\rho$ is promised to be pure. As shown in \cref{tab:main_result}, the purity promise substantially reduces the sample complexity.

\begin{table}[t]
\centering
\caption{Sample complexity under $\norm{\Sigma}_{\op}\leq E$ at constant
trace-distance accuracy and success probability. Here $\Tilde{\Theta}$ suppresses logarithmic dependence in $E$.}
\label{tab:main_result}
\begin{tblr}{
  colspec={
    Q[wd=0.155\linewidth,c,m]
    Q[wd=0.225\linewidth,c,m]
    Q[wd=0.067\linewidth,c,m]
    Q[wd=0.233\linewidth,c,m]
    Q[wd=0.255\linewidth,c,m]
  },
  colsep=2pt,
  rowsep=3pt,
  vlines,
  hline{1,2,8}={0.4pt},
  hline{3,4}={2-5}{0.4pt},
  hline{5}={3-5}{0.4pt},
  hline{6,7}={1,3-4}{0.4pt},
}
\textbf{Task} & \textbf{Measurement class} & \textbf{$n$}
 & \textbf{Sample complexity} & \textbf{Protocol} \\
\SetCell[r=4]{c,m} Mixed-state tomography
 & Collective general POVM
 & $\geq 1$
 & $\Theta(n^2)$~\cite{Chen2026c}
 & Random purification; non-Gaussian POVM \\
 & Gaussian
 & $\geq 1$
 & $\widetilde{\Theta}(n^3)$~\cite{Bittel2026,Chen2026a, Chen2026b}
 & Adaptive unsqueezing + heterodyne \\
 & \SetCell[r=4]{c,m} Single-copy non-adaptive Gaussian
 & $1$
 & $\widetilde{\Theta}(E)$~\cite{Chen2026a}
 & Random homodyne + heterodyne \\
 & & $\geq 2$
 & $\Theta(n^3E^2)$~\textsuperscript{1}, 
    Thm.~\ref{thm:mixed-lowerbound-main},~\ref{thm:mixed-upperbound-main}
 & \SetCell[r=3]{c,m} Heterodyne \\
Nearest-pure-state learning & & $\geq 2$
 & $\Theta(n^2E^2)$, 
    Thm.~\ref{thm:nearest-lowerbound-main},~\ref{thm:nearest-upperbound-main}
 & \\
Pure-state tomography & & $\geq 1$
 & $\Theta(n^2E)$, 
    Thm.~\ref{thm:pure-lowerbound-main},~\ref{thm:pure-upperbound-main}
 & \\
\end{tblr}
\par\vspace{4pt}
\begin{minipage}{\linewidth}
\raggedright\scriptsize
\textsuperscript{1}\,An $O(n^3E^2)$ upper bound was established in
\cite{Bittel2026}. Our Theorem~\ref{thm:mixed-lowerbound-main} gives the matching lower bound and Theorem~\ref{thm:mixed-upperbound-main}
tightens the success-probability dependence under the specified
energy constraint $\norm{\Sigma}_{\op}\leq E$.
\end{minipage}
\end{table}
An exact purity promise, however, is often unrealistic in practice, since experimental states typically acquire thermal or other Gaussian noise. In such settings, full mixed-state tomography may be unnecessarily costly if the impurity itself is not of interest.

Motivated by this observation, we introduce a second learning objective: \emph{nearest-pure-state learning}. Given $N$ copies of a Gaussian state $\rho$, let $\rho_{\rm p}$ be the pure Gaussian state closest to $\rho$ in trace distance. The goal is to output a classical description of an estimate $\widehat{\rho}_{\rm p}$ satisfying $\Dtr(\rho_{\rm p},\widehat{\rho}_{\rm p})\leq \varepsilon$ with probability at least $1-\delta$. This provides a robust analogue of pure-state tomography: the input may contain unwanted impurity, while the learner recovers the underlying pure Gaussian component without reconstructing the full thermal spectrum.

Thus, ordered by increasing structural promise and decreasing sample complexity, we study:
\begin{enumerate}[label=(\roman*),leftmargin=2.2em]
  \item \emph{mixed-state tomography}, in which the entire Gaussian state is reconstructed without a purity promise;
  \item \emph{nearest-pure-state learning}, in which the input may be mixed but only its nearest pure state is required;
  \item \emph{pure-state tomography}, in which the input is promised to be pure and the entire state is reconstructed.
\end{enumerate}

Throughout this work, we restrict attention to single-copy, non-adaptive Gaussian measurements: each copy is measured individually, and all measurement settings are fixed in advance and do not depend on previous measurement outcomes. Within this measurement model, we completely characterize the sample complexity of the three tasks above for $n\geq 2$. As summarized in \cref{tab:main_result}, we obtain matching upper and lower bounds for learning mixed Gaussian states, learning pure Gaussian states, and learning the nearest pure Gaussian state of a noisy input.

Moreover, all upper bounds are achieved using heterodyne measurements and computationally efficient classical post-processing. In particular, the nearest-pure-state learning protocol provides a robust and
sample-optimal estimator of an underlying pure Gaussian state in the presence of thermal noise. These results therefore establish optimal, robust, and computationally efficient Gaussian state tomography within the class of single-copy non-adaptive Gaussian measurements.

\subsection{Lower bounds}
\label{sec:main-lowerbound}
We establish lower bounds for single-copy non-adaptive Gaussian state
tomography by turning state learning into a classical communication
problem. The idea is to encode messages in states that accurate
tomography can distinguish, but whose outcomes under the allowed
measurements reveal little information. Fano's and Le Cam's
methods~\cite{Yu1997} then translate this limitation into a lower bound
on the number of copies.

\paragraph{Fano's and Le Cam's methods.}
We construct a family of $L$ admissible zero-mean Gaussian states
$\rho_{\alpha,F} = \rho(0, \Sigma_{\alpha, F})$, where $\alpha$ labels the message and $F$ specifies
a shared random squeezing frame, held fixed across all copies.
For every frame, distinct states are more than $2\varepsilon$ apart
in trace distance. Let $p_{\alpha, F}^{M}$ denote the measurement outcome distribution of applying Gaussian measurement $M$ on $\rho_{\alpha, F}$. Define 
\begin{equation}
    \kappa = \sup_{M}\max_{\alpha\neq\beta}\E_F D_\mathrm{KL}(p_{\alpha,F}^M\|p_{\beta,F}^M).
\end{equation}
where $\kappa$ may depend on $n, \varepsilon$ and $E$.

We can then construct a lower bound in terms of $L$ and $\kappa$ by considering the following communication problem: 
Alice encodes a message
in one of the states $\rho_{\alpha, F}$ and sends $N$ copies to Bob. She reveals the
squeezing frame $F$ only after he has completed all measurements.
An estimate accurate to trace distance $\varepsilon$ then lets Bob
identify the message by selecting the nearest state in the family.
Successful tomography therefore implies successful communication.

The hidden squeezing frame is central to the construction.
A non-adaptive protocol must choose its measurements before seeing
any outcomes, so it cannot use early data to align later measurements
with that frame. The averaged single-copy KL bound therefore adds over
all $N$ measurements, limiting the information available for
decoding to $N\kappa$. Fano's inequality requires mutual information
of order $\log L$ to recover a uniformly chosen message.
Le Cam's two-point method, together with the Bretagnolle--Huber
inequality, gives the further requirement of order $\log(1/\delta)$
for decoding with failure probability $\delta$. Combining these
requirements gives, up to numerical constants and for sufficiently small $\delta$,
\begin{equation}
N\gtrsim
\frac{\log L+\log(1/\delta)}{\kappa(n,\varepsilon,E)}.
\label{eq:main-lb-sample-complexity}
\end{equation}
See \cref{sec:lowerbound-method} for the full proof.

\paragraph{Fisher information and measurement sensitivity.}
The remaining task is to construct such a family and control
$\kappa$. 
Let $\Sigma_F$ denote the common reference covariance of the family, which depends on the random frame $F$ but is independent of the message label $\alpha$.
Each state has covariance
$\Sigma_{\alpha,F}=\Sigma_F+\Delta_{\alpha,F}$,
yielding measurement outcomes
$p_{\alpha,F}^M=\mathcal N(0,C_{\alpha,F})$, where
$C_{\alpha,F}=\Sigma_{\alpha,F}+M$ and $C_F=\Sigma_F+M$.
For sufficiently small perturbations,
\begin{equation}
\KL\!\left(p_{\alpha,F}^M\,\middle\|\,p_{\beta,F}^M\right)
\approx \frac14\norm{C_F^{-1/2}(\Delta_{\alpha,F}-\Delta_{\beta,F})C_F^{-1/2}}_\F^2.
\end{equation}
The final expression, equal to half the classical Fisher information quadratic form, quantifies the distinguishability of covariance perturbations relative to $C_F$. Bounding it uniformly over measurement seeds $M$, with finite-perturbation corrections, controls $\kappa$.
 
This provides a metrological interpretation of the construction: the states encode changes that are appreciable in trace distance but carry little Fisher information for measurements chosen independently of the squeezing frame.

\begin{figure}
    \centering
    \includegraphics[width=0.7\linewidth]{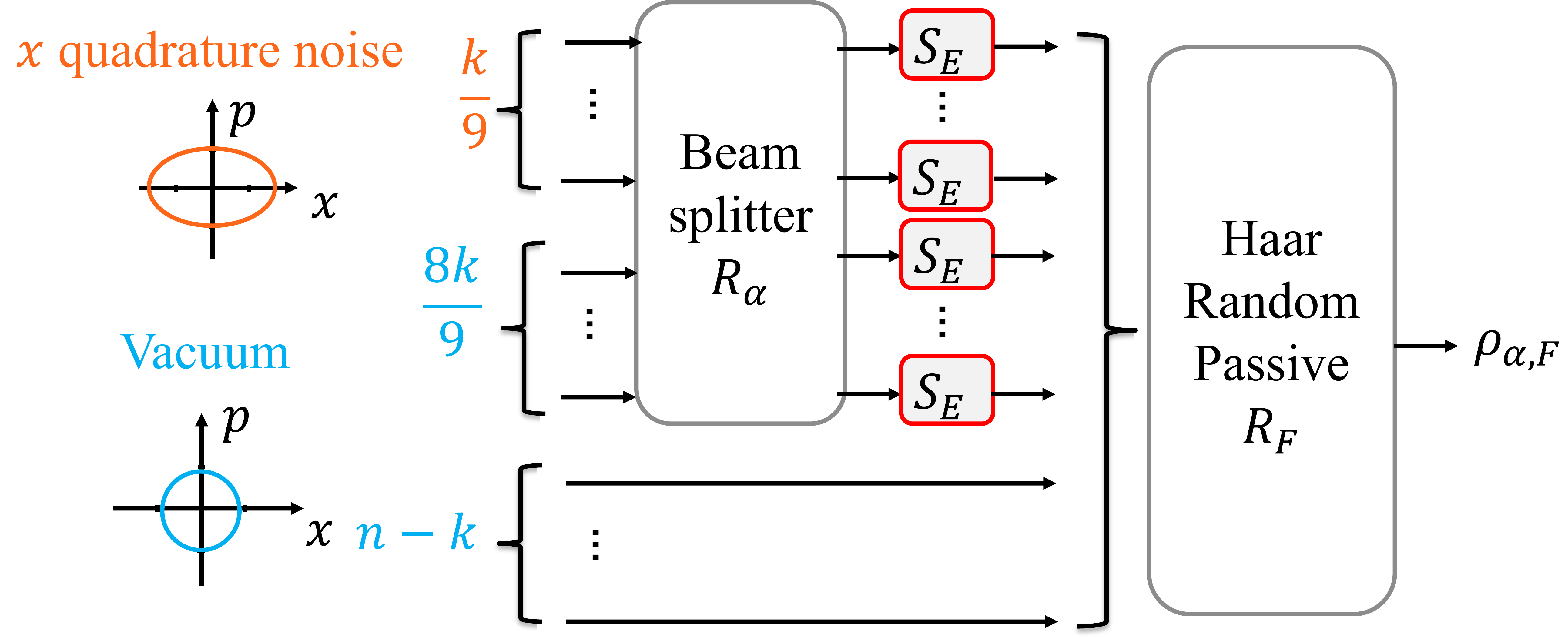}
    \caption{Schematic of the hard family construction for
\cref{thm:mixed-lowerbound-main} for the case $n\geq 14$. Weak quadrature noise is added to $\floor{k/9}$ of the $k$ signal modes, followed by label-dependent beam-splitter transformations $R_\alpha$ generating $L=2^{\Omega(n^2)}$ states. The signal modes are then squeezed subject to $\norm{\Sigma}_\op\leq E$. A common Haar-random passive rotation $R_F$ hides the squeezed quadratures, whose directions form the squeezing frame $F=R_F[e_1,\ldots,e_k]$, with $e_i$ denoting the $x$-quadrature basis vectors.}
    \label{fig:mixed-lowerbound-schematic}
\end{figure}

\paragraph{Lower bound results.} Applying this framework, we first obtain lower bounds for mixed-state tomography, which reconstructs an arbitrary Gaussian state without a purity promise. We construct a family of highly squeezed states that vary only within their squeezed quadrature subspace, while the anti-squeezed quadratures remain unchanged.
\begin{theorem}[Mixed-state tomography lower bound]
\label{thm:mixed-lowerbound-main}
    For $n\geq 2$, $E\geq 1$, $\delta \in (0, \frac{1}{3}]$ and $\varepsilon \in (0, \varepsilon_0]$ for universal constant $\varepsilon_0$, any protocol using single-copy non-adaptive Gaussian measurements that learns every $n$-mode zero-mean Gaussian state $\rho(0,\Sigma)$ satisfying $\norm{\Sigma}_\op\leq E$ to trace-distance precision $\varepsilon$, with probability at least $1-\delta$, requires
    \begin{equation}
    N=\Omega\!\left(\frac{nE^2}{\varepsilon^2}\left(n^2+\log\frac{1}{\delta}\right)\right)
    \end{equation} copies. For $n\geq 5$, this lower bound holds even under the additional promise that $1-\Tr(\rho^2)=O(\varepsilon)$.
\end{theorem}
\begin{proof}[Proof sketch]
    We extend the single-mode construction of~\cite[Theorem S12]{Chen2026a}. A schematic of our construction is illustrated in \cref{fig:mixed-lowerbound-schematic}. For $n\geq 14$, we start with $n$ vacuum modes, add weak quadrature noise to $\floor{k/9}$ of the $k=\lfloor 9n/14\rfloor$ signal modes, and apply distinct beam-splitter transformations on these modes to construct a family of $L=2^{\Omega(n^2)}$ states with pairwise trace distance greater than $2\varepsilon$. For $5\leq n<14$, we instead take $k=\lfloor n/5\rfloor$ and use two noise levels to construct a two-point family.
    
    In both cases, we uniformly squeeze the signal modes, placing the encoded information in highly squeezed quadratures while maintaining $\norm{\Sigma}_\op\leq E$. A common Haar-random passive rotation then hides these quadratures while preserving both trace distance separation and energy constraint. Both constructions satisfy $1-\Tr(\rho^2)=O(\varepsilon)$ and admit a seed-uniform bound on the rotation-averaged pairwise KL divergence, $\kappa=O(\varepsilon^2/(nE^2))$.
    Applying \cref{eq:main-lb-sample-complexity} yields the claimed lower bound for $n\geq 5$.
    
    For $2\leq n<5$, we use one squeezed signal mode and replace the vacuum ancillas by thermal modes with covariance of order $E$. Two quadrature-noise levels give states separated by more than $2\varepsilon$, with $\kappa=O(\varepsilon^2/E^2)$. The two-point bound yields $N=\Omega(E^2\log(1/\delta)/\varepsilon^2)$, which implies the claimed scaling since $n$ is bounded.
    See \cref{sec:mixed-lowerbound} for details.
\end{proof}

\Cref{thm:mixed-lowerbound-main} has two notable implications. First, it establishes a fundamental separation between single-mode and multimode Gaussian state tomography. Randomized homodyne measurements supplemented by heterodyne data achieve nearly optimal sample complexity $N = \tilde{\Theta}(E/\varepsilon^2)$ for learning a single-mode Gaussian state~\cite{Chen2026a}, whereas \cref{thm:mixed-lowerbound-main} gives a lower bound of $N = \Omega(n^3E^2/\varepsilon^2)$ for every $n\ge2$. Heterodyne measurements attain the optimal dependence on $n, E$ and $\varepsilon$~\cite{Bittel2026}. Consequently, adding even a second mode changes the optimal energy exponent, which makes the quadratic cost of heterodyne tomography unavoidable throughout the allowed measurement class. Second, the lower bound applies even to nearly pure states when $n\geq 5$. Combined with Theorem~\ref{thm:pure-lowerbound-main}, this implies that an impurity of order $\varepsilon$ can already change the optimal energy dependence from linear to quadratic.

The separation between single-mode and multimode tomography reflects two competing demands: resolving small changes in squeezed variances against measurement noise and aligning measurements with the quadratures that carry the signal. Heterodyne records all phase-space directions but adds vacuum noise, whereas homodyne avoids this added noise along the measured quadrature. For a single mode with quadrature variances of order $E^{-1}$ and $E$, random homodyne samples an informative angular window of width $\Theta(E^{-1})$ with probability $\Theta(E^{-1})$, enabling nearly linear energy dependence \cite[Appendix E.2]{Chen2026a}. By contrast, in our multimode construction, we hide the squeezed signal directions by passively mixing the signal modes with ancillary modes. Thermalized ancillary modes obscure the signal for $2\le n<5$, while ancillary vacuum modes suffice for $n\ge5$, allowing the obstruction to persist even for nearly pure inputs. Our covariance bounds limit the sensitivity averaged over the hidden frame uniformly over Gaussian measurement seeds, preventing any single-copy nonadaptive Gaussian protocol from improving the quadratic energy dependence of heterodyne measurement. Adaptivity can alleviate this obstruction by using earlier outcomes to guide subsequent measurements toward the informative quadratures.

Next, using a construction similar to that in \cref{thm:mixed-lowerbound-main}, we obtain lower bounds for learning the nearest pure state of an arbitrary Gaussian state. This task provides a robust analogue of pure-state tomography: it allows mixed inputs while reducing sample complexity by discarding information about the thermal spectrum.
\begin{theorem}[Nearest-pure-state learning lower bound]
\label{thm:nearest-lowerbound-main}
    For $n\geq 2$,  $E\geq 1$, $\delta \in (0, \frac{1}{3}]$ and $\varepsilon \in (0, \varepsilon_0]$ for universal constant $\varepsilon_0$, any protocol using single-copy non-adaptive Gaussian measurements that learns the nearest pure state of every $n$-mode zero-mean Gaussian state $\rho(0,\Sigma)$ satisfying $\norm{\Sigma}_\op\leq E$ to trace-distance precision $\varepsilon$, with probability at least $1-\delta$, requires
    \begin{equation}
    N=\Omega\!\left(\frac{E^2}{\varepsilon^2}\left(n^2+\log\frac{1}{\delta}\right)\right)
    \end{equation} 
    copies. For $n\geq 5$, this lower bound holds even under the additional promise that $1-\Tr(\rho^2)=O(\sqrt{n}\varepsilon)$.
\end{theorem}
\begin{proof}[Proof sketch]
    For $n\geq 14$ and $5\leq n< 14$, we use the same constructions as in
\cref{thm:mixed-lowerbound-main}, with the perturbation strength adjusted to separate the nearest pure states. Noise added only to the squeezed quadratures changes the balance between conjugate quadrature variances and hence the squeezing of the nearest pure state. Increasing the noise strength separates these targets by more than $2\varepsilon$ in trace distance while retaining a family of size $L=2^{\Omega(n^2)}$ within the covariance bound. At this perturbation scale, the uniform averaged KL bound increases to $\kappa=O(\varepsilon^2/E^2)$, while the purity promise relaxes to $1 - \Tr(\rho^2) = O(\sqrt{n}\varepsilon)$.

The decoding argument now uses separation between the nearest pure states, whereas the KL bound still concerns measurements on the mixed input states. Substituting these estimates into \cref{eq:main-lb-sample-complexity} gives the claimed sample complexity bound. For $2\leq n<5$, the corresponding two-point construction with thermal ancillary modes gives the result, with the noise strength again chosen to separate the nearest pure targets. See \cref{sec:nearest-lowerbound} for the full proof.
\end{proof}

\Cref{thm:nearest-lowerbound-main} shows that discarding information about unwanted impurity removes one factor of $n$ from the sample complexity but preserves the $E^2$ dependence. The bound holds even under a small-impurity promise when $n\geq 5$, although this promise is weaker than that in \cref{thm:mixed-lowerbound-main}. Thus, the lower bound remains relevant when nearest-pure-state learning is used as a robust analogue of pure-state tomography for inputs that are already close to pure.

Finally, we consider pure-state tomography. Because the purity promise ties conjugate quadratures together, we cannot vary the highly squeezed subspace without changing its anti-squeezed conjugate subspace. We therefore construct a hard family by varying the orientation of the squeezed subspace, resulting in a different energy dependence from that in \cref{thm:mixed-lowerbound-main} and \cref{thm:nearest-lowerbound-main}.
\begin{theorem}[Pure-state tomography lower bound]
\label{thm:pure-lowerbound-main}
    For $n\geq 1$,  $E\geq 1$, $\delta \in (0, \frac{1}{3}]$ and $\varepsilon \in (0, \varepsilon_0]$ for universal constant $\varepsilon_0$,  any protocol using single-copy non-adaptive Gaussian measurements that learns every $n$-mode pure, zero-mean Gaussian state $\rho(0,\Sigma)$ satisfying $\norm{\Sigma}_\op\leq E$ to trace-distance precision $\varepsilon$, with probability at least $1-\delta$, requires
    \begin{equation}
    N=\Omega\!\left(\frac{E}{\varepsilon^2}\left(n^2+\log\frac{1}{\delta}\right)\right)
    \end{equation}
    copies.
\end{theorem}
\begin{proof}[Proof sketch]
    We encode the message through small rotations of the squeezing axes. Begin with a product of $n$ identical pure squeezed states. In a chosen mode basis, divide the modes into two groups of comparable size and apply phase shifts of equal magnitude and opposite sign to the two groups. Varying the mode basis in which these shifts are applied produces a family of size $L=2^{\Omega(n^2)}$. We choose the phase-shift magnitude so that distinct states have trace distance greater than $2\varepsilon$. These passive operations preserve purity and the covariance bound.
    
    Finally, a common Haar-random passive rotation hides the squeezing frame without changing the pairwise separation. The pairwise KL divergence, averaged over this rotation, is bounded uniformly over Gaussian measurement seeds by $\kappa=O(\varepsilon^2/E)$. Together with the packing size, this yields the stated lower bound through \cref{eq:main-lb-sample-complexity}. See \cref{sec:pure-lowerbound} for the full proof.
\end{proof}

\subsection{Upper bounds}

We now present non-adaptive heterodyne protocols whose sample complexities match the lower bounds established in \cref{sec:main-lowerbound}. Although the three learning tasks have different targets, all of them can be solved optimally using heterodyne measurements alone for $n\geq 2$.

The protocols share the preprocessing routine in \cref{alg:preprocessing}. Heterodyne measurement of an unknown Gaussian state $\rho(\mu,\Sigma)$ produces samples from the classical Gaussian distribution
$\mathcal{N}\bigl(\mu,C\bigr)$, where $C = \Sigma +I_{2n}/2$.
From $N$ independent outcomes, \cref{alg:preprocessing} computes the empirical mean $\widehat\mu$ and covariance $\widehat C$. Thus, the statistical front end is identical for all three tasks: each begins by estimating the first two moments of a classical Gaussian distribution.

The protocols differ only in the deterministic reconstruction applied to $\widehat C$. In the order presented below, these reconstruction maps exploit progressively stronger purity structure.

\begin{algorithm}[hbtp]
\DontPrintSemicolon
\caption{Common heterodyne preprocessing}\label{alg:preprocessing}
\KwInput{\(N\) copies of an unknown \(n\)-mode Gaussian state.}
\KwOutput{The empirical displacement \(\widehat\mu\) and heterodyne
covariance \(\widehat C\).}
\For{\(j\gets1\) \KwTo \(N\)}{
  Heterodyne copy \(j\) and record \(R_j\in\mathbb{R}^{2n}\).\;
}
Form
\begin{equation}
  \widehat\mu=\frac1N\sum_{j=1}^{N}R_j,\qquad
  \widehat C=\frac1{N-1}\sum_{j=1}^{N}
  (R_j-\widehat\mu)(R_j-\widehat\mu)^\mathsf{T} .
\end{equation}
\Return \((\widehat\mu,\widehat C)\).\;
\end{algorithm}

\subsubsection{Mixed-state tomography}\label{subsec:mixed}
For full tomography, the natural deconvolved estimator is
$\widetilde{\Sigma}\coloneqq \widehat C-I_{2n}/2$. Because of finite-sample fluctuations, however, $\widetilde{\Sigma}$ need not satisfy the uncertainty relation, particularly when the true covariance lies near the boundary of the physical set, as occurs for nearly pure states. The heterodyne protocol proposed in \cite[Algorithm~1]{Bittel2026} enforces physicality by uniformly rescaling the empirical heterodyne covariance before subtracting the vacuum contribution. Direct application of that procedure gives a sample complexity of $O\left(\frac{nE^2}{\varepsilon^2}(n^2 + n\log(1/\delta))\right)$, matching the dependence on $E$ and $\varepsilon$ in our lower bound in \cref{thm:mixed-lowerbound-main}, but with an additional factor of $n$ in the $\log(1/\delta)$ term.

We obtain \cref{alg:mixed} by modifying the covariance reconstruction step, restoring physicality by clipping the symplectic spectrum of $\widetilde{\Sigma}$. Whenever $\widetilde{\Sigma}\succ0$, the algorithm computes a Williamson decomposition and replaces each symplectic eigenvalue below $1/2$ by $1/2$. This modification affects only the empirically unphysical part of the thermal spectrum and produces a valid covariance matrix by construction. If $\widetilde{\Sigma}$ is not positive definite, the algorithm declares failure. The abort event is contained in the overall failure event, which occurs with probability at most $\delta$.

\begin{algorithm}[hbtp]
\DontPrintSemicolon
\caption{Non-adaptive heterodyne tomography for a mixed Gaussian state}
\label{alg:mixed}
\KwInput{\(N\) copies of an unknown \(n\)-mode Gaussian state.}
\KwOutput{An estimate of the full state, or a declared failure.}
\((\widehat\mu,\widehat C)\gets\)
\HeterodynePreprocess{\(N\)}.\;
\(\widetilde{\Sigma}\gets\widehat C-I_{2n}/2\).\;
\If{\(\widetilde{\Sigma}\not\succ0\)}{
  \Abort with the message \emph{$\widetilde{\Sigma}$ is not
  positive definite}.\;
}
Compute a Williamson decomposition $\widetilde{\Sigma}=S\operatorname{diag}(\nu_1,\ldots,\nu_n,\nu_1,\ldots,\nu_n)S^\mathsf{T}$.

\For{\(i\gets1\) \KwTo \(n\)}{
  \(\nu_i\gets\max\{\nu_i,1/2\}\).\;
}
$\widehat\Sigma
  \gets S\operatorname{diag}
  (\nu_1,\ldots,\nu_n,\nu_1,\ldots,\nu_n)S^\mathsf{T}$.
  
\Return the Gaussian state
\(\widehat\rho
=\rho(\widehat\mu,\widehat\Sigma)\).\;
\end{algorithm}
This protocol provides the following sample complexity guarantee for learning general Gaussian states:
\begin{theorem}[Mixed-state tomography upper bound]
\label{thm:mixed-upperbound-main}
For an $n$-mode Gaussian state \(\rho(\mu,\Sigma)\) satisfying $\norm{\Sigma}_\op\leq E$, let
$\varepsilon, \delta\in (0, 1)$. Then \cref{alg:mixed} learns $\rho$ to trace-distance precision $\varepsilon$ with probability at least $1 - \delta$, using
\begin{equation}N=O\!\left(
    \frac{nE^2}{\varepsilon^2}
    (n^2+\log(1/\delta))\right)\end{equation} 
samples of $\rho$.
\end{theorem}
See \cref{sec:mixed-upperbound} for the full proof. Together with \cref{thm:mixed-lowerbound-main}, this establishes that our protocol is sample-optimal for $n\geq 2$ under the promise $\norm{\Sigma}_\op\leq E$, in all parameters $n, E, \varepsilon$ and $\delta$.

\subsubsection{Nearest-pure-state learning}\label{subsec:nearest}
We next identify the pure state closest in trace distance to a given Gaussian state. Let
$\Sigma=SD S^\mathsf{T}$ be a Williamson decomposition. The nearest pure state is
\begin{equation}\label{eq:nearest-covariance}
\rho_{\mathrm p}=\rho(\mu,\Sigma_{\mathrm p}),
\qquad
\Sigma_{\mathrm p}=\frac12SS^\mathsf{T}.
\end{equation}
Indeed, in the Williamson frame the original state is a product of thermal states, whose principal eigenstate is the vacuum. Applying the displacement and Gaussian unitary associated with $\mu$ and $S$ therefore gives the nearest pure state in the original frame. Equivalently, this construction replaces every thermal symplectic eigenvalue by its vacuum value $1/2$ while preserving the displacement and symplectic frame.

For $A,B\succ0$, let
$A\#B\coloneqq A^{1/2}\bigl(A^{-1/2}BA^{-1/2}\bigr)^{1/2}A^{1/2}$
denote the matrix geometric mean. The covariance $\Sigma_{\mathrm p}$ admits the geometric-mean representation used in \cref{alg:nearest}; this representation removes the thermal symplectic eigenvalues without requiring an explicit Williamson decomposition. The characterization of the nearest pure state and the geometric-mean identity are proved in \cref{lem:principle_eigenstate_gaussian} and \cref{prop:principal-factor}.

\Cref{alg:nearest} applies this map to the deconvolved estimator $\widetilde{\Sigma}$. On the event $\widetilde{\Sigma}\succ0$, its output is automatically a pure covariance. Otherwise, the algorithm declares failure, as in the mixed-state protocol. As in \cref{alg:mixed}, abortion events and excessive reconstruction error are contained in the overall failure event, which occurs with probability at most $\delta$.

\begin{algorithm}[hbtp]
\DontPrintSemicolon
\caption{Non-adaptive heterodyne learning of the nearest pure Gaussian state}
\label{alg:nearest}
\KwInput{\(N\) copies of an unknown \(n\)-mode Gaussian state.}
\KwOutput{An estimate of its nearest pure state, or a declared failure.}
\((\widehat\mu,\widehat C)\gets\)
\HeterodynePreprocess{\(N\)}.\;
\(\widetilde{\Sigma}\gets\widehat C-I_{2n}/2\).\;
\If{\(\widetilde{\Sigma}\not\succ0\)}{
  \Abort with the message \emph{$\widetilde{\Sigma}$ is not
  positive definite}.\;
}
$\widehat\Sigma_{\mathrm p}
  \gets\frac12\bigl(\widetilde{\Sigma}\#(\Omega_n^\mathsf{T}\widetilde{\Sigma}\Omega_n)^{-1}\bigr).$ \;
  
\Return the pure Gaussian state
\(\widehat\rho_{\mathrm p}
=\rho(\widehat\mu,\widehat\Sigma_{\mathrm p})\).\;
\end{algorithm}
This protocol provides the following sample complexity guarantee for learning the nearest pure state of a general Gaussian state:
\begin{theorem}[Nearest-pure-state learning upper bound]
\label{thm:nearest-upperbound-main}
For an $n$-mode Gaussian state \(\rho(\mu,\Sigma)\) satisfying $\norm{\Sigma}_\op\leq E$, let
$\varepsilon, \delta\in (0, 1)$. Then \cref{alg:nearest} learns its nearest pure state $\rho_{\rm p}$ for target accuracy $\varepsilon$, attaining trace-distance precision $\varepsilon$ with probability at least $1 - \delta$, using
\begin{equation}N=O\!\left(
    \frac{E^2}{\varepsilon^2}
    (n^2+\log(1/\delta))\right)
    \end{equation} samples of $\rho$.
\end{theorem}
See \cref{sec:nearest-upperbound} for the full proof. The upper bound applies to all $n\ge1$, while \cref{thm:nearest-lowerbound-main} establishes the sample optimality of this protocol only for $n\ge2$. The protocol requires no purity promise: it learns the nearest pure state of any Gaussian state with the same sample complexity scaling, even when the input is highly mixed. Furthermore, \cref{thm:nearest-lowerbound-main} shows that for $n\geq 5$, nearest-pure-state learning requires $\Omega\left(\frac{E^2}{\varepsilon^2}(n^2 + \log(1/\delta))\right)$ samples even under the near-purity promise $1 - \Tr(\rho^2) = O(\sqrt{n}\varepsilon)$. Thus, for sufficiently large systems, the protocol has the same minimax sample complexity across a wide range of input purities.
\subsubsection{Pure-state tomography}\label{subsec:pure}

For pure-state tomography, the purity constraint allows the covariance to be reconstructed from only one of its symplectic components. Define the symplectically odd projection
$P_-(A)\coloneqq \frac12\bigl(A-\Omega_n^\mathsf{T}A\Omega_n\bigr).$
Because the heterodyne vacuum noise is invariant under conjugation by $\Omega_n$, this projection annihilates it, giving $P_-(C)=P_-(\Sigma)$. Moreover, for a pure covariance, $\Omega_n^\mathsf{T}\Sigma\Omega_n=\frac14\Sigma^{-1}$, so the odd component $P_-(\Sigma)$ uniquely determines $\Sigma$.

\Cref{alg:pure} therefore first extracts the empirical odd component $P_-(\widehat C)$, which cancels the additive vacuum covariance, and then applies the corresponding closed-form inverse map to reconstruct $\widehat{\Sigma}$. Unlike the mixed-state and nearest-pure-state procedures, this reconstruction is defined for every empirical covariance and always returns a positive pure covariance. Consequently, no abort branch or separate physicality correction is required.

The pure-state protocol is also closely related to maximum-likelihood estimation. Maximizing the heterodyne likelihood over the family of pure Gaussian states yields the same closed-form reconstruction as \cref{alg:pure}, with the unbiased sample covariance $\widehat C$ replaced by the maximum-likelihood empirical covariance, whose normalization is $1/N$ rather than $1/(N-1)$.

\begin{algorithm}[hbtp]
\DontPrintSemicolon
\caption{Non-adaptive heterodyne tomography for a pure Gaussian state}
\label{alg:pure}
\KwInput{\(N\) copies of an unknown pure \(n\)-mode Gaussian state.}
\KwOutput{An estimate of the full state.}
\((\widehat\mu,\widehat C)\gets\)
\HeterodynePreprocess{\(N\)}.\;
$\widehat{C}_- \gets \frac12\bigl(\widehat C-\Omega_n^\mathsf{T}\widehat C\Omega_n\bigr)$.\;
$\widehat\Sigma \gets \widehat{C}_- +\frac12\sqrt{I_{2n}+4\widehat{C}_-^2}$.\;
\Return the pure Gaussian state
\(\widehat\rho
=\rho(\widehat\mu,\widehat\Sigma)\).\;
\end{algorithm}

\Cref{alg:pure} provides the following sample complexity guarantee for learning pure Gaussian states:
\begin{theorem}[Pure-state tomography upper bound]
\label{thm:pure-upperbound-main}
For an $n$-mode pure Gaussian state \(\rho(\mu,\Sigma)\) satisfying $\norm{\Sigma}_\op\leq E$, let
$\varepsilon, \delta\in (0, 1)$. Then \cref{alg:pure} learns $\rho$ to trace distance precision $\varepsilon$ with probability at least $1 - \delta$, using
\begin{equation}N=O\!\left(
    \frac{E}{\varepsilon^2}
    (n^2+\log(1/\delta))\right)\end{equation} 
    samples of $\rho$.
\end{theorem}
See \cref{sec:pure-upperbound} for the full proof. Together with \cref{thm:pure-lowerbound-main}, this establishes that the protocol is optimal for learning pure Gaussian states under the promise $\norm{\Sigma}_\op\leq E$. It uses the fewest samples of the three protocols, with an $O(E)$ advantage. This analysis assumes exact purity, which is uncommon in practice. We therefore examine robustness when the input state $\rho$ is close to its nearest pure state $\rho_{\rm p}$ through the following theorem, which bounds the distance between the estimate returned by \cref{alg:pure} and $\rho_{\rm p}$.
\begin{theorem}[Near-pure robustness of the pure estimator]
\label{thm:near-pure-robustness-upperbound-main}
Consider an input state $\rho(\mu, \Sigma)$ with nearest pure state $\rho_{\rm p}$, satisfying the promises $\norm{\Sigma}_{\op}\leq E$ and $\Dtr(\rho, \rho_{\rm p}) \leq \zeta$. For sufficiently small $\zeta$, \cref{alg:pure} estimates $\rho_{\rm p}$ to trace-distance precision $c\zeta+\varepsilon$ for a universal constant $c$, with probability at least $1-\delta$, using
\begin{equation}N = O\left(\frac{E}{\varepsilon^2}(n^2 + \log(1/\delta))\right)\end{equation} samples. Consequently, under the promise $\zeta\leq b\varepsilon$ for a universal constant $b$, with probability at least $1 - \delta$, the same sample complexity gives $\Dtr(\rho_{\mathrm{p}}, \widehat{\rho})\leq \varepsilon$ if $b < c^{-1}$, and $\Dtr(\rho, \widehat{\rho})\leq \varepsilon$ if $b < (1 + c)^{-1}$.
\end{theorem}
See \cref{sec:near-pure} for the full proof. The theorem extends the utility of the pure-state protocol beyond exactly pure inputs. For a nearly pure state, the estimator retains the same statistical error and $E$-linear sample complexity as in pure-state tomography, while introducing a possible population bias proportional to $\zeta$.
In particular, under the stronger near-purity promise that $\zeta$ is bounded by the target trace-distance precision $\varepsilon$, mixed-state tomography and nearest-pure-state learning can be achieved using the same sample complexity as pure-state tomography. Without this promise, \cref{alg:nearest} removes the impurity-induced bias in estimating the nearest pure state at the cost of an additional factor of $E$, while \cref{alg:mixed} estimates the input state directly at the cost of an additional factor of $nE$ in sample complexity.

\subsubsection{Comparison of sample and computational complexities}\label{subsec:complexity-discussion}
The three protocols form a hierarchy in sample complexity: as stronger structural information becomes available, less of the covariance must be learned, and the dependence on system size $n$ and energy constraint $E$ improves. The rates reflect the geometry of the respective targets. Full mixed-state
tomography must learn both the symplectic frame and the thermal spectrum; converting a general covariance perturbation to trace distance incurs the
additional factor \(n\). Nearest-pure-state learning discards the thermal spectrum but must still recover the symplectic frame from mixed data, leading to quadratic dependence on \(E\). Under a purity promise, the projected heterodyne covariance uniquely determines the state, reducing the energy dependence from \(E^2\) to \(E\).

The classical post-processing in all three protocols is efficient in both time and space, with polynomial complexity in the sample size $N$ and system size $n$.
\begin{proposition} Given $N$ heterodyne measurement outcomes from an $n$-mode Gaussian state, each of Algorithms~\ref{alg:mixed}, \ref{alg:nearest} and \ref{alg:pure} requires $O(Nn^2 + n^3)$ arithmetic operations and $O(n^2)$ working memory. \end{proposition}
\begin{proof}
The common heterodyne preprocessing can be performed in a streaming fashion. For each outcome in $\mathbb{R}^{2n}$, updating the empirical mean and covariance requires $O(n^2)$ arithmetic operations, dominated by a rank-one matrix update. Processing all $N$ outcomes therefore takes $O(Nn^2)$ operations, while storing the empirical moments requires $O(n^2)$ memory.

After preprocessing, each protocol applies a constant number of standard dense matrix operations to $2n\times2n$ matrices. The mixed-state protocol computes a Williamson decomposition and reconstructs the clipped covariance; the nearest-pure-state protocol evaluates a matrix geometric mean; and the pure-state protocol computes a matrix square root. Using standard dense linear algebra, each reconstruction requires $O(n^3)$ operations and $O(n^2)$ working memory. The eigenvalue clipping in \cref{alg:mixed} costs only $O(n)$ additional operations and does not affect the overall complexity.

Combining the preprocessing and reconstruction costs gives $O(Nn^2+n^3)$ arithmetic operations and $O(n^2)$ working memory.
\end{proof}

For $n\geq 2$, the three protocols achieve optimal sample complexity for their respective tasks using only heterodyne measurements and efficient classical post-processing. Nearest-pure-state learning additionally provides a robust analogue of pure-state tomography. Together, these results establish optimal, robust, and efficient single-copy non-adaptive Gaussian state learning.

\section{Discussion}

\subsection{Relation to previous work}

\paragraph{Gaussian tomography and measurement resources.}
Bosonic state tomography dates back to early work on reconstructing phase-space representations~\cite{Smithey1993, Wallentowitz1995, Lvovsky2009a}. More recent developments have established a rigorous framework for continuous-variable quantum learning, with finite-sample guarantees in operational metrics such as trace distance~\cite{Mele2025a, Mele2026}. Mele et al.~\cite{Mele2025a} introduced Gaussian state learning with sample complexity polynomial in the number of modes and the energy, using homodyne measurements to estimate first and second moments. Subsequent work improved the estimators and bounds relating moment errors to trace distance~\cite{Fanizza2026, Bittel2025, Bittel2026} and demonstrated adaptive and non-Gaussian advantages~\cite{Bittel2026, Chen2026a}. These developments ultimately led to optimal tomography protocols whose sample complexity is independent of energy~\cite{Chen2026b, Chen2026c}.

The optimal sample complexity depends strongly on the available measurement resources. Adaptive Gaussian unsqueezing yields leading sample complexity terms of $n^3/\varepsilon^2$ for mixed states and $n^2/\varepsilon^2$ for pure states, with an energy overhead that depends only doubly logarithmically on $E$~\cite{Bittel2026, Chen2026a}. The $n^3/\varepsilon^2$ dependence for mixed states is necessary even for collective Gaussian measurements ~\cite{Chen2026a} or single-copy adaptive non-Gaussian measurements \cite{Chen2026d}. Energy dependence also remains unavoidable: any Gaussian protocol requires $\Omega(\log\log E+1/\varepsilon^2)$ samples, even for single-mode pure states~\cite{Chen2026b}. These results reveal fundamental limits of Gaussian measurements and clarify how adaptivity reduces the energy overhead.

Recent work shows that unrestricted measurements remove the energy dependence entirely, establishing the energy-independent sample complexity $\Theta(n^2/\varepsilon^2)$ for learning pure Gaussian states~\cite{Chen2026b, Chen2026c} and mixed Gaussian states~\cite{Chen2026c}. The known protocols attaining this general multimode rate use collective non-Gaussian operations~\cite{Chen2026b, Chen2026c}; the mixed-state construction extends approaches based on random purification channels~\cite{Girardi2026, Mele2025, Chen2026c}. Implementing both optimal collective protocols and nearly optimal adaptive protocols requires demanding experimental resources, motivating the study of optimality within more accessible measurement classes.

\paragraph{Optimality without adaptivity.}
Previous work established a sample complexity of $\Theta(n^3E^2/\varepsilon^2)$ within the heterodyne measurement model~\cite{Bittel2026, Chen2026a} and an $\Omega(E/\varepsilon^2)$ lower bound for single-copy non-adaptive Gaussian protocols in the single-mode case~\cite{Chen2026a}. This $\Omega(E/\varepsilon^2)$ lower bound holds even for zero-mean pure states~\cite{Chen2026b}. Our results determine the optimal sample complexities for multimode Gaussian state tomography across the entire class of single-copy non-adaptive Gaussian measurements. At constant success probability and under the promise $\norm{\Sigma}_\op\leq E$, mixed Gaussian state tomography requires $\Theta\!\left(n^3E^2/\varepsilon^2\right)$ samples for $n\geq 2$, while pure Gaussian state tomography requires $\Theta\!\left(n^2E/ \varepsilon^2\right)$ for $n\geq 1$. Matching upper bounds use heterodyne measurements and efficient classical post-processing. Thus, the energy dependence of heterodyne tomography is a fundamental limitation of this measurement class. Comparing these rates with adaptive Gaussian protocols identifies quadratic and linear energy penalties for non-adaptive mixed-state and pure-state tomography, respectively, while adaptive protocols incur only doubly logarithmic energy overheads. Our contribution both quantifies the value of adaptivity and establishes an attainable benchmark for experiments using fixed Gaussian measurements.

\paragraph{Separation between single-mode and multimode tomography.}
The multimode optimality of heterodyne detection differs qualitatively from the single-mode setting. For general single-mode Gaussian states, randomized homodyne measurements can sample quadratures nearly aligned with the unknown squeezed direction. Combined with heterodyne data, they achieve $\tilde{O}(E/\varepsilon^2)$ sample complexity, improving on the $\Theta(E^2/\varepsilon^2)$ cost of heterodyne tomography~\cite{Chen2026a}. By contrast, for every $n\ge2$, our multimode hard families instead hide the informative squeezed quadratures across modes through passive mixing, making quadratic energy dependence unavoidable for all single-copy, non-adaptive Gaussian measurement schemes. For $n\geq 5$, this obstruction also occurs for the nearly pure states in our construction, showing that it does not require highly thermalized modes. The number of modes therefore changes the statistical difficulty beyond merely increasing the number of unknown parameters.

\paragraph{Connection to agnostic learning.}
Our nearest-pure-state learning task addresses a complementary objective: given a Gaussian input that may be mixed, recover a pure state minimizing its trace distance to the input. This connects to agnostic quantum learning, where the aim is to find a useful approximation within a model class without assuming that the input belongs to that class. Related objectives have been studied for stabilizer states, product-state models, and quantum processes~\cite{Grewal2026, Arulandu2026a, Chen2025b, Wadhwa2025}. 

In very recent work, Arulandu et al.~\cite{Arulandu2026} studied agnostic learning of pure Gaussian states from arbitrary bosonic inputs, with an additive excess-infidelity guarantee. They established measurement and computational obstructions to efficient learning in this general setting. Our nearest-pure-state task assumes Gaussian inputs, permits arbitrary mixedness, and recovers a state that minimizes trace-distance to the input. For $n\geq2$, we establish the minimax sample complexity $\Theta(n^2E^2/\varepsilon^2)$ for recovering this state to trace-distance precision $\varepsilon$ using single-copy, non-adaptive Gaussian measurements, with heterodyne detection attaining the bound.
\subsection{Open problems}

\paragraph{Non-Gaussian advantages with single-copy measurements.}
A central question is whether single-copy non-adaptive non-Gaussian measurements can remove the energy dependence of general multimode tomography. For single-mode zero-mean pure Gaussian states, a protocol based on canonical phase measurements achieves $N=\Theta\!\left(\log(1/\delta) / \varepsilon^2\right)$ without energy dependence~\cite{Chen2026b, Chen2026c}. For the same family, we show that the sample complexity of single-copy non-adaptive Gaussian measurements is $\Theta\!\left(E\log(1/\delta)/\varepsilon^2\right)$, sharpening the constant-confidence lower bound of~\cite{Chen2026b}. Together, these results establish a linear energy advantage from non-Gaussian measurements within the single-copy non-adaptive setting. Measurements on pairs of copies also extend the energy-independent protocol to displaced single-mode pure states~\cite{Chen2026b}. Beyond single-mode pure-state tomography, photon-counting advantages in certain thermal-state discrimination problems provide further motivation to investigate single-copy non-Gaussian protocols~\cite{Chen2026a}. Whether such protocols can attain energy-independent rates for general multimode Gaussian states remains open.

\paragraph{Homodyne tomography under an impurity promise.}
The relative performance of homodyne and heterodyne measurements has attracted sustained attention~\cite{Muller2016, Teo2017, Rehacek2015, Fernandes2025}. Our results establish heterodyne optimality in the worst case within the stated multimode measurement model, while leaving room for improvements under additional promises on the input. In particular, for $2\leq n<5$, our mixed-state lower-bound constructions use highly thermalized modes. It remains open whether the randomized homodyne approach of~\cite{Chen2026a} can be extended to these few-mode systems and outperform heterodyne tomography under a suitable bound on impurity.

\paragraph{Agnostic guarantees beyond Gaussian inputs.}
Extending our nearest-pure-state protocol to non-Gaussian inputs would move toward agnostic tomography in the broader sense studied for discrete-variable systems~\cite{Arulandu2026a, Chen2025b, Grewal2026}. Recent work shows that strong agnostic guarantees for arbitrary bosonic inputs can require non-Gaussian measurements~\cite{Arulandu2026}. This motivates asking what approximation guarantees are achievable with Gaussian measurements under weaker objectives or physically motivated assumptions on the noise, such as phase fluctuations or weak nonlinearities. Characterizing how the strength and structure of these deviations affect reconstruction accuracy and sample complexity would clarify the practical robustness of Gaussian state learning.

\paragraph{Learning beyond full tomography.}
Shadow tomography, certification, and learning under low-rank promises offer alternatives to full reconstruction in discrete-variable systems~\cite{Aaronson06Yue202018, Huang2020, Badescu06Yue232019, Gross2010}. Extending such guarantees to continuous-variable systems could reduce the measurement cost when only selected observables, correlations among a few modes, or proximity to a target state are of interest. Our tomography bounds provide a benchmark for quantifying the savings available from these more restricted learning objectives.

\paragraph{Experimental validation.}
Recent advances in bosonic tomography and metrology, including the characterization of multimode Gaussian states~\cite{Roh2025, Wang2025a, Roman-Rodriguez2024}, provide natural settings for testing our predictions. The combination of heterodyne measurements, efficient classical post-processing, and explicit trace-distance guarantees connects experimentally accessible procedures to optimal sample complexity bounds. Relevant next steps are to test the predicted dependence on the number of modes, energy, and purity, and to account for detector inefficiency, calibration errors, and deviations from Gaussianity. Such studies would establish how closely practical experiments approach the optimal rates within the single-copy non-adaptive Gaussian measurement model.

\phantomsection
\section*{Acknowledgments} 
\addcontentsline{toc}{section}{Acknowledgments}

We thank Francesco Anna Mele and Sitan Chen for insightful discussions during the early stages of this project.
S.C. and J.P. acknowledge funding provided by the Institute for Quantum Information and Matter, an NSF Physics Frontiers Center (NSF Grant PHY-2317110), and the U.S. Department of Energy, Office of Science, National Quantum Information Science Research Centers, Quantum Systems Accelerator. Z.Z. acknowledges support from Kortschak Scholarship and the Broadcom Innovation Fund. {B.S. Pan acknowledge the support of the Caltech summer undergraduate research fellowship (SURF) program and the BaBar-SURF Fund.} 

\paragraph{AI Statement.}
GPT-5.6 was used as a tool in the development of several results in this paper to identify promising proof techniques, including the covariance bound in \cref{thm:near-pure-uniform-covariance-bound}, and end-to-end guarantees for various covariance estimators. More recently, GPT-6 was used to help check mathematical derivations. All results are manually verified and further developed by the authors. The final manuscript is human written with AI assisted line editing, and the authors take full responsibility for this work.

\appendix
\numberwithin{theorem}{section}

\section{Notation and preliminaries}
\subsection{Basic definitions}
\paragraph{Vectors and Matrices}
For matrix $A$, we write $A^\mathsf{T}$ and $A^\dagger$ as their transpose and adjoint. Matrix norms can be understand by Schatten p-norm $\norm{A}_p = (\Tr(|A|^p))^{\frac{1}{p}}$, where $|A| = \sqrt{\Tr(A^\dagger A)}$ denote operator absolute value. In particular, $\norm{A}_\op \coloneq \norm{A}_{\infty}$ and $\norm{A}_\F \coloneq \norm{A}_2$ denote the operator norm and Frobenius norm of $A$ respectively.

For Hermitian matrices, $A \succeq B$ means that $A-B$ is
positive semidefinite, and $A \succ B$ means that it is positive
definite. We write $I_d$ for the $d$-dimensional identity matrix, omitting its dimension when clear.

For a differentiable matrix-valued map $\Phi$, we denote its
directional derivative at $V$ in a symmetric direction $H$ by
\begin{equation}
    \partial_H\Phi(V)
\coloneq \left.\frac{d}{dt}\Phi(V+tH)\right|_{t=0}.    
\end{equation}

\paragraph{Bosonic systems.}
As in the main text, for an $n$-mode bosonic system, we define the quadrature vector $\hat{R} \coloneqq  [\hat{x}_1, \ldots \hat{x}_n, \hat{p}_1, \ldots \hat{p}_n]$, which satisfies the canonical commutation relations
\begin{equation}
    [\hat{R}_j, \hat{R}_k] = i(\Omega_{n})_{jk},\qquad \Omega_n = \begin{pmatrix}
        0_n & I_n\\
        -I_n & 0_n
    \end{pmatrix}.
\end{equation}
Recall that a bosonic Gaussian state $\rho(\mu, \Sigma)$ has Wigner function $\mathcal{N}(\mu, \Sigma)$ in phase space, with mean and covariance given by
\begin{align}
    \mu_i = \Tr[\hat{R}_i \rho ], \quad
    \Sigma_{ij} = \frac{1}{2}\Tr[\{\hat{R}_i, \hat{R}_j\} \rho] - \mu_i \mu_j.
\end{align}
In particular, the $n$-mode vacuum state has covariance $I_{2n}/2$. Our covariance convention follows \cite{Chen2026a} and differs from that of \cite{Bittel2026, Chen2026b} by a factor of 2.

In the following, we introduce relevant conventions and decompositions for Gaussian covariance matrix. 
\paragraph{Physicality.}
A $2n\times 2n$ real positive definite matrix $\Sigma$ is a valid Gaussian covariance matrix if and only if $\Sigma + \frac{i}{2}\Omega_n\succeq 0$. Furthermore, if $\det(\Sigma) = 4^{-n}$, then $\rho(\mu, \Sigma)$ is pure. Equivalently, $\Sigma$ is a Gaussian covariance matrix if and only if $\Omega_n^\mathsf{T} \Sigma \Omega_n \succeq \frac{1}{4}\Sigma^{-1}$, with equality if and only if $\rho(\mu, \Sigma)$ is pure.
\paragraph{Williamson decomposition.}
Any positive definite matrix admits a Williamson decomposition $V = SD S^\mathsf{T}$, where $S\in \Sp(2n)$ is symplectic and $D = \diag(\nu_1, \ldots \nu_n, \nu_1,\ldots \nu_n)$ is diagonal and positive. For a Gaussian state $\rho(\mu, \Sigma)$, we have $D\succeq I_{2n}/2$, so the decomposition can be rewritten as
\begin{equation}
    \Sigma = S\left(\frac{1}{2}I_{2n} + D_{\bar{n}}\right)S^\mathsf{T}, \qquad D_{\bar{n}} = \diag(\bar{n}_1, ... \bar{n}_n, \bar{n}_1, ... \bar{n}_n)\succeq 0.
\end{equation}
In particular, a pure Gaussian state has $\Sigma= \frac{1}{2}SS^\mathsf{T}$. Under this decomposition, the Gaussian state $\rho(\mu, \Sigma)$ can be written as the Gaussian unitary $U_S$ and displacement unitary $D_\mu$ applied to a thermal state $\tau_{\bar{n}}$, whose thermal occupation is determined by $\bar{n}_j$ for the $j$th mode:
\begin{equation}
    \rho = D_\mu U_S \tau_{\bar{n}} U_S^\dagger D_\mu^\dagger, \qquad \tau_{\bar{n}} = \bigotimes_{j = 1}^{n}\frac{1}{1 + \bar{n}_{j}}\sum_{m = 0}^{\infty} \left(\frac{\bar{n}_j}{1 + \bar{n}_j}\right)^{m}\ket{m}\bra{m}.
\end{equation}

\paragraph{Euler decomposition.} Any symplectic matrix $S$ admits an Euler decomposition $S = K_1 Z K_2$, where $K_1, K_2 \in \Sp(2n)\cap \Oth(2n)$ are symplectic and orthogonal, while $Z = \diag(e^{r_1},\ldots e^{r_n},e^{-r_1},\ldots e^{-r_n})$ is symplectic and diagonal.

We further define relevant divergences of probability distributions and quantum states used throughout this paper. For two probability distributions $p, q$ over the same measurable space $\mathcal{X}$, We define:
\begin{itemize}
    \item The TV distance: $\TV(p, q) : = \frac{1}{2}\int \mathrm{d} x\, |p(x) - q(x)|$.
    \item The KL divergence: $\KL(p\Vert q) = \int \mathrm{d} x\, p(x) \log \frac{p(x)}{q(x)}$.
\end{itemize}
Throughout this work, $\log$ uses base $e$.

For two density operators $\rho, \sigma$, we define the trace distance $\Dtr(\rho, \sigma) = \frac{1}{2}\norm{\rho-\sigma}_1$, which is used as the accuracy metric for tomography throughout this paper.
\subsection{Trace-distance relations for bosonic Gaussian states}
 For general Gaussian states, we obtained the following lemma by adapting the integral estimate of \cite{Bittel2026}.
\begin{lemma}[Adapted from \cite{Bittel2026}, Proof of Theorem 8]
    \label{lem:Bittel-relative}
    For physical covariance matrices $\Sigma_1,\Sigma_2$,
\begin{equation}
\Dtr\bigl(\rho(\mu_1,\Sigma_1),\rho(\mu_2,\Sigma_2)\bigr)
\le
\frac{1}{\sqrt{2}}\|\Sigma_1^{-1/2}(\mu_2-\mu_1)\|_2
+\frac{1+\sqrt3}{8}\bigl(\|\Xi_1\|_1+\|\Xi_2\|_1\bigr),
\label{eq:Bittel-relative}
\end{equation} where
\begin{equation}
\Xi_1=\Sigma_1^{-1/2}(\Sigma_2-\Sigma_1)\Sigma_1^{-1/2},
\qquad
\Xi_2=\Sigma_2^{-1/2}(\Sigma_2-\Sigma_1)\Sigma_2^{-1/2}.
\end{equation}
\end{lemma}
Note that the factor $1/\sqrt{2}$ in the first term arises from our covariance convention. 
\begin{proof}
Set $H:=\Sigma_2-\Sigma_1$ and
$\Sigma_t:=(1-t)\Sigma_1+t\Sigma_2$.
The integral bound in \cite[Eq.~(S80)]{Bittel2026},
converted to our covariance convention, gives
\begin{equation}
D_{\mathrm{tr}}\bigl(\rho(\mu_1,\Sigma_1),
                       \rho(\mu_2,\Sigma_2)\bigr)
\le
\frac{1}{\sqrt{2}}
\bigl\|\Sigma_1^{-1/2}(\mu_2-\mu_1)\bigr\|_2
+\frac{1+\sqrt{3}}{4}\int_0^1 f(t)\,dt,
\end{equation}
where $f(t):=\bigl\|\Sigma_t^{-1/2}H\Sigma_t^{-1/2}\bigr\|_1$. 
Let $\lambda_1,\ldots,\lambda_{2n}$ be the eigenvalues
of $\Xi_1$. Since
$\Sigma_t=\Sigma_1^{1/2}(I_{2n}+t\Xi_1)\Sigma_1^{1/2}$, we have
\begin{equation}
    \Sigma_t^{-1/2} H \Sigma_t^{-1/2} = \Sigma_{t}^{-1/2} H \Sigma_{t}^{-1} \Sigma_t^{1/2} = \Sigma_{t}^{-1/2}\Sigma_{1}^{1/2}\Xi_1 (I_{2n} + t \Xi_1 )^{-1}\Sigma_{1}^{-1/2}\Sigma_t^{1/2},
\end{equation}
Thus $\Sigma_t^{-1/2}H\Sigma_t^{-1/2}$ is similar to $\Xi_1 (1 + t \Xi_1 )^{-1}$, and has eigenvalues $\lambda_j/(1+t\lambda_j)$. Hence
\begin{equation}
f(t)=\sum_{j=1}^{2n}\left|\frac{\lambda_j}{1+t\lambda_j}\right|.
\end{equation}
Since $\Xi_{1}\succ -I_{2n}$, $\lambda_j>-1$ for all $j$. Each summand is convex on $t\in [0,1]$, so
\begin{equation}
\int_0^1 f(t)\,dt
\le \int_0^1\bigl((1-t)f(0)+tf(1)\bigr)\,dt
=\frac12\bigl(\|\Xi_1\|_1+\|\Xi_2\|_1\bigr).
\end{equation}
Substitution proves the claimed bound.
\end{proof}

When one or both states are pure, tighter trace-distance bounds follow from the fidelity formula below.

\begin{lemma}[\cite{Spedalieri2013}]
    \label{lem:exact_Gaussian_state_fedility}
For two n-mode Gaussian states $\rho_1 = \rho(\mu_1, \Sigma_1)$ and $\rho_2 = \rho(\mu_2, \Sigma_2)$, at least one of which is pure, the fidelity is given by
    \begin{equation}
        F(\rho_1, \rho_2)\coloneqq \Tr(\rho_1\rho_2) = \frac{1}{\sqrt{\det(\Sigma_1 + \Sigma_2)}}\exp\left(-\frac{1}{2}(\mu_1 - \mu_2)^\mathsf{T} (\Sigma_1 + \Sigma_2)^{-1} (\mu_1 - \mu_2)\right).
    \end{equation}
\end{lemma}
We use the squared-fidelity convention throughout the paper. Our covariance convention differs from that in \cite{Spedalieri2013} by a factor of 2. More general but complicated expressions for the fidelity of mixed Gaussian states are given in \cite{Banchi2015}. The formula above yields a tighter trace-distance bound for pure states:
\begin{lemma}[Pure-state trace distance in terms of relative covariance error]
    \label{lem:trace-distance-pure-covariance}
Let $\rho_1 = \rho(\mu_1, \Sigma_1)$ and $\rho_2 = \rho(\mu_2, \Sigma_2)$ be two n-mode pure Gaussian states, and define $\Xi = \Sigma_1^{-1/2}(\Sigma_2 - \Sigma_1)\Sigma_1^{-1/2}$. If $\norm{\Xi}_{\rm op} \leq \frac{1}{4}$, then
    \begin{equation}
        \Dtr(\rho_1, \rho_2) \leq \frac{1}{2}\norm{\Sigma_1^{-1/2}(\mu_1 - \mu_2)}_2 + \frac{1}{2\sqrt{3}}\norm{\Xi}_{\rm F}.
    \end{equation}
\end{lemma}
\begin{proof}
    Using the triangle inequality, we have:
    \begin{equation}
        \Dtr(\rho_1, \rho_2) \leq \Dtr(\rho(\mu_1, \Sigma_1), \rho(\mu_2, \Sigma_1)) + \Dtr(\rho(\mu_2, \Sigma_1), \rho(\mu_2, \Sigma_2)).
    \end{equation}
Using the fidelity--trace-distance relation for pure states, $\Dtr(\rho_1, \rho_2)^2 = 1 - F(\rho_1, \rho_2)$, together with \cref{lem:exact_Gaussian_state_fedility}, we bound the first term as follows:
    \begin{equation}
        \begin{aligned}
        \Dtr(\rho(\mu_1, \Sigma_1), \rho(\mu_2, \Sigma_1))^2 &= 1 - F(\rho(\mu_1, \Sigma_1), \rho(\mu_2, \Sigma_1)) \\
        &= 1 - \exp\left(-\frac{1}{4}(\mu_1 - \mu_2)^\mathsf{T}\Sigma_1^{-1}(\mu_1 - \mu_2)\right) \\
        &\leq \frac{1}{4}\norm{\Sigma_1^{-1/2}(\mu_1 - \mu_2)}_2^2.
    \end{aligned}
    \end{equation}
    Similarly, we can evaluate the fidelity for the second term:
    \begin{equation}
        F(\rho(\mu_2, \Sigma_1), \rho(\mu_2, \Sigma_2)) = \det(\Sigma_1+\Sigma_2)^{-1/2} = \det\!\left(I_{2n}+\frac12\Xi\right)^{-1/2}.
    \end{equation}
For a pure covariance $\Sigma_1, \Sigma_2$, we have $\det(I_{2n}+\Xi)=\det\left(\Sigma_{1}^{-1/2}\Sigma_2\Sigma_1^{-1/2}\right) = 1$. Since
\begin{equation}
\left(I_{2n}+\frac12\Xi\right)^2
=(I_{2n}+\Xi)^{1/2}\left[I_{2n}+\frac14(I_{2n}+\Xi)^{-1/2}\Xi^2(I_{2n}+\Xi)^{-1/2}\right](I_{2n}+\Xi)^{1/2},
\end{equation}
Using $\log\det(I_{2n}+Y)\le\Tr Y$ for $Y\succeq0$ and $e^{-x} \geq 1 - x$, we obtain
\begin{equation}\begin{aligned}
    F(\rho(\mu_2, \Sigma_1), \rho(\mu_2, \Sigma_2)) &= \det(I_{2n} + \frac{1}{4}(I_{2n} +\Xi)^{-1/2}\Xi^2(I_{2n} + \Xi)^{-1/2})^{-1/4} \\
    &\geq \exp\left(-\frac{1}{16}\Tr((I_{2n}+\Xi)^{-1}\Xi^2)\right) \\
    & \geq 1 - \frac{1}{16}\Tr((I_{2n}+\Xi)^{-1}\Xi^2) .
\end{aligned}\end{equation}
Hence the trace distance is bounded by
\begin{equation}
    \Dtr(\rho(\mu_2, \Sigma_1), \rho(\mu_2, \Sigma_2))^2\le\frac1{16}\Tr[(I_{2n}+\Xi)^{-1}\Xi^2]
\le\frac{\|\Xi\|_\F^2}{16(1-\|\Xi\|_{\op})}\leq \frac{1}{12}\|\Xi\|_\F^2.    
\end{equation}
Combining the two bounds completes the proof.
\end{proof}
For a mixed quantum state $\rho$, a natural question is which pure state is closest in trace distance. The following lemma showed that the \emph{principal eigenstate} of $\rho$, namely an eigenstate of $\rho$ associated with its largest eigenvalue, attains the minimum trace distance to $\rho$ among all pure states.
\begin{lemma}
\label{lem:principle_eigenstate}
If $\rho$ has the spectral decomposition $\rho = \sum_{j}\lambda_j \ket{\psi_j}\bra{\psi_j}$, with $\lambda_1 \geq \lambda_2 \geq \cdots$, then a nearest pure state of $\rho$ is given by
\begin{equation}
    \rho_{\rm p} \coloneqq  \ket{\psi_1}\bra{\psi_1} \in \argmin_{\ket{\psi}\bra{\psi}} \Dtr(\rho, \ket{\psi}\bra{\psi}).
\end{equation}
Furthermore, their trace distance is given by $\Dtr(\rho, \rho_{\rm p}) = 1 - \lambda_1$.
\end{lemma}
\begin{proof}
We directly calculate the trace distance between the states in $\Dtr(\rho, \rho_{\rm p})$. By definition,
\begin{equation}
    \Dtr(\rho, \rho_{\rm p}) = \frac{1}{2}\norm{\rho - \ket{\psi_1}\bra{\psi_1}}_{1} = \frac{1}{2}(|1 - \lambda_1| + \sum_{j> 1} |\lambda_j|) = 1 - \lambda_1.
\end{equation}
On the other hand, for every pure state $\psi$,
\begin{equation}
\Dtr(\rho, \ket{\psi}\bra{\psi}) \geq  1 - F(\rho, \ket{\psi}\bra{\psi}) = 1 - \bra{\psi}\rho\ket{\psi} \geq 1 - \lambda_1.
\end{equation}
Hence $\rho_{\rm p}$ is a nearest pure state to $\rho$ in trace distance.
\end{proof}
A mixed Gaussian state $\rho(\mu, \Sigma)$ has a unique nearest pure state, which can be obtained from the Williamson decomposition of $\Sigma$.
\begin{lemma}
\label{lem:principle_eigenstate_gaussian}
    For a Gaussian state $\rho(\mu, \Sigma)$ with Williamson decomposition
    \begin{equation}
        \Sigma = S\left(\frac{1}{2}I_{2n} + D_{\bar{n}}\right)S^\mathsf{T}, \qquad D_{\bar{n}} = \diag(\bar{n}_1, ... \bar{n}_n, \bar{n}_1, ... \bar{n}_n)\succeq 0,
        \label{eq:williamson_decomposition}
    \end{equation}
    The nearest pure state is $\rho_{\rm p} = \rho(\mu, \Sigma_{\rm p})$, where $\Sigma_{\rm p} = \frac{1}{2}SS^\mathsf{T}$. Their distance is given by:
    \begin{equation}
        \Dtr(\rho, \rho_{\rm p}) = 1 - \prod_{j = 1}^{n} \frac{1}{1 + \bar{n}_j}.
    \end{equation}
\end{lemma}
\begin{proof}
    A Gaussian state with the Williamson decomposition in \cref{eq:williamson_decomposition} can be written as a thermal state $\tau_{\bar{n}}$ acted on by the Gaussian unitary $U_S$ and displacement unitary $D_\mu$:
    \begin{equation}
    \rho = D_\mu U_S \tau_{\bar{n}} U_S^\dagger D_\mu^\dagger, \qquad \tau_{\bar{n}} = \bigotimes_{j = 1}^{n}\frac{1}{1 + \bar{n}_{j}}\sum_{m = 0}^{\infty} \left(\frac{\bar{n}_j}{1 + \bar{n}_j}\right)^{m}\ket{m}\bra{m}.
    \end{equation}
    Here, $\ket{m}$ denotes a single-mode $m$-photon Fock state. Since unitary transformations preserve trace distance, it suffices to find the principal eigenstate of $\tau_{\bar{n}}$. The factors $\left(\frac{\bar{n}_j}{1 + \bar{n}_j}\right)^{m}$ decrease with $m$, so the principal eigenstate of $\tau_{\bar{n}}$ is the vacuum state $\ket{0}\bra{0}^{\otimes n}$. By \cref{lem:principle_eigenstate}, the trace distance between $\tau_{\bar{n}}$ and the vacuum is
    \begin{equation}
        \Dtr(\tau_{\bar{n}}, \ket{0}\bra{0}^{\otimes n}) = 1 - \lambda_{\rm max}(\tau_{\bar{n}}) = 1 - \prod_{j = 1}^{n} \frac{1}{1 + \bar{n}_j}.
    \end{equation}
    To obtain $\rho_{\rm p}$, we reapply $U_S$ and $D_{\mu}$ to the vacuum state, yielding $\rho(\mu, \Sigma_{\rm p})$, with $\Sigma_{\rm p} = \frac{1}{2}SS^\mathsf{T}$.
\end{proof}

\subsection{Basic results from classical statistics}
We next introduce basic properties of Gaussian distributions, focusing on distinguishability and concentration.

The distinguishability of probability distributions $p(x), q(x)$ is characterized by the KL divergence $\KL(p\Vert q) = \int \mathrm{d} x\, p(x)\log(\frac{p(x)}{q(x)})$. The following quadratic upper bound on the KL divergence between Gaussian distributions is closely related to Fisher information.
\begin{lemma}[Gaussian KL bound in terms of relative covariance error]
\label{lem:quadratic_KL_bound}
For $d\times d$ positive matrices $C_0$, $C_1 \succ 0$. Define 
\begin{equation}
    X = C_1^{-1/2}(C_0 - C_1)C_1^{-1/2}.
\end{equation}
Suppose $C_0 - C_1 \succeq 0$. Then the KL divergence between the zero-mean Gaussian distributions $\cN(0, C_0)$ and $\cN(0, C_1)$ satisfies
\begin{equation}
    \KL(\cN(0, C_0)\|\cN(0,  C_1)) \leq \frac{1}{4}\norm{X}_{\rm F}^2.
    \label{eq:KL_bound_positive_definite}
\end{equation}

Furthermore, if $\norm{X}_{\rm op}\leq \frac{1}{2}$, the following bound applies even when $C_0 - C_1$ is not positive semidefinite:
\begin{equation}
    \KL(\cN(0, C_0)\|\cN(0,  C_1)) \leq \frac{1}{2}\norm{X}_{\rm F}^2.
    \label{eq:KL_bound_non_positive_definite}
\end{equation}
\end{lemma}
\begin{proof}
The exact KL divergence between two zero-mean Gaussian distributions is given by
\begin{equation}
    \KL(\cN(0, C_0)\|\cN(0,  C_1)) = \frac{1}{2}\left(\Tr(C_1^{-1}C_0 - I_d) - \log\det(C_1^{-1}C_0)\right) = \frac{1}{2}\left(\Tr(X) - \log\det(I_d + X)\right).
\end{equation}
\Cref{eq:KL_bound_positive_definite} follows from the fact that for $x \geq 0$, $x - \log(1+x) \leq \frac{1}{2}x^2$. \Cref{eq:KL_bound_non_positive_definite} follows from the fact that for $|x| \leq 1/2$, $x - \log(1+x) \leq x^2$.
\end{proof}

\begin{remark}[Relation to Fisher information]
\label{rem:KL_fisher_relation}
\Cref{lem:quadratic_KL_bound} is closely related to the Fisher information of Gaussian distributions. Consider the Gaussian family $\cN(0, C_\theta)$ parameterized by $\theta$, with linear covariance interpolation $C_\theta = (1 - \theta)C_0 + \theta C_1$. Its Fisher information is given by
\begin{equation}
    \mathcal{I}(\theta) = \frac{1}{2}\norm{C_\theta^{-1/2}\dot{C_\theta} C_\theta^{-1/2}}_{\rm F}^2 = \frac{1}{2}\norm{C_\theta^{-1/2}(C_1 - C_0) C_\theta^{-1/2}}_{\rm F}^2.
\end{equation}
This connection follows from the local quadratic approximation of KL divergence: for sufficiently small $\theta$, the divergence is approximated by the Fisher information as follows:
\begin{equation}
    \KL(\cN(0, C_0)\|\cN(0, C_\theta)) \approx \frac{1}{2}I(\theta) \theta^2 = \frac{1}{4}\norm{C_\theta^{-1/2}(C_1 - C_0) C_\theta^{-1/2}}_{\rm F}^2 \theta^2.
\end{equation}
\Cref{lem:quadratic_KL_bound} extends this local relation to an upper bound for finite covariance perturbations, with a possible constant-factor loss.
\end{remark}

To control fluctuations of Gaussian moment estimates, we use concentration bounds for the sample mean and covariance. For $N$ independent outcomes from a $d$-dimensional Gaussian distribution, $R_1, ... R_N \overset{\rm iid}{\sim}\cN(\mu,C)$, define the empirical moments
\begin{equation}
\widehat\mu=\frac1N\sum_{j=1}^N R_j,
\qquad
\widehat C=\frac1{N-1}\sum_{j=1}^N(R_j-\widehat\mu)(R_j-\widehat\mu)^\mathsf{T},
\end{equation}
Then $\widehat\mu$ and $\widehat C$ are independent, and $\widehat C$ is governed by the Wishart distribution:
\begin{equation}
m\,C^{-1/2}\widehat C C^{-1/2}\sim W_d(I_d,m), \qquad m\coloneqq N-1.
\label{eq:wishart-law}
\end{equation}

\begin{lemma}[Gaussian mean concentration]
\label{lem:mean-concentration}
For a $d$-dimensional Gaussian distribution $\cN(\mu,C)$, let $\widehat{\mu}$ be the sample mean of $N$ i.i.d. samples. Then, for every $x\ge0$,
\begin{equation}
\Pr\!\left[
\|C^{-1/2}(\widehat{\mu}-\mu)\|_2>
\frac{\sqrt d+\sqrt{2x}}{\sqrt N}
\right]\le e^{-x}.
\label{eq:mean-concentration}
\end{equation}
\end{lemma}
\begin{proof}
Let $Z\coloneqq  \sqrt{N}\, C^{-1/2}(\widehat{\mu}-\mu)\sim\cN(0,\Id)$. 
Consider the Euclidean norm of $Z$. By the triangle inequality, $|\norm{Z_1}_2 - \norm{Z_2}_2|\leq \norm{Z_1 - Z_2}_2$, so $f(Z) = \norm{Z}_2$ is 1-Lipschitz. Furthermore, $\E[\norm{Z}_2]\leq \sqrt{\E[\norm{Z}_2^2]} = \sqrt{d}$. Gaussian concentration for Lipschitz functions gives
\begin{equation}
    \Pr\!\left[\norm{Z}_2 > \sqrt{d} + t\right]\le e^{-t^2 / 2}.
\end{equation}
Replacing $Z$ with $\sqrt{N}\, C^{-1/2}(\widehat{\mu}-\mu)$ and setting $t = \sqrt{2x}$ completes the proof.
\end{proof}

We also require a concentration bound for the sample covariance matrix, whose fluctuations are governed by the Wishart distribution.

\begin{lemma}[Whitened Wishart Frobenius concentration]
\label{lem:wishart}
There are numerical constants $c_W,C_W>0$ such that, for every $x\ge 0$, if $m\ge c_W(d^2+x)$, then, with
\begin{equation}
W\coloneqq C^{-1/2}(\widehat C-C)C^{-1/2},
\end{equation}
we have:
\begin{equation}
\Pr\!\left[
\norm{W}_\F>C_W\sqrt{\frac{d^2+x}{m}}
\right]\le 4e^{-x}.
\label{eq:wishart-concentration}
\end{equation}
\end{lemma}

\begin{proof}
By \cref{eq:wishart-law} and the properties of the Wishart distribution,
\begin{equation}
C^{-1/2}\widehat C C^{-1/2}
\stackrel{d}{=}
\widehat\Sigma_m
\coloneqq 
\frac{1}{m}\sum_{j=1}^m Z_jZ_j^\mathsf{T},
\qquad
Z_j\stackrel{\mathrm{iid}}{\sim}\cN(0,I_d),
\end{equation}
and hence
\begin{equation}
W\stackrel{d}{=}\widehat\Sigma_m-I_d.
\end{equation}
The Frobenius-norm concentration bound for the empirical covariance of an isotropic Gaussian vector in \cite[Corollary 4.7]{Diakonikolas2019} implies that there exist universal constants $a,b>0$ such that, for every $t>0$,
\begin{equation}
\Pr\!\left[
\|\widehat\Sigma_m-I_d\|_\F>t
\right]
\le
4\exp\!\left(
a d^2-bm\min\{t,t^2\}
\right).
\end{equation}
Set $t=C_W\sqrt{\frac{d^2+x}{m}}$ for a positive constant $C_W\ge (\max\{a,1\}/b)^{1/2}$, and set $c_W\ge C_W^2$. Then $m\ge c_W(d^2+x)$ implies $t\le 1$, and therefore $m\min\{t,t^2\}=mt^2=C_W^2(d^2+x).$ Hence
\begin{equation}
\Pr\!\left[
\|W\|_\F>
C_W\sqrt{\frac{d^2+x}{m}}
\right]
\le
4\exp\!\left(
-(bC_W^2-a)d^2-bC_W^2x
\right).
\end{equation}
Since $C_W^2\geq \max\{a, 1\}/b$, we obtain
\begin{equation}
\Pr\!\left[
\|W\|_\F>
C_W\sqrt{\frac{d^2+x}{m}}
\right]
\le 4e^{-x}.
\end{equation}
This proves \cref{eq:wishart-concentration}.
\end{proof}

\subsection{Sample complexity lower-bound methods}
\label{sec:lowerbound-method}
To establish a sample complexity lower bound, we construct a hard family of states that are well separated in trace distance but difficult to distinguish with few samples. Fano's method or Le Cam's method then bounds the sample complexity of any protocol that learns this family with a prescribed success probability.

Let $\{\rho_{\alpha,f}\}_{\alpha = 1}^L$ be a family of quantum states, where $f$ is an auxiliary variable, and let $\mathcal M$ be a class of single-copy measurements. A randomized non-adaptive protocol is specified by private randomness $R$ and the corresponding measurement settings, which are independent of the input-state parameters $(\alpha, f)$:
\begin{equation}
M_1(R),\ldots,M_N(R)\in\mathcal M.
\end{equation}
Applying these measurements separately to $N$ copies of $\rho_{\alpha,f}$ produces outcomes $\mathbf{Y}=(Y_1,\ldots,Y_N)$. For fixed $(\alpha, f, r)$, the outcome $\mathbf{Y}$ has distribution
\begin{equation}
p_{\alpha,f}^{(N,r)}
\coloneqq 
\bigotimes_{i=1}^N p_{\alpha,f}^{M_i(r)}.
\end{equation}
where $p_{\alpha,f}^M$ is the outcome distribution of $M$ on $\rho_{\alpha,f}$.

In the following, we consider learning protocols with \emph{trace-distance precision}
$\varepsilon$ and \emph{success probability} $1-\delta$ on the family
$\{\rho_{\alpha,f}\}$, which means that the estimate $\widehat\rho$ satisfies
\begin{equation}
\Pr\!\left[
\Dtr(\widehat\rho,\rho_{\alpha,f})\le\varepsilon
\right]
\ge 1-\delta
\qquad
\text{for every }\alpha,f.
\end{equation}

\begin{lemma}[Non-adaptive Fano bound]
\label{lem:nonadaptive_fano}
Let $L\ge2$. Suppose that
\begin{equation}
\Dtr(\rho_{\alpha,f},\rho_{\beta,f})>2\varepsilon
\qquad
\text{for all }f,\ \alpha\neq\beta,
\end{equation}
and
\begin{equation}
\E_F\!\left[
\KL\!\left(p_{\alpha,F}^{M}\Vert p_{\beta,F}^{M}\right)
\right]
\le\kappa
\qquad
\text{for all }M\in\mathcal M,\ \alpha\neq\beta.
\end{equation}
Then any non-adaptive learning protocol with trace-distance precision
$\varepsilon$ and success probability $1-\delta$, where
$0<\delta<1-1/L$, using $N$ measurements from $\mathcal M$ must satisfy
for $\kappa>0$,
\begin{equation}
N\ge
\frac{\log L-h_2(\delta)-\delta\log(L-1)}{\kappa}, \label{eq:Fano_bound}
\end{equation}
where
$
h_2(\delta)
=
-\delta\log\delta-(1-\delta)\log(1-\delta)
$ is the binary entropy. In particular, if $\delta=1/3$ and $L\ge8$,
\begin{equation}
N\ge\frac{\log L}{3\kappa}. \label{eq:Fano_bound_const_prob}
\end{equation}
\end{lemma}

\begin{proof}
Consider the following communication problem. Alice selects $A\sim\Unif([L])$ and $F$ independently and sends $N$ copies of $\rho_{A,F}$ to Bob, who uses the protocol to obtain an estimate $\widehat{\rho}$. After the measurements, Alice reveals $F$, allowing Bob to decode $A$ from $(\widehat{\rho},F)$ using the minimum-trace-distance decoder:
\begin{equation}
\widehat A
=
\argmin_{\alpha\in[L]}
\Dtr(\widehat\rho,\rho_{\alpha,F}).
\end{equation}
If $\Dtr(\widehat\rho,\rho_{A,F})\le\varepsilon$, then for every
$\beta\neq A$,
\begin{equation}
\Dtr(\widehat\rho,\rho_{\beta,F})
\ge
\Dtr(\rho_{A,F},\rho_{\beta,F})
-
\Dtr(\widehat\rho,\rho_{A,F})
>
\varepsilon.
\end{equation}
Thus $\widehat A=A$, and the decoding error
\begin{equation}
p_e\coloneqq \Pr[\widehat A\neq A]
\end{equation}
satisfies $p_e\le\delta$.

We first apply Fano's inequality in its usual form:
\begin{equation}
H(A\mid\widehat A)
\le
h_2(p_e)+p_e\log(L-1)
\le
h_2(\delta)+\delta\log(L-1),
\end{equation}
where the second inequality uses $p_e\le\delta<1-1/L$.
Since $\widehat A$ is a function of $(\mathbf{Y},R,F)$,
\begin{equation}
H(A\mid \mathbf{Y},R,F)
\le
H(A\mid\widehat A).
\end{equation}
Moreover, $A$ is uniform and independent of $F$, so $H(A\mid F)=\log L$.
Hence
\begin{equation}
\begin{aligned}
I(A;\mathbf{Y},R\mid F)
&=H(A\mid F)-H(A\mid \mathbf{Y},R,F)\\
&\ge \log L-h_2(\delta)-\delta\log(L-1).
\end{aligned}
\label{eq:fano_MI_lower}
\end{equation}

We next upper bound the same mutual information. Since $R$ is independent
of $(A,F)$, the mutual-information chain rule gives
\begin{equation}
I(A;\mathbf{Y},R\mid F)
=I(A;R\mid F)+I(A;\mathbf{Y}\mid F,R)
=I(A;\mathbf{Y}\mid F,R).
\end{equation}
Since $A$ is uniform, conditioning on $(F, R) = (f, r)$ and using the KL representation of mutual information and convexity of KL divergence gives
\begin{equation}
\begin{aligned}
I(A;\mathbf{Y}\mid F=f,R=r)
&=
\frac{1}{L}\sum_{\alpha=1}^L
\KL\!\left(
 p_{\alpha,f}^{(N,r)}
 \Vert \frac{1}{L}\sum_{\beta=1}^L p_{\beta,f}^{(N,r)}
\right)\\
&\le
\frac1{L^2}\sum_{\alpha,\beta=1}^L
\KL\!\left(
 p_{\alpha,f}^{(N,r)}
 \Vert
 p_{\beta,f}^{(N,r)}
\right).
\end{aligned}
\label{eq:fano_pairwise_KL}
\end{equation}
By the product form of the transcript distributions and additivity of KL,
\begin{equation}
\KL\!\left(
 p_{\alpha,f}^{(N,r)}
 \Vert
 p_{\beta,f}^{(N,r)}
\right)
=
\sum_{i=1}^N
\KL\!\left(
 p_{\alpha,f}^{M_i(r)}
 \Vert
 p_{\beta,f}^{M_i(r)}
\right).
\end{equation}
Substituting this identity into \cref{eq:fano_pairwise_KL}, and then
averaging over $F$ and $R$, yields
\begin{equation}
\begin{aligned}
I(A;\mathbf{Y},R\mid F)
&\le
\frac1{L^2}\sum_{\alpha,\beta=1}^L\sum_{i=1}^N
\E_R\E_F\!\left[
\KL\!\left(
 p_{\alpha,F}^{M_i(R)}
 \Vert
 p_{\beta,F}^{M_i(R)}
\right)
\right] \leq N\kappa.
\end{aligned}
\label{eq:fano_MI_upper}
\end{equation}
Indeed, for every realization $R=r$, $M_i(r)\in\mathcal M$, so the assumed
$F$-averaged KL bound applies to each term; the terms with $\alpha=\beta$
vanish. Combining \cref{eq:fano_MI_lower} and \cref{eq:fano_MI_upper}
proves the claimed bound \cref{eq:Fano_bound}.

For $\delta=1/3$ and $L\ge8$,
\begin{equation}
\log L-h_2(1/3)-\frac13\log(L-1)
\ge
\frac23\log L-\log2
\ge
\frac13\log L.
\end{equation}
This proves \cref{eq:Fano_bound_const_prob}.
\end{proof}

\begin{lemma}[Non-adaptive Le Cam bound]
\label{lem:nonadaptive_lecam}
Suppose that
\begin{equation}
\Dtr(\rho_{0,f},\rho_{1,f})>2\varepsilon
\qquad
\text{for all }f,
\end{equation}
and
\begin{equation}
\E_F\!\left[
\KL\!\left(p_{1,F}^{M}\Vert p_{0,F}^{M}\right)
\right]
\le\kappa
\qquad
\text{for all }M\in\mathcal M.
\end{equation}
Then any non-adaptive learning protocol with trace-distance precision
$\varepsilon$ and success probability $1-\delta$, where $0<\delta<1/2$,
using $N$ measurements from $\mathcal M$ must satisfy, for $\kappa>0$,
\begin{equation}
N
\ge
\frac1\kappa
\log\!\left(\frac1{4\delta(1-\delta)}\right).
\end{equation}
\end{lemma}

\begin{proof}
As in the proof of \cref{lem:nonadaptive_fano}, Alice selects $A\sim\Unif(\{0,1\})$ and $F$ independently and sends $N$ copies of $\rho_{A,F}$ to Bob, who uses the protocol to obtain an estimate $\widehat{\rho}$. Revealing $F$ after the measurements allows Bob to decode $A$ from $(\widehat{\rho},F)$ using the minimum-trace-distance decoder:
\begin{equation}
\widehat A
=
\argmin_{\alpha\in\{0,1\}}
\Dtr(\widehat\rho,\rho_{\alpha,F}).
\end{equation}
As in the proof of \cref{lem:nonadaptive_fano}, the $2\varepsilon$-separation
implies
\begin{equation}
\Dtr(\widehat\rho,\rho_{A,F})\le\varepsilon
\quad\Longrightarrow\quad
\widehat A=A.
\end{equation}
Thus the induced binary test has error probability at most $\delta$.

For $\alpha\in\{0,1\}$, let $Q_\alpha(F,R,\mathbf{Y})$ denote the joint distribution of $(F,R,\mathbf{Y})$ conditioned on $A=\alpha$.
Binary testing with equal priors gives
\begin{equation}
1-\delta
\le
\frac12\bigl(1+\TV(Q_1,Q_0)\bigr),
\end{equation}
By the Bretagnolle--Huber inequality, we upper bound the TV distance in terms of the KL divergence:
\begin{equation}
\TV(Q_1,Q_0)
\le
\sqrt{1-\exp[-\KL(Q_1\Vert Q_0)]},
\end{equation}
This implies
\begin{equation}
\KL(Q_1\Vert Q_0)
\ge
\log\!\left(\frac1{4\delta(1-\delta)}\right).
\label{eq:lecam_KL_lower}
\end{equation}

We now upper bound the same KL divergence. Since $(F,R)$ is independent of
$A$, its marginal distribution is identical under $Q_0$ and $Q_1$. The KL
chain rule therefore gives
\begin{equation}
\begin{aligned}
\KL(Q_1\Vert Q_0)
&=
\E_{F,R}\!\left[
\KL\!\left(
 Q_1(\mathbf{Y}\mid F,R)
 \Vert
 Q_0(\mathbf{Y}\mid F,R)
\right)
\right]\\
&=
\E_{F,R}\!\left[
\KL\!\left(
 p_{1,F}^{(N,R)}
 \Vert
 p_{0,F}^{(N,R)}
\right)
\right].
\end{aligned}
\label{eq:lecam_chain_rule}
\end{equation}
For fixed $F=f$ and $R=r$, additivity of KL for product distributions gives
\begin{equation}
\KL\!\left(
 p_{1,f}^{(N,r)}
 \Vert
 p_{0,f}^{(N,r)}
\right)
=
\sum_{i=1}^N
\KL\!\left(
 p_{1,f}^{M_i(r)}
 \Vert
 p_{0,f}^{M_i(r)}
\right).
\end{equation}
Hence, averaging first over $F$ and then over $R$,
\begin{equation}
\begin{aligned}
\KL(Q_1\Vert Q_0)
&=
\sum_{i=1}^N
\E_R\E_F\!\left[
\KL\!\left(
 p_{1,F}^{M_i(R)}
 \Vert
 p_{0,F}^{M_i(R)}
\right)
\right] \le N\kappa.
\end{aligned}
\label{eq:lecam_KL_upper}
\end{equation}
Combining \cref{eq:lecam_KL_lower} and \cref{eq:lecam_KL_upper} yields
\begin{equation}
N
\ge
\frac1\kappa
\log\!\left(\frac1{4\delta(1-\delta)}\right).
\end{equation}
\end{proof}

\section{Lower bounds}
\subsection{Covariance bounds for highly squeezed Gaussian families}
To establish the lower bounds, we first derive covariance bounds for two families of highly squeezed Gaussian states whose squeezing directions are specified by a Haar-random isotropic Stiefel frame $F$.
\begin{definition}
For $1\leq k\leq n$, define the isotropic Stiefel manifold
\begin{equation}\mathfrak{F}_{n,k}\coloneqq\{F\in\mathbb{R}^{2n\times k}:F^\mathsf{T} F=I_k,F^\mathsf{T}\Omega_n F=0\}.\end{equation}
\end{definition}
The group $\Sp(2n)\cap\Oth(2n)$ acts transitively on $\mathfrak{F}_{n,k}$. Its invariant measure is obtained by drawing a Haar-random matrix from $\operatorname{Sp}(2n)\cap\operatorname{O}(2n)$ and taking its first $k$ columns. The frame $F$ can be viewed as a partial change of basis: for the $2n$-dimensional quadrature vector $\hat{R}$, $F^\mathsf{T}\hat{R}$ gives $k$ position operators, while $(-\Omega_n F)^\mathsf{T}\hat{R}$ gives the corresponding momentum operators.

For $a\geq 1$, define the covariance of a pure Gaussian state with squeezing parameter $a$ by
\begin{equation}
\Sigma_{F}^{\rm pure}
=\frac12\left[
\Id_{2n}+(a^{-1}-1)FF^{\mathsf T}+(a-1)(\Omega_n F)(\Omega_n F)^{\mathsf T}
\right].
\label{eq:sigma-frame}
\end{equation}
The covariance $\Sigma_F^{\rm pure}$ describes $k$ squeezed modes and $n-k$ vacuum modes, with $F$ specifying the squeezed frame and $\Omega_n F$ the anti-squeezed frame. For large $a$, the modes associated with $F$ are highly squeezed.

We now compare two nearby zero-mean Gaussian states with covariances $\Sigma_F^{\rm pure}$ and $\Sigma_F^{\rm pure} + \gamma FF^\mathsf{T}$, where $\gamma\geq 0$ is small. A Gaussian measurement with covariance seed $M$ produces outcome distributions $\mathcal{N}(0, C_F)$ and $\mathcal{N}(0, C_F + \gamma FF^\mathsf{T})$, where $C_F = \Sigma_F^{\rm pure} + M$. The parameter $\gamma$ adds noise only within the squeezed subspace $\operatorname{ran}F$, so the Fisher information with respect to $\gamma$ measures the sensitivity of the measurement outcomes to this variation. By \cref{rem:KL_fisher_relation}, its value at $\gamma=0$ is
\begin{equation}
\mathcal{I}_{F,M}(0) = \frac12\norm{F^\mathsf{T}C_F^{-1} F}_\F^2.
\end{equation}
\Cref{lem:quadratic_KL_bound} turns this local sensitivity into a quadratic upper bound on the KL divergence:
\begin{equation}
\KL\left(\mathcal{N}(0, C_F + \gamma F F^\mathsf{T})\Vert \mathcal{N}(0, C_F)\right)\leq \frac{\gamma^2}{4}\norm{C_F^{-1/2} F F^{\mathsf{T}}C_F^{-1/2}}_\F^2 = \frac{\gamma^2}{4} \norm{F^\mathsf{T}C_F^{-1} F}_\F^2.
\end{equation}
Equivalently, the KL divergence is at most $\frac{\gamma^2}{2}\mathcal{I}_{F,M}(0)$. This bound matches its leading quadratic term as $\gamma\to 0$ and, because $\gamma FF^\mathsf{T}\succeq 0$, holds for every $\gamma\geq 0$. Thus, bounding $\norm{F^\mathsf{T}C_F^{-1} F}_\F^2$ bounds the Fisher information with respect to $\gamma$ and limits the distinguishability of these local covariance variations within the highly squeezed subspace $\operatorname{ran}F$.

We now prove the following theorem.
\begin{theorem}
\label{thm:near-pure-uniform-covariance-bound}
Let $\Sigma_F^{\rm pure}$ be defined in \cref{eq:sigma-frame}, let $M$ be a physical covariance, and set $C_F = \Sigma_F^{\rm pure} + M$. Let $F$ be drawn from the invariant Haar measure on $\mathfrak{F}_{n, k}$, with $1\leq k\leq n$. Then,
\begin{equation}
\E_F \norm{F^{\mathsf T}C_F^{-1}F}_\F^2 \leq 16 \E_F \norm{G_F^{-1}}_\F^2,
\label{eq:deterministic}
\end{equation}
where $G_F$ is defined by
\begin{equation}
G_F\coloneqq F^{\mathsf T}\Pi_p F, \qquad \Pi_p \coloneqq  \begin{pmatrix}
    0_n & 0_n \\
    0_n & I_n
\end{pmatrix},
\label{eq:G-def}
\end{equation}
Consequently, for fixed $c\in(0,1)$ and $a\geq1$, we have
\begin{equation}
\sup_{M}
\E_F \Tr\left[ (F^{\mathsf{T}} C_F^{-1} F)^2\right]
\leq
\begin{cases}
\displaystyle 64\frac{n-1}{n-4}\leq256,
& k=1,\ n\geq5,\\[6pt]
80f_c^2k,
& 2\leq k\leq cn,\ n-k\geq5
\end{cases}.
\label{eq:main-bound}
\end{equation}
where $f_c$ depends only on $c$. In both cases, this yields an upper bound uniform over $M$ and $a$:
\begin{equation}
\sup_{M}
\E_F\norm{F^\mathsf{T} C_F^{-1} F}_\F^2
 =  O_c(k).
\end{equation}
\end{theorem}
Intuitively, $G_F$ indicates the alignment between the randomly oriented squeezed subspace of the state $\Sigma_F^{\rm pure}$ and the low-noise subspace of the measurement $M$. Small eigenvalues of $G_F$ correspond to good alignment between these subspaces, allowing information encoded in the squeezed subspace of $\Sigma_F^{\rm pure}$ to be extracted efficiently. To prove \cref{thm:near-pure-uniform-covariance-bound}, we first show that the eigenvalues of $G_F$ are rarely close to zero, thereby bounding the information obtainable on average.

\begin{lemma}
\label{lem:beta-dist-tail}
For every fixed $x\in\Sphere^{k-1}$,
\begin{equation}
x^{\mathsf T}G_Fx
=\lVert\Pi_pFx\rVert^2
\sim\operatorname{Beta}\!\left(\frac n2,\frac n2\right).
\label{eq:beta}
\end{equation}
Consequently, for $0<s\leq1/2$ and $n\geq 2$,
\begin{equation}
\Pr(x^{\mathsf T}G_Fx\leq s)\leq(4s)^{n/2}.
\label{eq:beta-tail}
\end{equation}
When $k=1$, $G_F$ is the scalar in \cref{eq:beta}; for $n>4$,
\begin{equation}
\E_FG_F^{-2}
=4\frac{n-1}{n-4}.
\label{eq:rank-one-moment}
\end{equation}
\end{lemma}
\begin{proof}
For fixed $x$, the vector $Fx$ is uniformly distributed on the unit sphere
$\Sphere^{2n-1}$.  Thus $\lVert\Pi_pFx\rVert^2$ is the squared length of
the projection of a uniform real unit vector onto an $n$-dimensional
subspace of $\mathbb{R}^{2n}$, which proves \cref{eq:beta}.  Its probability density $p(s)$ is
\begin{equation}
p(s) = \frac{1}{B(\frac{n}{2}, \frac{n}{2})}
s^{n/2-1}(1-s)^{n/2-1},
\qquad 0<s<1.
\end{equation}
where $B(\alpha, \beta)$ is the beta function. In the symmetric case, for $\alpha\geq 1$, $B(\alpha, \alpha)$ satisfies the following property:
\begin{equation}
B(\alpha, \alpha) = \int_{0}^{1} s^{\alpha - 1} (1 - s)^{\alpha - 1} ds \geq \frac{4^{1-\alpha}}{\alpha}, 
\end{equation}
Substitute $\alpha = n/2$ gives \cref{eq:beta-tail}.  

For $k=1$, the negative moment of the beta distribution is
\begin{equation}
\E X^{-2}
=\frac{(\alpha+\beta-1)(\alpha+\beta-2)}
{(\alpha-1)(\alpha-2)},
\qquad
X\sim\operatorname{Beta}(\alpha,\beta),
\end{equation}
and \cref{eq:rank-one-moment} follows by taking
$\alpha=\beta=n/2$.
\end{proof}

\begin{lemma}
\label{lem:net-GF}
Fix $c\in(0,1)$ and suppose $1\leq k\leq cn$ and $n-k\geq5$. Define $f_c$ by
\begin{equation}
f_c\coloneqq \exp\!\left[
\frac{2(\log4+c\log3)}{1-c}
\right].
\label{eq:fc}
\end{equation}
Then, with $Z_F\coloneqq \lambda_{\min}(G_F)$, for $0<t\leq1/8$, 
\begin{equation}
\Pr(Z_F\leq t)
\leq\min\{1,(f_ct)^{(n-k)/2}\},
\label{eq:net-tail}
\end{equation}
and
\begin{equation}
\E_F\norm{G_F^{-1}}_\F^2\leq5f_c^2k.
\label{eq:net-moment}
\end{equation}
\end{lemma}

\begin{proof}
Construct a $\sqrt{t}$-net $\mathcal N_t\subset\Sphere^{k-1}$ with $0< t\leq 1/8$. Its size $|\mathcal{N}_t|$ satisfies
\begin{equation}
|\mathcal N_t|
\leq\left(1+\frac2{\sqrt t}\right)^k
\leq\left(\frac3{\sqrt t}\right)^k.
\end{equation}
Let $L_F\coloneqq \Pi_pF$, so $G_F=L_F^{\mathsf T}L_F$ and $\norm{L_F}_{\op}\leq 1$. Let $x\in \Sphere^{k-1}$ be a unit eigenvector corresponding to the smallest eigenvalue of $G_F$. There exists $y\in \mathcal{N}_t$ satisfying $\norm{x - y} \leq \sqrt{t}$. On the event $Z_F\leq t$, we have
\begin{equation}
\norm{L_F y} \leq  \norm{L_F}_{\op} \norm{x-y} + \norm{L_F x} \leq 2\sqrt{t}.
\end{equation}
Therefore, $y^{\mathsf T}G_Fy\leq4t$. The union bound and \cref{lem:beta-dist-tail} give \cref{eq:net-tail}:
\begin{equation}\begin{aligned}
\Pr(Z_F\leq t) &\leq \Pr\left(\bigcup_{y\in \mathcal{N}_t} y^{\mathsf T}G_Fy  \leq 4t  \right)\leq \sum_{y\in \mathcal{N}_t} \Pr(y^{\mathsf T}G_Fy \leq 4t) \\
&\leq
\left(\frac3{\sqrt t}\right)^k
(16t)^{n/2} = 3^k16^{n/2}t^{(n-k)/2}\leq (f_c t)^{(n-k)/2}.
\end{aligned}\end{equation}

Next, we derive \cref{eq:net-moment} from the tail bound in \cref{eq:net-tail}. Since $0<Z_F\leq1$ almost surely and $(n-k)>4$,
\begin{equation}
\E_FZ_F^{-2}
=1+2\int_0^1t^{-3}\Pr(Z_F\leq t)\,dt.
\end{equation}
By $f_c\geq16$, we have $f_c^{-1}\leq \frac{1}{8}$. Splitting the integral at $f_c^{-1}$ and applying \cref{eq:net-tail} gives
\begin{equation}\begin{aligned}
\E_FZ_F^{-2}
&\leq1
+2\int_0^{f_c^{-1}}t^{-3}(f_ct)^{(n-k)/2}\,dt
+2\int_{f_c^{-1}}^{1}t^{-3}\,dt 
=f_c^2\left(1+\frac4{n-k-4}\right)
\leq5f_c^2.
\end{aligned}\end{equation}
Finally, $\norm{G_F^{-1}}_\F^2\leq kZ_F^{-2}$, proving
\cref{eq:net-moment}.
\end{proof}

\begin{proof}[Proof of \cref{thm:near-pure-uniform-covariance-bound}]
For every physical covariance $M$, there exists a pure covariance $M_{\rm p}\preceq M$. Replacing $M$ with $M_{\rm p}$ decreases $C_F$ and increases $F^{\mathsf T} C_F^{-1}F$, so we may take $M$ to be pure without loss of generality. Haar invariance also makes the target expectation independent of the passive orientation of $M$. We may therefore choose $M\coloneqq \frac12
\begin{pmatrix}
D^{-1}&0\\
0&D
\end{pmatrix}$, with $D\succeq I_n$ diagonal.

Next, we lower bound $\Sigma_F^{\rm pure}$ and $M$. Define
$\gamma\coloneqq 1-a^{-1}\in[0,1)$. We have
\begin{equation}\begin{aligned}
\Sigma_{F}^{\rm pure} \succeq\frac12(\Id_{2n}-\gamma F F^\mathsf{T}), \qquad
M \succeq \frac{1}{2}\Pi_p,
\end{aligned}\end{equation}
Hence
\begin{equation}
C_F \succeq\frac12
(\Id_{2n}+\Pi_p-\gamma FF^{\mathsf T}).
\label{eq:C-lower}
\end{equation}
Define:
\begin{equation}
A\coloneqq 2C_F + \gamma FF^\mathsf{T} \succeq \Id_{2n}+\Pi_p, \qquad H_F\coloneqq F^{\mathsf T}A^{-1}F \preceq \Id_k-\frac12G_F \preceq I_k.
\end{equation}
Inverse monotonicity, compression, and the Woodbury identity give
\begin{equation}
    \begin{aligned}
F^{\mathsf T}C_F^{-1}F
&=
2F^{\mathsf T}(A-\gamma FF^{\mathsf T})^{-1}F\\
&= 2F^{\mathsf T}\left(A^{-1} + \gamma A^{-1}F(I_k -\gamma  F^{\mathsf T}A^{-1}F)^{-1}F^{\mathsf T}A^{-1}\right)F \\
&= 2H_F(I_k + \gamma(I_k -\gamma H_F)^{-1}H_F) \\
&=2 H_F(I_k - \gamma H_F)^{-1} \\
&\preceq 2(I_k - H_F)^{-1} \\
&\preceq 4G_F^{-1}.
\label{eq:woodbury-reduction}
\end{aligned}
\end{equation}
This proves \cref{eq:deterministic}.  Consequently, we have:
\begin{equation}
\sup_M \E_F \norm{F^{\mathsf T} C_F^{-1}F}_\F^2\leq16 \E_F \norm{G_F^{-1}}_\F^{2}.
\end{equation}
For $k=1$ and $k\geq 2$, we apply \cref{lem:beta-dist-tail} and \cref{lem:net-GF}, respectively, giving
\begin{equation}
16\E_F \norm{G_F^{-1}}_\F^{2}
\leq
\begin{cases}
\displaystyle 64\frac{n-1}{n-4}\leq256,
& k=1,\ n\geq5,\\[6pt]
80f_c^2k,
& 2\leq k\leq cn,\ n-k\geq5
\end{cases}.
\end{equation}
This proves \cref{thm:near-pure-uniform-covariance-bound}.
\end{proof}

To cover the regime $2\leq n< 5$, we modify $\Sigma_F^{\rm pure}$ to contain $k$ highly squeezed modes and $n-k$ thermal modes:
\begin{equation}
    \Sigma_F^{\rm mix} = \frac{1}{2}aI_{2n} + \frac{1}{2}(a^{-1}-a)FF^\mathsf{T}.
    \label{eq:sigma-frame-thermal}
\end{equation}
When $k = n$, we have $\Sigma_F^{\rm mix} = \Sigma_F^{\rm pure}$. We now derive bounds analogous to \cref{thm:near-pure-uniform-covariance-bound} for the covariance with thermal ancillary modes in \cref{eq:sigma-frame-thermal}.
\begin{theorem}\label{thm:mixed-uniform-covariance-bound}
Let $a\geq2$, let $M$ be any $n$-mode measurement seed, and let $F\in\mathfrak{F}_{n,k}$. Set $C_F = \Sigma_F^{\rm mix} + M$, with $\Sigma_F^{\rm mix}$ defined in \cref{eq:sigma-frame-thermal}. Then there exists a pure covariance $B$ independent of $F$ such that
\begin{equation}\label{eq:cov_bound}
F^\mathsf{T} C_F^{-1}F\preceq(F^\mathsf{T} BF)^{-1}.
\end{equation}
Consequently, if $F$ is Haar-distributed,
\begin{enumerate}
\item If $k=n$, then
\begin{equation}\label{eq:cov_pure}
\mathbb{E}_F(F^\mathsf{T} C_F^{-1}F)\preceq 2I_n.
\end{equation}
\item If $k = 1$, and $n\geq 2$, then
\begin{equation}\label{eq:cov_mixed}
\mathbb{E}_F (F^\mathsf{T} C_F^{-1}F)^2 \leq 4.
\end{equation}
\end{enumerate}
\end{theorem}

\begin{lemma}\label{lem:sphere}
Let $A\succ0$ be a $d\times d$ matrix, and let $u$ be uniform on unit sphere $\Sphere^{d-1}$.
Then
\begin{equation}\mathbb{E}_u(u^\mathsf{T} Au)^{-d/2}=(\det A)^{-1/2}.\end{equation}
\end{lemma}

\begin{proof}
Evaluate the Gaussian integral in polar coordinates:
\begin{equation}\begin{aligned}
\frac{\pi^{d/2}}{\sqrt{\det A}}&=\int_{\mathbb{R}^d}e^{-x^\mathsf{T} Ax}\,\mathrm{d}x =\int_{\Sphere^{\mathrm{d} - 1}}\int_0^{+\infty}e^{-t^2u^\mathsf{T} Au}t^{d-1}\,\mathrm{d}t\mathrm{d}S(u) \\
&=\int_0^{+\infty}e^{-x}x^{d/2-1}\,\mathrm{d}x\int_{\Sphere^{d-1}}\frac{\mathrm{d}S(u)}{2(u^\mathsf{T} Au)^{d/2}}\\
&=\frac12\Gamma(d/2)\cdot\frac{2\pi^{d/2}}{\Gamma(d/2)}\cdot\mathbb{E}_u(u^\mathsf{T} Au)^{-d/2},
\end{aligned}\end{equation}
where we set $t\coloneqq(x/u^\mathsf{T} Au)^{1/2}$ and use the fact that the surface area of the $d-1$-sphere is $\frac{2\pi^{d/2}}{\Gamma(d/2)}$.
\end{proof}

\begin{lemma}\label{lem:restriction}
Let $B$ be a pure $n$-mode covariance, let $G\in\mathfrak F_{n,k}$, and let
\begin{equation}\mathcal{L}_G\coloneq(\operatorname{span}G\oplus\operatorname{span}(\Omega_n G))^\perp.\end{equation}
Define $B_G$ by
\begin{equation}\label{eq:B_G}
B_G\coloneq B-BG(G^\mathsf{T} BG)^{-1}G^\mathsf{T} B,
\end{equation}
Picking any orthonormal symplectic basis $K$ of $\mathcal{L}_G$, the reduced matrix $B_G^{\rm red} = K^\mathsf{T} B_G K$ is a pure covariance matrix of dimension $2(n-k)$. Consequently, $\det(B_G^{\rm red}) = 4^{-(n-k)}$.
\end{lemma}

\begin{proof}
The orthonormal symplectic basis $K$ is a  $2n\times 2(n-k)$ matrix satisfying
\begin{equation}K^\mathsf{T} K=I_{2(n-k)},\qquad K^\mathsf{T}\Omega_n K=\Omega_{n-k}.\end{equation}
Let $H\coloneq-\Omega_nG$. Then
\begin{equation}T\coloneq(G,K,H)\end{equation}
is an orthonormal basis of $\mathbb{R}^{2n}$, and in this basis
\begin{equation}T^\mathsf{T}\Omega_n T=
\begin{pmatrix}
0&0&I_k\\
0&\Omega_{n-k}&0\\
-I_k&0&0
\end{pmatrix}.
\end{equation}
Suppose that, in this basis,
\begin{equation}T^\mathsf{T} BT=
\begin{pmatrix}
B_{11}&B_{21}^\mathsf{T}&B_{31}^\mathsf{T}\\
B_{21}&B_{22}&B_{32}^\mathsf{T}\\
B_{31}&B_{32}&B_{33}
\end{pmatrix},
\end{equation}
Since $B\succ0$, we have $B_{11}\succ0$. Moreover,
\begin{equation}K^\mathsf{T} B_GK=K^\mathsf{T}(B-BG(G^\mathsf{T} BG)^{-1}G^\mathsf{T} B)K=B_{22}-B_{21}B_{11}^{-1}B_{21}^\mathsf{T}.\end{equation}
Since $B$ is a covariance matrix, $B+\frac{i}{2}\Omega_n\succeq0$, so $T^\mathsf{T}(B+\frac{i}{2}\Omega_n)T\succeq0$. In particular,
\begin{equation}\begin{pmatrix}
B_{11}&B_{21}^\mathsf{T}\\
B_{21}&B_{22}+\frac{i}{2}\Omega_{n-k}
\end{pmatrix}\succeq0.\end{equation}
Taking the Schur complement of the upper-left block gives
\begin{equation}B_{22}+\frac{i}{2}\Omega_{n-k}-B_{21}B_{11}^{-1}B_{21}^\mathsf{T}\succeq0.\end{equation}
Thus $K^\mathsf{T}B_G K$ is a valid covariance matrix on $n-k$ modes.

Let
\begin{equation}\widetilde B\coloneq
\begin{pmatrix}
B_{11}&B_{21}^\mathsf{T}\\
B_{21}&B_{22}
\end{pmatrix}
\end{equation}
be the submatrix of $T^\mathsf{T} BT$.
Then by Schur's formula $\det \widetilde B=\det B_{11}\det(K^\mathsf{T} B_GK)$.
On the other hand, by Jacobi's identity and $B^{-1} =4\Omega_n^\mathsf{T} B\Omega_n$, we have
\begin{equation}\begin{aligned}
    \det \widetilde B &=\det B\det(H^\mathsf{T} B^{-1}H) \\
    &=4^{-n}\det(4H^\mathsf{T}\Omega_n^\mathsf{T} B\Omega_nH)\\
    &=4^{-n}\det(4G^\mathsf{T} BG)\\
    &=4^{-(n-k)}\det B_{11},
\end{aligned}\end{equation}
where we used the fact that $B$ is a pure covariance matrix.
Hence $\det(K^\mathsf{T} B_G K)=4^{-(n-k)}$, implying $K^\mathsf{T} B_G K$ is pure.
\end{proof}

\begin{lemma}\label{lem:qf}
Let $B$ be a pure $n$-mode covariance, let $F$ be Haar on $\mathfrak{F}_{n,k}$, and define
\begin{equation}Q_F\coloneq(F^\mathsf{T} BF)^{-1}.\end{equation}
Then for every $x\in S^{k-1}$,
\begin{equation}\label{eq:Q_F_general}
\mathbb{E}_F(x^\mathsf{T} Q_Fx)^{n-k+1}=2^{(n-k + 1)}.
\end{equation}
Consequently:
\begin{enumerate}
\item If $k=n$, then
\begin{equation}\label{eq:Q_F_pure}
\mathbb{E}_FQ_F=2I_n.
\end{equation}
\item If $k = 1$, and $n\geq 2$, then
\begin{equation}\label{eq:Q_F_mixed}
\mathbb{E}_F Q_F^2\leq 4.
\end{equation}
\end{enumerate}
\end{lemma}

\begin{proof}
For the case $k = 1$, \cref{eq:Q_F_general} follows directly from \cref{lem:sphere}, using $\det(B)= 4^{-n}$ for pure covariance $B$.
For $k\geq 2$, the distribution of $F$ is invariant under right multiplication by $\operatorname{O}(k)$.
We may therefore take $x=e_1$ and write $F=(f,G)$, where $f$ is the first column and $G$ contains the remaining columns.
Conditional on $G$, $f$ is uniform on the unit sphere of
\begin{equation}\mathcal{L}_G=(\operatorname{span}G\oplus\operatorname{span}(\Omega_n G))^\perp,\end{equation}
which has dimension $2(n-k+1)$.
By the Schur complement formula, the $(1,1)$ entry of the inverse of the block matrix $F^\mathsf{T} BF$ is
\begin{equation}e_1^\mathsf{T} Q_Fe_1=\bigl(f^\mathsf{T} Bf-(f^\mathsf{T} BG)(G^\mathsf{T} BG)^{-1}(G^\mathsf{T} Bf)\bigr)^{-1}=(f^\mathsf{T} B_Gf)^{-1},\end{equation}
where $B_G$ is defined in \cref{eq:B_G}.
Let $B_G^{\rm red}$ be its compression to symplectic basis $K$ of $\mathcal{L}_G$, as defined in \cref{lem:restriction}, then $B_G^{\rm red}$ is a pure $n-k+1$-mode covariance with determinant $4^{-(n-k+1)}$. Thus, by \cref{lem:sphere}, conditional on $G$,
\begin{equation}\mathbb{E}_f(e_1^\mathsf{T} Q_Fe_1)^{n-k+1}=\mathbb{E}_f(f^\mathsf{T} B_Gf)^{-(n-k+1)}=\det(B_G^{\rm red})^{-1/2} = 2^{(n-k+1)}.\end{equation}
Averaging over $G$ gives \cref{eq:Q_F_general}.

If $k=n$, then $n-k+1=1$, so $\mathbb{E}_F(x^\mathsf{T} Q_Fx)=x^\mathsf{T}(\mathbb{E}_FQ_F)x=2$ for every $x\in \Sphere^{k-1}$, which proves \cref{eq:Q_F_pure}.

If $k = 1$, then $n-k+1 = n$, and $Q_F$ is a scalar. Jensen's inequality gives, for $n\geq 2$,
\begin{equation}
    \mathbb{E}_F Q_F^2 \leq (\mathbb{E}_F Q_F^{n})^{\frac{2}{n}} = 4.
\end{equation}
This proves \cref{eq:Q_F_mixed}.
\end{proof}

\begin{proof}[Proof of \cref{thm:mixed-uniform-covariance-bound}]
For every physical covariance $M$, there exists a pure covariance $M_{\rm p}\preceq M$. Replacing $M$ with $M_\mathrm{p}$ decreases $C_F$ and increases $F^\mathsf{T} C_F^{-1}F$.
Thus, it suffices to consider a pure covariance $M$.

Define
\begin{equation}
\gamma \coloneqq a-a^{-1},
\qquad
A\coloneqq 2C_F + \gamma FF^\mathsf{T} = 2M + aI_{2n},
\qquad
H_F\coloneqq F^\mathsf{T} A^{-1}F.
\end{equation}
Since \(A\succ aI_{2n}\) and \(F^\mathsf{T} F=I_k\), we have $0\prec H_F\prec a^{-1}I_k$. The Woodbury identity gives
\begin{equation}\begin{aligned}
    F^{\mathsf T}C_F^{-1}F
&=
2F^{\mathsf T}(A-\gamma FF^{\mathsf T})^{-1}F\\
&= 2F^{\mathsf T}\left(A^{-1} + \gamma A^{-1}F(I_k - \gamma F^{\mathsf T}A^{-1}F)^{-1}F^{\mathsf T}A^{-1}\right)F \\
& = 2 H_F(I_k - \gamma H_F)^{-1} \\
&\preceq 2a^{-1}(I_k - \gamma H_F)^{-1} \\
&= \left[\frac{a}{2}F^\mathsf{T}(I_{2n} - \gamma (2M + aI_{2n})^{-1})F\right]^{-1}.
\end{aligned}\end{equation}
Define
\begin{equation}
B\coloneqq \frac{a}{2}\bigl(I_{2n}-\gamma(2M+aI_{2n})^{-1}\bigr)=
\frac{a}{2}(2M+a^{-1}I_{2n})(2M+aI_{2n})^{-1}.
\end{equation}
Then
$F^\mathsf{T} C_F^{-1}F \preceq (F^\mathsf{T} BF)^{-1}.$
It remains only to check that \(B\) is a pure covariance. Write

$$
B=\frac{1}{2}\beta(2M),
\qquad
\beta(t)\coloneq
a\frac{t+a^{-1}}{t+a}
=
\frac{at+1}{t+a}.
$$
Since \(M\) is pure,
$\Omega_nM\Omega_n^\mathsf{T}=\frac{1}{4}M^{-1},$ while $\beta(t^{-1})=\beta(t)^{-1}$. 
Hence
\begin{equation}
\Omega_n^{\mathsf{T}}B\Omega_n=\frac{1}{2}\beta(\Omega_n^\mathsf{T} 2M \Omega_n)= \frac{1}{2}\beta((2M)^{-1}) = \frac{1}{2}(\beta(2M))^{-1}=\frac{1}{4}B^{-1}.
\end{equation}
Thus, \(B\) is a pure covariance matrix. The expectations in \cref{eq:cov_pure} and \cref{eq:cov_mixed} now follow from \cref{lem:qf}.
\end{proof}

\subsection{Mixed-state tomography}
\label{sec:mixed-lowerbound}
\begin{theorem}[Mixed-state Fano bound]
    \label{thm:mixed_state_fano_bound}
    For sufficiently large $n$, $E\geq 1$ and $\varepsilon \leq \frac{1}{98}$, any single-copy non-adaptive Gaussian measurement protocol that learns an $n$-mode zero-mean Gaussian state $\rho(0, \Sigma)$ with $\norm{\Sigma}_{\rm op} \leq E$ to trace distance $\varepsilon$ with success probability at least $2/3$ requires $N = \Omega\left(\frac{n^3 E^2}{\varepsilon^2}\right)$ samples. This applies even with the guarantee $1-\Tr(\rho^2) = O(\varepsilon)$.
\end{theorem}
\begin{proof}
Let $n \geq 14$ and $k = \floor{\frac{9n}{14}}$. We construct a hard family $\{\rho_{\alpha, F} = \rho(0, \Sigma_{\alpha, F})\}_{\alpha = 1}^{L}$ by adding small perturbations to the pure covariance $\Sigma_F^{\rm pure}$ defined in \cref{eq:sigma-frame}:
\begin{equation}
        \Sigma_{\alpha, F} = \Sigma_{F}^{\rm pure} + \frac{t}{2a} F P_{\alpha} F^{\mathsf T}.
        \label{eq:near-pure-covariance-family}
    \end{equation}
Here, $\{P_{\alpha}\}_{\alpha = 1}^{L}$ is a set of rank-$s$ projectors provided by the following lemma.
\begin{lemma}\label{lem:packing}
For $d\geq9$ and $s\coloneq\lfloor\frac d9\rfloor$, there are rank-$s$ projectors
\begin{equation}P_1,\ldots,P_L\in\mathbb{R}^{d\times d},\qquad \log L = \Omega(d^2),\end{equation}
such that every distinct pair satisfies
\begin{equation}\operatorname{tr}(P_\alpha P_\beta)\leq\frac s2.\end{equation}
\end{lemma}

\begin{proof}
Take $P_\alpha=U_\alpha U_\alpha^\mathsf{T}$ in \cite[Lemma 6.4]{Ashtiani2020}, with $r=\frac ds$. Since $\frac{d}{18}\leq s\leq \frac{d}{9}$, we have $9\le r\le18$, so the cited lemma gives $L$ projectors with $\log L=\Omega(d^2/r^2)=\Omega(d^2)$, and each distinct pair of projectors satisfy
\begin{equation}\operatorname{tr}(P_\alpha P_\beta)=\operatorname{tr}(U_\alpha U_\alpha^\mathsf{T} U_\beta U_\beta^\mathsf{T})=\|U_\alpha^\mathsf{T} U_\beta\|_{\mathrm{F}}^2\leq\frac s2.\end{equation}
\end{proof}
For all $\alpha$ and $F$, the covariance $\Sigma_{\alpha, F}$ satisfies 
\begin{equation}
    \norm{\Sigma_{\alpha, F}}_\op = \frac{1}{2}\max\left(a, \frac{1 + t}{a}, 1\right).
\end{equation}
Setting $a = 2E$ and $t \leq 3$ ensures that $\norm{\Sigma}_\op \leq E$.

We next show that this hard family is well separated in trace distance and has low impurity.
\begin{lemma}
\label{lem:near-pure-family-fano-guarantees}
For every $\alpha, F$ we have
\begin{equation}1 - \Tr(\rho_{\alpha, F}^{2}) \leq \frac{ts}{2}.\end{equation}
Furthermore, if $0\leq ts \leq 12$, for every $\beta\neq \alpha$
\begin{equation}D_{\mathrm{tr}}(\rho(0,\Sigma_{\alpha,F}),\rho(0,\Sigma_{\beta,F})) \geq \frac{ts}{24}.\end{equation}
\end{lemma}

\begin{proof}
For both $\rho(0,\Sigma_{\alpha,F})$ and $\rho(0,\Sigma_{\beta,F})$, apply the passive transformation that maps $F$ to the first $k$ position axes, followed by the common inverse squeezing on the first $k$ modes. Finally, trace out the remaining $n-k$ modes, which are in the vacuum and decoupled from the first $k$ modes. These operations do not increase trace distance and preserve purity.
For every $\alpha$, the resulting $k$-mode covariance is given by
\begin{equation}
    W_{\alpha}= \frac{1}{2}
\begin{pmatrix}
I_k+tP_{\alpha}&0\\
0&I_k
\end{pmatrix}.
\label{eq:reduced-unsqueezed-cov}
\end{equation}
The impurity of $\rho_{\alpha, F}$ can be bounded using the reduced state $\rho(0, W_{\alpha})$:
\begin{equation}
1 - \Tr(\rho_{\alpha, F}^2) = 1- \Tr(\rho^2(0, W_{\alpha})) = 1- (\det(2W_{\alpha}))^{-1/2} = 1 - (1 + t)^{-s/2} \leq \frac{ts}{2}.
\label{eq:mixed-purity-fano}
\end{equation}

Next, we lower bound the trace distance. Let $U_\alpha\in\mathbb{R}^{k\times(k-s)}$ have orthonormal columns spanning $\operatorname{ker}P_\alpha$.
Measure whether the corresponding $k-s$ modes are in the vacuum state.
Under $W_\alpha$, these modes are exactly in the vacuum state, so the event occurs with certainty.
Under $W_\beta$, the reduced covariance of the $k-s$ modes is
\begin{equation}
\frac{1}{2}\begin{pmatrix}
I_{k-s}+tU_\alpha^\mathsf{T} P_\beta U_\alpha&0\\
0&I_{k-s}
\end{pmatrix}.
\end{equation}
By \cref{lem:exact_Gaussian_state_fedility}, the probability of observing the vacuum is
\begin{equation}p_{\alpha,\beta}=\det\bigl(I_{k-s}+\frac{t}{2}U_\alpha^\mathsf{T} P_\beta U_\alpha\bigr)^{-1/2} \leq \left(1 + \frac{t}{2}\Tr(U_\alpha^\mathsf{T} P_\beta U_\alpha)\right)^{-1/2}.\end{equation}
Note that $0\preceq U_\alpha^\mathsf{T} P_\beta U_\alpha \preceq I_{k-s}$, and by Lemma~\ref{lem:packing},
\begin{equation}\operatorname{tr}U_\alpha^\mathsf{T} P_\beta U_\alpha=\operatorname{tr}((I_k-P_\alpha)P_\beta)=s-\operatorname{tr}(P_\alpha P_\beta)\geq\frac s2.\end{equation}
Since $0\leq x\leq 3$ implies $1 - (1 + x)^{-1/2} \geq \frac{1}{6}x$, for $0\leq ts \leq  12$ we have
\begin{equation}
1 - p_{\alpha, \beta} \geq 1 - \left(1 + \frac{ts}{4}\right)^{-\frac{1}{2}} \geq \frac{ts}{24}.
\end{equation}
The difference between the probabilities of a measurement event is bounded by the trace distance, i.e., $\Dtr(\rho_{\alpha, F}, \rho_{\beta, F}) \geq 1 - p_{\alpha, \beta}$, proving the result.
\end{proof}
We next upper bound the pairwise KL divergence, averaged over $F$, for any distinct pair $\alpha \neq \beta$ and any Gaussian measurement $M$.
\begin{lemma}\label{lem:mixed_lower}
For every $0<t\leq \frac{1}{2}$, every seed $M$, and every distinct pair $\alpha,\beta$ satisfy
\begin{equation}\mathbb{E}_FD_{\mathrm{KL}}\bigl(p_{\alpha,F}^M\|p_{\beta,F}^M\bigr) = O\left(\frac{t^2 k}{a^2}\right).\end{equation}
\end{lemma}

\begin{proof}
Let $H_{\alpha, \beta}\coloneq P_\alpha-P_\beta$ and $\gamma\coloneq t/2a$, and define the measurement outcome covariances $C_F = \Sigma_F + M$ and $C_{\alpha, F} = \Sigma_{\alpha, F} + M$.
Then
\begin{equation}C_{\alpha,F}-C_{\beta,F}=\gamma FH_{\alpha, \beta}F^\mathsf{T}.\end{equation}
Since $C_{\beta,F}\succeq C_F$, $C_{\beta,F}^{-1/2}C_FC_{\beta,F}^{-1/2}\preceq I_{2n}$, so $\|C_F^{1/2}C_{\beta,F}^{-1/2}\|_{\mathrm{op}}\leq1$.
Hence
\begin{equation}\begin{aligned}
\|C_{\beta,F}^{-1/2}(C_{\alpha,F}-C_{\beta,F})C_{\beta,F}^{-1/2}\|_{\mathrm{F}}^2&=\|\gamma(C_F^{1/2}C_{\beta,F}^{-1/2})^\mathsf{T} C_F^{-1/2}FH_{\alpha, \beta}F^\mathsf{T} C_F^{-1/2}(C_F^{1/2}C_{\beta,F}^{-1/2})\|_{\mathrm{F}}^2\\
&\leq\gamma^2\|(C_F^{1/2}C_{\beta,F}^{-1/2})^\mathsf{T}\|_{\mathrm{op}}^2\|C_F^{-1/2}FH_{\alpha, \beta}F^\mathsf{T} C_F^{-1/2}\|_{\mathrm{F}}^2\|(C_F^{1/2}C_{\beta,F}^{-1/2})\|_{\mathrm{op}}^2\\
&\leq\gamma^2\|C_F^{-1/2}FH_{\alpha, \beta}F^\mathsf{T} C_F^{-1/2}\|_{\mathrm{F}}^2\\
&=\gamma^2\|(F^\mathsf{T} C_F^{-1}F)^{1/2}H_{\alpha, \beta}(F^\mathsf{T} C_F^{-1}F)^{1/2}\|_{\mathrm{F}}^2\\
&\leq\gamma^2\|F^\mathsf{T} C_F^{-1}F\|_{\F}^2\|H_{\alpha, \beta}\|_{\mathrm{\op}}^2.
\end{aligned}\end{equation}
Moreover $C_F\succeq \frac{1}{2a}I_{2n}$, so $F^\mathsf{T} C_F^{-1}F\preceq 2aI_k$.
Since $\|H_{\alpha, \beta}\|_{\mathrm{op}}\leq1$,
\begin{equation}\begin{aligned}
\|C_{\beta,F}^{-1/2}(C_{\alpha,F}-C_{\beta,F})C_{\beta,F}^{-1/2}\|_{\mathrm{op}}&=\gamma\|C_{\beta,F}^{-1/2}(FH_{\alpha, \beta}F^\mathsf{T})C_{\beta,F}^{-1/2}\|_{\mathrm{op}}\\
&\leq\gamma\|C_{\beta,F}^{-1/2}F\|_{\mathrm{op}}\|H_{\alpha, \beta}\|_{\mathrm{op}}\|F^\mathsf{T} C_{\beta,F}^{-1/2}\|_{\mathrm{op}}\\
&=\gamma\|C_{\beta,F}^{-1/2}F\|_{\mathrm{op}}^2\|H_{\alpha, \beta}\|_{\mathrm{op}}\\
&=\gamma\|F^\mathsf{T} C_{\beta,F}^{-1}F\|_{\mathrm{op}}\|H_{\alpha, \beta}\|_{\mathrm{op}}\\
&\leq2\gamma a= t.
\end{aligned}\end{equation}
Choosing $t\leq \frac{1}{2}$ ensures that $\|C_{\beta,F}^{-1/2}(C_{\alpha,F}-C_{\beta,F})C_{\beta,F}^{-1/2}\|_{\mathrm{op}}\leq \frac{1}{2}$, so we can apply \cref{lem:quadratic_KL_bound} to obtain
\begin{equation}
D_{\mathrm{KL}}\bigl(p_{\alpha,F}^M\|p_{\beta,F}^M\bigr)\leq \frac{1}{2}\|C_{\beta,F}^{-1/2}(C_{\alpha,F}-C_{\beta,F})C_{\beta,F}^{-1/2}\|_{\mathrm{F}}^2\leq \frac{\gamma^2}{2}\|F^\mathsf{T} C_F^{-1}F\|_{\F}^2\|H_{\alpha, \beta}\|_{\op}^2.
\end{equation}
\Cref{thm:near-pure-uniform-covariance-bound} then gives
\begin{equation}\mathbb{E}_FD_{\mathrm{KL}}\bigl(p_{\alpha,F}^M\|p_{\beta,F}^M\bigr)\leq\frac{\gamma^2}{2}\mathbb{E}_F\|F^\mathsf{T} C_F^{-1}F\|_{\F}^2\|H_{\alpha, \beta}\|_{\op}^2 = O(\gamma^2 k) = O\left(\frac{t^2 k }{a^2}\right).\end{equation}
\end{proof}
To conclude the proof, for a prescribed trace-distance precision $\varepsilon \leq  \frac{1}{98}$,  choosing $t = 49 \varepsilon/ s$ simultaneously ensures that $t\leq \frac{1}{2s} \leq \frac{1}{2}$, such that \cref{lem:near-pure-family-fano-guarantees} guarantees
$\Dtr(\rho_{\alpha,F}, \rho_{\beta, F}) > 2\varepsilon$, and \cref{lem:mixed_lower} can be applied. Apply \cref{lem:nonadaptive_fano} and substituting the definitions of $k$, $s$, and $a$ gives:
\begin{equation}
    k= \floor{\frac{9n}{14}} = \Theta(n), \qquad s = \floor{\frac{k}{9}} = \Theta(k), \qquad a = 2E,
\end{equation}
which gives the following required number of samples for success probability at least $\frac{2}{3}$:
\begin{equation}
N  = \Omega\left(\frac{a^2\log L}{t^2 k}\right) = \Omega\left(\frac{s^2 k  a^2}{\varepsilon^2}\right) = \Omega\left(\frac{n^3 E^2}{\varepsilon^2}\right).
\end{equation}
Furthermore, \cref{eq:mixed-purity-fano} bounds the impurity of the family by
\begin{equation}
1 - \Tr(\rho_{\alpha, F}^2) \leq \frac{ts}{2} = O(\varepsilon).
\end{equation}
This shows that the lower bound holds even under the promise $1 - \Tr(\rho^2) = O(\varepsilon)$.
\end{proof}
We then apply Le Cam's two-point method to cover small $n$ and obtain the optimal dependence on $\delta$.
\begin{theorem}[Mixed-state Le Cam bound]
    \label{thm:mixed_state_lecam_bound}
    For $n\geq 2$, $E\geq 1$, $\delta\leq \frac{1}{3}$ and $\varepsilon\leq \frac{3}{25}$, any single-copy non-adaptive Gaussian measurement protocol that learns an $n$-mode zero-mean Gaussian state $\rho(0, \Sigma)$ with $\norm{\Sigma}_{\rm op} \leq E$ to trace distance $\varepsilon$ with success probability at least $1-\delta$ requires $N = \Omega\left(\frac{nE^2}{\varepsilon^2}\log\left(\delta^{-1}\right)\right)$ samples. For $n\geq 5$, this bound applies even with the guarantee $1-\Tr(\rho^2) = O(\varepsilon)$.
\end{theorem}
\begin{proof}
For $n\geq 5$, we use a construction similar to that in \cref{thm:mixed_state_fano_bound}. Let $k = \floor{n/5}$ and consider the two-point family
\begin{equation}
\Sigma_{0, F} = \Sigma_F^{\rm pure},\qquad \Sigma_{1, F} = \Sigma_{F}^{\rm pure} + \frac{t}{2a} F F^{\mathsf T}.
\label{eq:near-pure-covariance-twopoint-family}
\end{equation}
This corresponds to choosing the projectors $P_{\alpha}$ in \cref{eq:near-pure-covariance-family} as $P_0 = 0_k$ and $P_1 = I_k$. Their operator norms are given by:
\begin{equation}
    \norm{\Sigma_{0, F}}_\op = \frac{1}{2} \max(a, a^{-1}, 1), \qquad \norm{\Sigma_{1, F}}_\op = \frac{1}{2} \max\left(a, \frac{1 + t}{a}, 1\right).
\end{equation}
Setting $a = 2E$ and $t \leq 3$ ensures that $\norm{\Sigma_{\alpha, F}}_\op \leq E$ for both $\alpha \in \{0, 1\}$.

By the argument used to obtain \cref{eq:reduced-unsqueezed-cov}, it suffices to compute trace distance and impurity using the reduced $k$-mode covariances after inverse squeezing:
\begin{equation}
W_0 = \frac{1}{2}I_{2k}, \qquad W_1 = \frac{1}{2}\begin{pmatrix}
    (1 + t)I_k & 0 \\
    0 & I_k
\end{pmatrix}.
\end{equation}
The state $\rho_{0, F}$ is pure, while the impurity of $\rho_{1, F}$ is given by
\begin{equation}
    1 - \Tr(\rho_{1, F}^{2}) = 1 - \Tr(\rho(0, W_{1})^2) = 1 - \left(\det(2W_{1})\right)^{-1/2} = 1 - (1 + t)^{-k/2} \leq \frac{tk}{2}.
    \label{eq:mixed-purity-twopoint}
\end{equation}
Next, we bound the pairwise trace distance using fidelity: By \cref{lem:exact_Gaussian_state_fedility},
\begin{equation}
\begin{aligned}
\Dtr(\rho_{0, F}, \rho_{1, F}) &= \Dtr(\rho(0, W_{0}), \rho(0, W_{1})) \\
&\overset{(\romannumeral 1)}{\geq}  1 - F(\rho(0, W_{0}), \rho(0, W_{1})) \\
&\overset{(\romannumeral 2)}{=} 1 - (\det\left(W_{0} + W_1\right))^{-1/2} \\
&= 1 - \left(1 + \frac{t}{2}\right)^{-k/2} \geq 1 - \left(1 + \frac{tk}{2}\right)^{-1/2},
\end{aligned}    
\label{eq:mixed-two-point-trace-distance-reduction}
\end{equation}
where in (\romannumeral 1) we lower bound the trace distance by considering projective measurement onto pure state $\rho(0, W_{0})$, in (\romannumeral 2) we use \cref{lem:exact_Gaussian_state_fedility}. 

Since $0\leq x\leq3$ implies $1 - (1 + x)^{-1/2} \geq \frac{1}{6}x$, for $0\leq kt\leq 6$ we obtain
\begin{equation}
\Dtr(\rho_{0, F}, \rho_{1, F}) \geq 1 - \left(1 + \frac{tk}{2}\right)^{-1/2}\geq\frac{tk}{12}.
\end{equation}
Next, we upper bound the KL divergence between the outcome distributions of a Gaussian measurement $M$ on $\rho_{0, F}$ and $\rho_{1, F}$. These distributions are zero-mean Gaussians $p_{\alpha, F}^{M} = \mathcal{N}(0, C_{\alpha, F})$ with $C_{\alpha, F} = \Sigma_{\alpha, F} + M$. Since $C_{1,F} - C_{0, F} = \frac{t}{2a} F F^{\mathsf T} \succeq 0$, applying \cref{lem:quadratic_KL_bound} gives
\begin{equation}
    \KL\left(p_{1, F}^{M}\|p_{0, F}^{M}\right) \leq  \frac{1}{2}\norm{\frac{t}{2a}C_{0, F}^{-1/2} F F^{\mathsf T} C_{0, F}^{-1/2}}_\F^2  = \frac{t^2}{8a^2}\norm{F^{\mathsf T} C_{0, F}^{-1} F}_\F^2.
\end{equation}
Averaging over Haar-random $F$ and applying \cref{thm:near-pure-uniform-covariance-bound} gives
\begin{equation}
\E_F\KL\left(p_{1, F}^{M}\|p_{0, F}^{M}\right) \leq \frac{t^2}{8a^2}\E_F \norm{F^{\mathsf T} C_{0, F}^{-1} F}_\F^2 = O\left(\frac{t^2k}{a^2}\right).
    \label{eq:near-pure-twopoint-KL}
\end{equation}
To conclude the proof, for prescribed $\varepsilon \leq \frac{3}{25}$, choosing $t = \frac{25\varepsilon}{k}$ simultaneously ensures that $t\leq 3$ and $\Dtr(\rho_{\alpha, F}, \rho_{\beta, F}) > 2\varepsilon$. Applying \cref{lem:nonadaptive_lecam} and substituting $a = 2E$ and $k = \floor{n/5} = \Theta(n)$ gives the sample complexity $N$, with the following dependence on $\delta$ for all $n\geq 5$, even under the promise $1 - \Tr(\rho^2) = O(\varepsilon)$:
\begin{equation}
N = \Omega\left(\frac{a^2}{t^2 k}\log\left(\frac{1}{4\delta(1 - \delta)}\right)\right)= \Omega\left(\frac{n E^2}{\varepsilon^2}\log(\delta^{-1})\right).
\end{equation}

For $2\leq n<5$, let $k = 1$, so that $F$ is a column vector. Replace $\Sigma_F^{\rm pure}$ by $\Sigma_F^{\rm mix}$, which replaces the $n-k$ ancillary vacuum modes with thermal modes. The two-point family becomes
\begin{equation}
\Sigma_{0, F} =  \Sigma_F^{\rm mix}, \qquad \Sigma_{1, F} =  \Sigma_F^{\rm mix} + \frac{t}{2a}F F^{\mathsf T}, 
\label{eq:mixed-covariance-two-point}
\end{equation}
Fixing $a = 2E$ and $t\leq 3$ again ensures that $\norm{\Sigma_{\alpha, F}}_\op \leq E$ for both $\alpha \in \{0, 1\}$. The relation $C_{\alpha, F} = \Sigma_{\alpha, F} + M$ still holds. 

Applying passive rotation, inverse squeezing, and tracing out the decoupled thermal modes preserve trace distance, so the analysis in \cref{eq:mixed-two-point-trace-distance-reduction} remains valid. For the average KL divergence, \cref{thm:mixed-uniform-covariance-bound} gives
\begin{equation}
\E_F\KL\left(p_{1, F}^{M}\|p_{0, F}^{M}\right) \leq \frac{t^2}{8a^2}\E_F \norm{F^{\mathsf T} C_{0, F}^{-1} F}_\F^2 = O\left(\frac{t^2}{a^2}\right).
\end{equation}
Again choose $t = 25\varepsilon$ so that $\Dtr(\rho_{\alpha, F}, \rho_{\beta, F}) > 2\varepsilon$. Applying \cref{lem:nonadaptive_lecam} shows that, for $2\leq n< 5$, learning general mixed states requires
\begin{equation}
N = \Omega\left(\frac{a^2}{t^2}\log\left(\frac{1}{4\delta(1 - \delta)}\right)\right) = \Omega\left(\frac{E^2}{\varepsilon^2}\log(\delta^{-1})\right).
\end{equation}
Merging the two regimes $2\leq n< 5$ and $n\geq 5$ gives the final lower bound $N = \Omega\left(\frac{n E^2}{\varepsilon^2}\log(\delta^{-1})\right)$ for learning general mixed states with $n\geq 2$.
\end{proof}

\subsection{Nearest-pure-state learning}
\label{sec:nearest-lowerbound}
\begin{theorem}[Nearest-pure-state Fano bound]
    \label{thm:nearest_pure_state_fano_bound}
    For sufficiently large $n$, $E\geq 1$ and $\varepsilon \leq \frac{1}{120}$, any single-copy non-adaptive Gaussian measurement protocol that learns the nearest pure state of an $n$-mode zero-mean Gaussian state $\rho(0, \Sigma)$ with $\norm{\Sigma}_{\rm op} \leq E$ to trace distance $\varepsilon$ with success probability at least $2/3$ requires $N = \Omega\left(\frac{n^2 E^2}{\varepsilon^2}\right)$ samples. This applies even with the guarantee $1-\Tr(\rho^2) = O(\sqrt{n}\varepsilon)$.
\end{theorem}
\begin{proof}
    We use the hard family defined in \cref{eq:near-pure-covariance-family}. As in \cref{thm:mixed_state_fano_bound}, let $n \geq 14$, $k = \floor{9n/14}$, and $s = \floor{k/9}$. For an arbitrary measurement $M$, \cref{lem:mixed_lower} gives
    \begin{equation}
    \mathbb{E}_FD_{\mathrm{KL}}\bigl(p_{\alpha,F}^M\|p_{\beta,F}^M\bigr) = O\left(\frac{t^2 k}{a^2}\right).
    \end{equation}
    Let $\rho_{\mathrm{p}, \alpha, F} \coloneqq \rho(0, \Sigma_{\mathrm{p}, \alpha, F})$ be the nearest pure state to $\rho_{\alpha, F}$. It remains to choose $t$ so that $\Dtr(\rho_{\mathrm{p}, \alpha, F}, \rho_{
    \mathrm{p}, \beta, F}) > 2\varepsilon$. By \cref{lem:principle_eigenstate_gaussian}, for every $\alpha$, the covariance of the nearest pure state $\Sigma_{\mathrm{p}, \alpha, F}$ is
    \begin{equation}
    \Sigma_{\mathrm{p}, \alpha, F} = \Sigma_F^{\rm pure} + \frac{a^{-1}}{2}((1 + t)^{1/2} - 1)FP_\alpha F^\mathsf{T} + \frac{a}{2}((1 + t)^{-1/2} - 1) (\Omega_n F) P_\alpha (\Omega_n F)^\mathsf{T}.
    \end{equation}
    As in the proof of \cref{thm:mixed_state_fano_bound}, apply the passive transformation that maps $F$ to the first $k$ position axes, followed by the common inverse squeezing on the first $k$ modes. Tracing out the remaining $n-k$ vacuum modes, which are decoupled from the first $k$ modes, preserves trace distance. The resulting reduced covariances are
    \begin{equation}
        W_{\mathrm{p}, \alpha, F} = \frac{1}{2}\begin{pmatrix}
        I_k + ((1 + t)^{1/2} - 1)P_{\alpha} & 0 \\
        0 & I_k + ((1 + t)^{-1/2} - 1)P_{\alpha}
        \end{pmatrix}.
        \label{eq:reduced-unsqueezed-cov-nearest}
    \end{equation}
    Using the relation between trace distance and fidelity for pure states, we have
    \begin{equation}\begin{aligned}
        \Dtr^2(\rho_{\mathrm{p}, \alpha, F}, \rho_{\mathrm{p}, \beta, F}) &= \Dtr^2(\rho(0, W_{\mathrm{p}, \alpha}), \rho(0, W_{\mathrm{p}, \beta})) = 1 - F(\rho(0, W_{\mathrm{p}, \alpha}), \rho(0, W_{\mathrm{p}, \beta})).
    \end{aligned}\end{equation}
    Let $\tau_\pm = (1 + t)^{\pm 1/2} - 1$. By \cref{lem:exact_Gaussian_state_fedility} and $\tau_+\tau_- = -(\tau_+ + \tau_-)$, we have
    \begin{equation}\begin{aligned}
        F(\rho(0, W_{\mathrm{p}, \alpha}), \rho(0, W_{\mathrm{p}, \beta}))&= \left(\det( W_{\mathrm{p}, \alpha} +  W_{\mathrm{p}, \beta})\right)^{-\frac{1}{2}} \\
        &= \det\begin{pmatrix}
            I_k + \frac{\tau_+}{2}(P_{\alpha} + P_{\beta}) & 0 \\
            0 & I_k + \frac{\tau_-}{2}(P_{\alpha} + P_{\beta})
        \end{pmatrix}^{-\frac{1}{2}} \\
        & = \det\left(I_k + \frac{\tau_+ + \tau_-}{2}(P_{\alpha} + P_{\beta}) + \frac{\tau_+\tau_-}{4}(P_\alpha + P_\beta)^2\right)^{-\frac{1}{2}} \\
        & = \det\left(I_k + \frac{\tau_+ + \tau_-}{4}(P_\alpha - P_\beta)^2\right)^{-\frac{1}{2}} \\
        & \leq \left(1 + \frac{\tau_+ + \tau_-}{4}\Tr(P_\alpha - P_\beta)^2\right)^{-\frac{1}{2}} \\
        & \leq \left(1 + \frac{\tau_+ + \tau_-}{4}s\right)^{-\frac{1}{2}}.
    \end{aligned}\end{equation}
    Using the following inequality, valid for all $0\leq t\leq 1$,
    \begin{equation}
    \tau_+ + \tau_-  = (1 + t)^{1/2} + (1 + t)^{-1/2} - 2 \geq \frac{1}{9}t^2,
    \end{equation}
    together with $1 - (1 + x)^{-1/2} \geq \frac{1}{6}x$ for all $0\leq x\leq3$, we obtain, for $0\leq t \leq \min(1, \sqrt{108/s})$,
    \begin{equation}\begin{aligned}
        \Dtr^2(\rho_{\mathrm{p}, \alpha, F}, \rho_{\mathrm{p}, \beta, F}) &\geq1 - F(\rho(0, W_{\mathrm{p}, \alpha}), \rho(0, W_{\mathrm{p}, \beta})) \\
        &\geq  1 - \left(1 + \frac{(\tau_+ + \tau_-)s}{4}\right)^{-\frac{1}{2}} \\
        &\geq 1 - \left(1 + \frac{t^2s}{36}\right)^{-\frac{1}{2}} \\
        &\geq \frac{t^2 s}{216}.
    \end{aligned}\end{equation}
    
    We then apply Fano's method as in \cref{lem:nonadaptive_fano}. Any non-adaptive protocol that learns the nearest pure state with probability at least $2/3$ enables communication with success probability at least $\frac{2}{3}$. This requires $N$ to satisfy
    \begin{equation}
    N \geq \frac{\log L}{3\kappa}, \quad \kappa = \sup_{M} \max_{\alpha\neq \beta}\mathbb{E}_FD_{\mathrm{KL}}\bigl(p_{\alpha,F}^M\|p_{\beta,F}^M\bigr).
    \end{equation}
    To conclude the proof, for prescribed $\varepsilon \in (0, \frac{1}{120}]$, choosing 
    $t = 30\frac{\varepsilon}{\sqrt{s}}$ guarantees $\Dtr(\rho_{\mathrm{p}, \alpha, F}, \rho_{\mathrm{p}, \beta, F}) > 2\varepsilon$ and conditions for the KL divergence bound in \cref{lem:mixed_lower}. 
    Substituting $k = \floor{\frac{9n}{14}} = \Theta(n)$, $s = \floor{\frac{k}{9}}$, and $a = 2E$ gives
    \begin{equation}
    N  = \Omega\left(\frac{a^2}{t^2 k}\log L\right) = \Omega\left(\frac{s k  a^2}{\varepsilon^2}\right) = \Omega\left(\frac{n^2 E^2}{\varepsilon^2}\right).
    \end{equation}
    Furthermore, \cref{eq:mixed-purity-fano} bounds the impurity of the state family by
\begin{equation}
1 - \Tr(\rho_{\alpha, F}^2) \leq \frac{tk}{18} = O(\sqrt{n}\varepsilon).
\end{equation}
This shows that the lower bound holds even under the promise $1 - \Tr(\rho^2) = O(\sqrt{n}\varepsilon)$.
\end{proof}

\begin{theorem} [Nearest-pure-state Le Cam bound]
    \label{thm:nearest_pure_state_lecam_bound}
    For $n\geq 2$, $E\geq 1$, $\delta\leq \frac{1}{3}$ and $\varepsilon\leq \frac{1}{30}$, any single-copy non-adaptive Gaussian measurement protocol that learns the nearest pure state of an $n$-mode zero-mean Gaussian state $\rho(0, \Sigma)$ with $\norm{\Sigma}_{\rm op} \leq E$ to trace distance $\varepsilon$ with success probability at least $1-\delta$ requires $N = \Omega\left(\frac{E^2}{\varepsilon^2}\log\left(\delta^{-1}\right)\right)$ samples. For $n\geq 5$, this bound applies even with the guarantee $1-\Tr(\rho^2) = O(\sqrt{n}\varepsilon)$.
\end{theorem}
\begin{proof}
We use the same hard family as in \cref{thm:mixed_state_lecam_bound}. For $n\geq 5$, let $k = \floor{\frac{n}{5}}$ and consider the two-point family in \cref{eq:near-pure-covariance-twopoint-family}. By \cref{eq:near-pure-twopoint-KL}, for any Gaussian measurement seed $M$, the average KL divergence is bounded by
\begin{equation}
\E_F\KL\left(p_{1, F}^{M}\|p_{0, F}^{M}\right) = O\left(\frac{t^2k}{a^2}\right).
\end{equation}
It remains to choose $t$ so that the nearest pure states of the two-point family are sufficiently separated in trace distance. Let $\rho_{\mathrm{p}, \alpha, F} = \rho(0, \Sigma_{\mathrm{p, \alpha, F}})$ be the nearest pure state to $\rho_{\alpha, F}$. Then
\begin{equation}
    \Sigma_{\mathrm{p}, 0, F} = \Sigma_F^{\rm pure}, \qquad \Sigma_{\mathrm{p}, 1, F} = \Sigma_F^{\rm pure} + \frac{a^{-1}}{2}((1 + t)^{1/2} - 1)FF^\mathsf{T} + \frac{a}{2}((1 + t)^{-1/2} - 1) (\Omega_n F)(\Omega_n F)^\mathsf{T}.
    \label{eq:nearest-pure-covariance-twopoint-family}
\end{equation}
This corresponds to replacing the projectors $P_\alpha$ in the proof of \cref{thm:nearest_pure_state_fano_bound} by $P_0 = 0_k$ and $P_1 = I_k$. By the argument used to obtain \cref{eq:reduced-unsqueezed-cov-nearest}, it suffices to consider the reduced k-mode covariances after inverse squeezing:
\begin{equation}
    W_{\mathrm{p}, 0} = \frac{1}{2}I_{2k}, \qquad W_{\mathrm{p}, 1} = \frac{1}{2}\begin{pmatrix}
        (1 + t)^{1/2}I_k & 0 \\
        0 & (1 + t)^{-1/2} I_k
    \end{pmatrix}.
\end{equation}
The relation between trace distance and fidelity for pure states, together with \cref{lem:exact_Gaussian_state_fedility}, gives
\begin{equation}\begin{aligned}
\Dtr^2(\rho_{\mathrm{p}, 0, F}, \rho_{\mathrm{p}, 1, F}) &= \Dtr^2(\rho(0, W_{\mathrm{p}, 0}), \rho(0, W_{\mathrm{p}, 1})) \\
&= 1 - F(\rho(0, W_{\mathrm{p}, 0}), \rho(0, W_{\mathrm{p}, 1})) \\
&= 1 - (\det\left(W_{\mathrm{p}, 0} + W_{\mathrm{p}, 1}\right))^{-1/2} \\
&= 1 - \left(1 + \frac{1}{4}\left((1 + t)^{\frac{1}{2}} + (1 + t)^{-\frac{1}{2}} - 2\right)\right)^{-k/2} \\
&\geq 1 - \left(1 + \frac{t^2k}{36}\right)^{-1/2},
\end{aligned}\end{equation}    
where the last inequality uses $(1 + t)^{\frac{1}{2}} + (1 + t)^{-\frac{1}{2}} - 2\geq \frac{1}{9}t^2$ for $0\leq t\leq 1$. Applying $1 - (1 + x)^{-\frac{1}{2}} \geq \frac{1}{6}x$ for $0\leq x\leq 3$ gives, for $t \leq \min(1, \frac{\sqrt{108}}{\sqrt{k}})$,
\begin{equation}
\Dtr^2(\rho_{\mathrm{p}, 0, F}, \rho_{\mathrm{p}, 1, F}) \geq \frac{t^2 k }{216}.
\label{eq:nearest-pure-twopoint-tracedist}
\end{equation}

We then apply Le Cam's two-point method as in \cref{lem:nonadaptive_lecam}. Any non-adaptive protocol that learns the nearest pure state with probability at least $1 - \delta$ enables a binary test with success probability at least $1 - \delta$. This requires $N$ to satisfy
\begin{equation}
    N \geq \frac{1}{\kappa} \log\left(\frac{1}{4\delta(1 - \delta)}\right), \qquad \kappa = \sup_{M} \mathbb{E}_FD_{\mathrm{KL}}\bigl(p_{1,F}^M\|p_{0,F}^M\bigr).
\end{equation}

To conclude the proof, for prescribed $\varepsilon\leq\frac{1}{30}$, choosing $t = \frac{30\varepsilon}{\sqrt{k}}$ makes $\Dtr(\rho_{\mathrm{p}, 0, F}, \rho_{\mathrm{p}, 1, F}) > 2\varepsilon$. Substituting $k = \floor{\frac{n}{5}}$, $t = 30\frac{\varepsilon}{\sqrt{k}}$, $a = 2E$, we have:
\begin{equation}
N = \Omega\left(\frac{a^2}{t^2 k}\right)\log\left(\frac{1}{4\delta(1 - \delta)}\right) = \Omega\left(\frac{E^2}{\varepsilon^2}\log(\delta^{-1})\right).
\end{equation}
Applying the purity bound in \cref{eq:mixed-purity-twopoint} gives:
\begin{equation}
1 - \Tr(\rho_{1, F}^{2})\leq \frac{tk}{2} = O(\sqrt{n}\varepsilon).
\end{equation}
Hence the lower bound holds even with the promise $1 - \Tr(\rho^2) = O(\sqrt{n}\varepsilon)$.

For $2\leq n < 5$, we use the thermalized family defined in \cref{eq:mixed-covariance-two-point}. Applying \cref{thm:mixed-uniform-covariance-bound} gives:
\begin{equation}
\E_F\KL\left(p_{1, F}^{M}\|p_{0, F}^{M}\right) = O\left(\frac{t^2}{a^2}\right).
\end{equation}
The $n-k$ ancillary modes are in an isotropic thermal state, whose nearest pure state is the vacuum. Thus, the covariance of the nearest pure state has the same form as in \cref{eq:nearest-pure-covariance-twopoint-family}, with $k = 1$, and the trace-distance lower bound in \cref{eq:nearest-pure-twopoint-tracedist} remains applicable. Choosing $t = 30\varepsilon$ gives $\Dtr(\rho_{\mathrm{p}, 0, F}, \rho_{\mathrm{p}, 1, F}) > 2\varepsilon$. Applying the same two-point analysis as in the $n\geq 5$ case gives the following bound for $2\leq n<5$:
\begin{equation}
N = \Omega\left(\frac{a^2}{t^2} \log\left(\frac{1}{4\delta(1 - \delta)}\right)\right) = \Omega\left(\frac{E^2}{\varepsilon^2}\log(\delta^{-1})\right).
\end{equation}
Combining the regimes $2\leq n<5$ and $n\geq 5$ gives the lower bound $N = \Omega\left(\frac{E^2}{\varepsilon^2}\log(\delta^{-1})\right)$ for learning the nearest pure state of a general mixed Gaussian state with $n\geq 2$.
\end{proof}

\subsection{Pure-state tomography}
\label{sec:pure-lowerbound}
\begin{theorem}[Pure-state Fano bound]
    \label{thm:pure_state_fano_bound}
    For $n\geq 9$, $E\geq 1$ and $\varepsilon\leq \frac{1}{112}$, any single-copy non-adaptive Gaussian measurement protocol that learns an $n$-mode zero-mean pure Gaussian state $\rho(0, \Sigma)$ with $\norm{\Sigma}_{\rm op} \leq E$ to trace distance $\varepsilon$ with success probability at least $2/3$ requires $N = \Omega\left(\frac{n^2 E}{\varepsilon^2}\right)$ samples.
\end{theorem}
\begin{proof}
Set $s\coloneq\lfloor n/9\rfloor$, and let $P_1,\ldots,P_L$ be the rank-$s$ packing from Lemma~\ref{lem:packing} in dimension $n$. Define involutions
\begin{equation}\Gamma_\alpha\coloneq2P_\alpha-I_n,\qquad\Gamma_\alpha^\mathsf{T}=\Gamma_\alpha,\qquad\Gamma_\alpha^2=I_n.\end{equation}
For an angle $t\geq0$, define the passive symplectic matrix
\begin{equation}R_\alpha(t)\coloneq
\begin{pmatrix}
\cos tI_n&-\sin t\Gamma_\alpha\\
\sin t\Gamma_\alpha&\cos tI_n
\end{pmatrix}.
\end{equation}
Let $F$ be Haar-distributed on $\mathfrak{F}_{n,n}$ and set
\begin{equation}K_F\coloneq(F,-\Omega_nF),\end{equation}
which is passive and symplectic.
Hence
\begin{equation}\label{eq:K_F_orthogonal}
I_{2n}=K_FK_F^\mathsf{T}=FF^\mathsf{T}-\Omega_n FF^\mathsf{T}\Omega_n.
\end{equation}
Set
\begin{equation}D_a\coloneqq
\frac{1}{2}\begin{pmatrix}
a^{-1}I_n&0\\
0&aI_n
\end{pmatrix},
\end{equation}
and define
\begin{equation}\label{eq:Sigma_alpha_F}
\Sigma_{\alpha,F}\coloneq K_FR_\alpha(t)D_aR_\alpha(t)^\mathsf{T} K_F^\mathsf{T}.
\end{equation}
Every $\Sigma_{\alpha,F}$ is pure because it is obtained from the pure squeezed covariance $D_a$ by passive symplectic congruences. Since $K_F$ and $R_\alpha(t)$ are both passive, $\norm{\Sigma_{\alpha, F}}_\op = \norm{D_a}_\op = \frac{1}{2}a$, and hence $a = 2E$.

A direct multiplication gives, in the $K_F$ basis,
\begin{equation}\label{eq:pure_expand}
R_\alpha(t)D_aR_\alpha(t)^\mathsf{T}=
\frac{1}{2}\begin{pmatrix}
uI_n&-v\Gamma_\alpha\\
-v\Gamma_\alpha&wI_n
\end{pmatrix},
\end{equation}
where
\begin{equation}u\coloneq a^{-1}\cos^2t+a\sin^2t,\qquad w\coloneq a^{-1}\sin^2t+a\cos^2t,\qquad v\coloneq(a-a^{-1})\sin t\cos t.\end{equation}
We have
\begin{equation}\label{eq:purity}
uw-v^2=1.
\end{equation}

\begin{lemma}\label{lem:pure_fidelity}
For distinct $\alpha,\beta$, set $H_{\alpha,\beta}\coloneq\Gamma_\alpha-\Gamma_\beta$.
Then $\norm{H_{\alpha,\beta}}_{\mathrm{op}}\leq2$, $\norm{H_{\alpha, \beta}}^2_\F \geq 4s$, and 
\begin{equation}\label{eq:pure_fidelity}
F(\rho(0,\Sigma_{\alpha,F}),\rho(0,\Sigma_{\beta,F}))=\det\Bigl(I_n+\frac{v^2}{4}H_{\alpha,\beta}^2\Bigr)^{-1/2}.
\end{equation}
\end{lemma}

\begin{proof}
Since $H_{\alpha,\beta}=2(P_\alpha-P_\beta)$, where $P_\alpha$ and $P_\beta$ are the projectors from \cref{lem:packing}, we have
\begin{equation}
    \norm{H_{\alpha,\beta}}_{\mathrm{op}}\leq2, \qquad \norm{H_{\alpha, \beta}}^2_\F = 4\Tr(P_{\alpha}^2 + P_{\beta}^2 - 2P_\alpha P_\beta)= 8(s - \Tr(P_\alpha P_\beta)) \geq 4s.
\end{equation}
To prove \cref{eq:pure_fidelity}, apply \cref{lem:exact_Gaussian_state_fedility} after removing the common passive transformation $K_F$. Using \cref{eq:pure_expand}, we obtain
\begin{equation}
F\left(
\rho(0, \Sigma_{\alpha, F}), \rho(0, \Sigma_{\beta, F})\right) = \det(\Sigma_{\alpha, F} + \Sigma_{\beta, F})^{-1/2} = \det
\begin{pmatrix}
uI_n&-\frac{1}{2}v(\Gamma_\alpha+\Gamma_\beta)\\
-\frac{1}{2}v(\Gamma_\alpha+\Gamma_\beta)&wI_n
\end{pmatrix}^{-1/2}.
\end{equation}
By Schur's complement, its determinant is
\begin{equation}\det(uwI_n-\frac{1}{4}v^2(\Gamma_\alpha+\Gamma_\beta)^2)=\det(I_n+v^2(I_n-\frac{1}{4}(\Gamma_\alpha+\Gamma_\beta)^2))=\det\Bigl(I_n+\frac{v^2}{4}(\Gamma_\alpha-\Gamma_\beta)^2\Bigr),\end{equation}
where we have used \cref{eq:purity}.
Substitution into \cref{lem:exact_Gaussian_state_fedility} gives \cref{eq:pure_fidelity}.
\end{proof}
Next, we show that the hard family is well separated in trace distance.
\begin{lemma}
\label{lem:pure-trace-distance}
For every distinct pair $\alpha,\beta$ and every $F$, if $t\leq\frac{1}{2a\sqrt{n}}$,
\begin{equation}D_{\mathrm{tr}}(\rho(0,\Sigma_{\alpha,F}),\rho(0,\Sigma_{\beta,F}))\geq  \sqrt{\frac{n}{768}}at.\end{equation}
\end{lemma}

\begin{proof}
For $a\geq2$ and $0\leq t\leq\frac{1}{2a\sqrt{n}}\leq\frac14$, we bound $v$ as follows:
\begin{equation}\begin{aligned}
    v&=(a-a^{-1})\sin t\cos t\geq\frac34a\cdot\frac t2=\frac38at\geq0, \\
    v&=(a-a^{-1})\sin t\cos t\leq at\leq\frac12.
\end{aligned}\end{equation}
We have $\det(I + A)\geq 1 + \Tr(A)$ for all $A\succeq 0$. Using $1 - (1 + x)^{-1/2} \geq \frac{1}{6}x$ for $0\leq x\leq 3$, we obtain from \cref{lem:pure_fidelity}
\begin{equation}1 - F(\rho(0,\Sigma_{\alpha,F}),\rho(0,\Sigma_{\beta,F}))\geq 1 - \left(1 + \Tr\Bigl(\frac{v^2}{4}H_{\alpha,\beta}^2\Bigr)\right)^{-\frac{1}{2}} \geq \frac{v^2}{24}\norm{H_{\alpha, \beta}}^2_\F \geq \frac{1}{6}sv^2 \geq \frac{n}{768} a^2t^2
.\end{equation}
Where we use $s = \floor{\frac{n}{9}}\geq \frac{n}{18}$ for $n\geq 9$. This implies
\begin{equation}D_{\mathrm{tr}}^2(\rho(0,\Sigma_{\alpha,F}),\rho(0,\Sigma_{\beta,F}))=1-F(\rho(0,\Sigma_{\alpha,F}),\rho(0,\Sigma_{\beta,F}))\gtrsim na^2t^2,\end{equation}
proving the result.
\end{proof}

Fix an arbitrary measurement seed $M$.
After rescaling, the distribution under hypothesis $\alpha$ is
\begin{equation}p_{\alpha,F}^M=\mathcal{N}(0,C_{\alpha,F}),\qquad C_{\alpha,F}\coloneq M+\Sigma_{\alpha,F}.\end{equation}
By \cref{eq:K_F_orthogonal},
\begin{equation}M+K_FD_aK_F^\mathsf{T}=M+\frac{1}{2}a^{-1}FF^\mathsf{T}-\frac{1}{2}a\Omega_n FF^\mathsf{T}\Omega_n=M+\frac{1}{2}aI_{2n}-\frac{1}{2}(a-a^{-1})FF^\mathsf{T}=C_F,\end{equation}
where $C_F$ is the covariance defined in \cref{thm:mixed-uniform-covariance-bound} with $k=n$.

\begin{lemma}
For every symmetric $H\in\mathbb{R}^{n\times n}$,
\begin{equation}\biggl\|C_F^{-1/2}K_F
\begin{pmatrix}
0&H\\
H&0
\end{pmatrix}
K_F^\mathsf{T} C_F^{-1/2}\biggr\|_{\mathrm{F}}^2\leq\frac8a\operatorname{tr}(F^\mathsf{T} C_F^{-1}FH^2).\end{equation}
\end{lemma}

\begin{proof}
In the $K_F$ basis,
\begin{equation}K_F^\mathsf{T} C_F^{-1}K_F=
\begin{pmatrix}
F^\mathsf{T} C_F^{-1}F&-F^\mathsf{T} C_F^{-1}\Omega_nF\\
F^\mathsf{T}\Omega_n C_F^{-1}F& F^\mathsf{T}\Omega_n^\mathsf{T}C_F^{-1}\Omega_nF
\end{pmatrix}.
\end{equation}
Since $C_F\succeq K_FD_aK_F^\mathsf{T}\succ0$, we have $K_F^\mathsf{T} C_F^{-1}K_F\preceq D_a^{-1}$. Taking the lower-right block gives
\begin{equation}F^\mathsf{T} \Omega_n^\mathsf{T} C_F^{-1}\Omega_nF\preceq 2 a^{-1}I_n.\end{equation}
Now
\begin{equation}\begin{aligned}
\biggl\|C_F^{-1/2}K_F
\begin{pmatrix}
0&H\\
H&0
\end{pmatrix}
K_F^\mathsf{T} C_F^{-1/2}\biggr\|_{\mathrm{F}}^2&\leq4
\biggl\|C_F^{-1/2}K_F
\begin{pmatrix}
0&H\\
0&0
\end{pmatrix}
K_F^\mathsf{T} C_F^{-1/2}\biggr\|_{\mathrm{F}}^2\\
&=4\|C_F^{-1/2}FH( - F^\mathsf{T}\Omega_n^\mathsf{T} )C_F^{-1/2}\|_\F^2\\
&=4\operatorname{tr}((F^\mathsf{T} C_F^{-1}F)^{1/2}H (F^\mathsf{T}\Omega_n C_F^{-1}\Omega_n^\mathsf{T} F)H(F^\mathsf{T} C_F^{-1}F)^{1/2})\\
&\leq\frac{8}{a}\operatorname{tr}(F^\mathsf{T} C_F^{-1}FH^2).
\end{aligned}\end{equation}
\end{proof}

\begin{lemma}\label{lem:pure_lower}
For every $0\leq t\leq\frac{1}{6a}$, every seed $M$, and every distinct pair $\alpha,\beta$ satisfy
\begin{equation}\mathbb{E}_FD_{\mathrm{KL}}\bigl(p_{\alpha,F}^M\|p_{\beta,F}^M\bigr)  = O\left(at^2\norm{H_{\alpha, \beta}}_\F^2\right).
\end{equation}
Particularly, for $H_{\alpha, \beta}$ given in \cref{lem:pure_fidelity}, we have
\begin{equation}
\mathbb{E}_FD_{\mathrm{KL}}\bigl(p_{\alpha,F}^M\|p_{\beta,F}^M\bigr) = O(sat^2).
\end{equation}
\end{lemma}

\begin{proof}
We have
\begin{equation}D_a^{-1/2}(R_\alpha D_aR_\alpha^\mathsf{T}-D_a)D_a^{-1/2}=
\begin{pmatrix}
(a^2-1)\sin^2tI_n&-v\Gamma_\alpha\\
-v\Gamma_\alpha&-(1-a^{-2})\sin^2tI_n
\end{pmatrix}
\end{equation}
by \cref{eq:pure_expand}.
Considering the diagonal and off-diagonal blocks separately shows that its operator norm is at most $(at)^2+|v|\leq(at)^2+at$.
Hence
\begin{equation}(1-(at)^2-at)C_F\preceq C_{\alpha,F}\preceq(1+(at)^2+at)C_F\end{equation}
for every $\alpha$.
For $at\leq \frac{1}{6}$, we have $1-(at)^2-at>0$.

In the $K_F$ basis, the pairwise covariance difference is
\begin{equation}C_{\alpha,F}-C_{\beta,F}=\Sigma_{\alpha,F}-\Sigma_{\beta,F}=-\frac{v}{2}K_F
\begin{pmatrix}
0&H_{\alpha,\beta}\\
H_{\alpha,\beta}&0
\end{pmatrix}
K_F^\mathsf{T}.
\end{equation}
Hence
\begin{equation}\begin{aligned}
&\|C_{\beta,F}^{-1/2}(C_{\alpha,F}-C_{\beta,F})C_{\beta,F}^{-1/2}\|_{\mathrm{op}}\\
=&\frac{|v|}{2}\biggl\|C_{\beta,F}^{-1/2}C_F^{1/2}C_F^{-1/2}K_FD_a^{1/2}D_a^{-1/2}
\begin{pmatrix}
0&H_{\alpha,\beta}\\
H_{\alpha,\beta}&0
\end{pmatrix}
D_a^{-1/2}D_a^{1/2}K_F^\mathsf{T} C_F^{-1/2}C_F^{1/2}C_{\beta,F}^{-1/2}\biggr\|_{\mathrm{op}}\\
\leq&\frac{|v|}{2}\|C_{\beta,F}^{-1/2}C_F^{1/2}\|_{\mathrm{op}}\|C_F^{-1/2}K_FD_a^{1/2}\|_{\mathrm{op}}\biggl\|D_a^{-1/2}
\begin{pmatrix}
0&H_{\alpha,\beta}\\
H_{\alpha,\beta}&0
\end{pmatrix}
D_a^{-1/2}\biggr\|_{\mathrm{op}}\|D_a^{1/2}K_F^\mathsf{T} C_F^{-1/2}\|_{\mathrm{op}}\|C_F^{1/2}C_{\beta,F}^{-1/2}\|_{\mathrm{op}}\\
=&|v|\|C_{\beta,F}^{-1/2}C_F^{1/2}\|_{\mathrm{op}}^2\|C_F^{-1/2}K_FD_a^{1/2}\|_{\mathrm{op}}^2\biggl\|
\begin{pmatrix}
0&H_{\alpha,\beta}\\
H_{\alpha,\beta}&0
\end{pmatrix}
\biggr\|_{\mathrm{op}}\\
=&|v|\|C_{\beta,F}^{-1/2}C_FC_{\beta,F}^{-1/2}\|_{\mathrm{op}}\|C_F^{-1/2}K_FD_aK_F^\mathsf{T} C_F^{-1/2}\|_{\mathrm{op}}\|H_{\alpha,\beta}\|_{\mathrm{op}}\\
\leq&at\cdot\frac{1}{1-(at)^2-at}\cdot1\cdot2=\frac{2at}{1-(at)^2-at}\leq\frac12
\end{aligned}\end{equation}
for $at\leq \frac{1}{6}$.
Moreover,
\begin{equation}\begin{aligned}
&\|C_{\beta,F}^{-1/2}(C_{\alpha,F}-C_{\beta,F})C_{\beta,F}^{-1/2}\|_{\mathrm{F}}^2\\
=&\frac{1}{4}v^2\biggl\|C_{\beta,F}^{-1/2}C_F^{1/2}C_F^{-1/2}K_F
\begin{pmatrix}
0&H_{\alpha,\beta}\\
H_{\alpha,\beta}&0
\end{pmatrix}
K_F^\mathsf{T} C_F^{-1/2}C_F^{1/2}C_{\beta,F}^{-1/2}\biggr\|_{\mathrm{F}}^2\\
\leq&\frac{1}{4}v^2\|C_{\beta,F}^{-1/2}C_F^{1/2}\|_{\mathrm{op}}^2\biggl\|C_F^{-1/2}K_F
\begin{pmatrix}
0&H_{\alpha,\beta}\\
H_{\alpha,\beta}&0
\end{pmatrix}
K_F^\mathsf{T} C_F^{-1/2}\biggr\|_{\mathrm{F}}^2\|C_F^{1/2}C_{\beta,F}^{-1/2}\|_{\mathrm{op}}^2\\
\leq&\frac{1}{4}v^2\|C_{\beta,F}^{-1/2}C_F^{1/2}\|_{\mathrm{op}}^4\frac8a\operatorname{tr}(F^\mathsf{T} C_F^{-1}FH_{\alpha,\beta}^2)\\
\leq&2at^2\|C_{\beta,F}^{-1/2}C_FC_{\beta,F}^{-1/2}\|_{\mathrm{op}}^2\operatorname{tr}(F^\mathsf{T} C_F^{-1}FH_{\alpha,\beta}^2)\\
\leq&2at^2\frac{1}{(1-(at)^2-at)^2}\operatorname{tr}(F^\mathsf{T} C_F^{-1}FH_{\alpha,\beta}^2)\\
\leq & 2\left(\frac{36}{29}\right)^2 at^2\operatorname{tr}(F^\mathsf{T} C_F^{-1}FH_{\alpha,\beta}^2).
\end{aligned}\end{equation}
By \cref{thm:mixed-uniform-covariance-bound}, Taking expectation of the trace term over Haar-distributed $F$ gives, 
\begin{equation}
    \mathbb{E}_F\operatorname{tr}(F^\mathsf{T} C_F^{-1}FH_{\alpha,\beta}^2) = \operatorname{tr} (H_{\alpha,\beta}^2\mathbb{E}_FF^\mathsf{T} C_F^{-1}F) \leq 2\operatorname{tr}(H_{\alpha,\beta}^2).
\end{equation}
Applying \cref{lem:quadratic_KL_bound} therefore gives:
\begin{equation}\begin{aligned}
\mathbb{E}_FD_{\mathrm{KL}}\bigl(p_{\alpha,F}^M\|p_{\beta,F}^M\bigr) \leq \frac{1}{2}\E_F \|C_{\beta,F}^{-1/2}(C_{\alpha,F}-C_{\beta,F})C_{\beta,F}^{-1/2}\|_{\mathrm{F}}^2 = O(at^2\norm{H_{\alpha, \beta}}_\F^2).
\end{aligned}\end{equation}
For $H_{\alpha, \beta}$ given in \cref{lem:pure_fidelity}, $\norm{H_{\alpha, \beta}}_\F^2 \leq 8s$, hence:
\begin{equation}
\mathbb{E}_FD_{\mathrm{KL}}\bigl(p_{\alpha,F}^M\|p_{\beta,F}^M\bigr) \leq O(sat^2).
\end{equation}
\end{proof}
To complete the lower bound, for prescribed $\varepsilon \leq \frac{1}{112}$, choose $t = \frac{56\varepsilon}{a\sqrt{n}}$ such that $t \leq \frac{1}{2a\sqrt{n}} \leq \frac{1}{6a}$, which satisfy the criteria for both \cref{lem:pure-trace-distance} and \cref{lem:pure_lower}, ensuring that:
\begin{equation}
    D_{\mathrm{tr}}(\rho(0,\Sigma_{\alpha,F}),\rho(0,\Sigma_{\beta,F})) > 2\varepsilon, \qquad \mathbb{E}_FD_{\mathrm{KL}}\bigl(p_{\alpha,F}^M\|p_{\beta,F}^M\bigr) = O(sa t^2).
\end{equation}

Recall that $s = \floor{\frac{n}{9}}$, $a=2E$ and $\log L = \Omega(n^2)$ by \cref{lem:packing}. Applying \cref{lem:nonadaptive_fano} with $\kappa = O( sat^2)$ from \cref{lem:pure_lower} gives
\begin{equation}N = \Omega\left(\frac{n^2}{sat^2}\right) = \Omega\left(\frac{n^2E}{\varepsilon^2}\right).\end{equation} 
\end{proof}

\begin{theorem}[Pure-state Le Cam bound]
    \label{thm:pure_state_lecam_bound}
    For $n\geq 1$, $E\geq 1$, $\delta\leq \frac{1}{3}$ and $\varepsilon\leq \frac{1}{84}$, any single-copy non-adaptive Gaussian measurement protocol that learns an $n$-mode zero-mean pure Gaussian state $\rho(0, \Sigma)$ with $\norm{\Sigma}_{\rm op} \leq E$ to trace distance $\varepsilon$ with success probability at least $1-\delta$ requires $N = \Omega\left(\frac{E}{\varepsilon^2}\log\left(\delta^{-1}\right)\right)$ samples.
\end{theorem}
\begin{proof}
We use the construction in \cref{eq:Sigma_alpha_F}, with only two involutions, 
\begin{equation}
\Gamma_0=I_n,\qquad \Gamma_1=-I_n, \qquad H_{0, 1} = \Gamma_{0} - \Gamma_{1} = 2I_n.
\end{equation}
By a calculation similar to that in \cref{lem:pure-trace-distance}, the trace distance is bounded by:
\begin{equation}
D_{\mathrm{tr}}^2(\rho(0,\Sigma_{0,F}),\rho(0,\Sigma_{1,F})) \geq \frac{v^2}{24}\norm{H_{0, 1}}_\F^2\geq \frac{1}{6}nv^2 \geq \frac{3}{128} n a^2 t^2.
\end{equation}

For prescribed $\varepsilon \leq \frac{1}{84}$, let $t = \frac{14\varepsilon}{a\sqrt{n}}$, which gives $t \leq \frac{1}{6a\sqrt{n}}$, simultaneously satisfy criteria for \cref{lem:pure-trace-distance} and \cref{lem:pure_lower}, therefore giving:
\begin{equation}
D_{\mathrm{tr}}(\rho(0,\Sigma_{0,F}),\rho(0,\Sigma_{1,F})) > 2\varepsilon, \qquad \mathbb{E}_FD_{\mathrm{KL}}\bigl(p_{0,F}^M\|p_{1,F}^M\bigr) = O(at^2 \norm{H_{0, 1}}_\F^2) = O(nat^2).
\end{equation}

Recall that $a = 2E$. Applying \cref{lem:nonadaptive_lecam} with $\kappa =O(nat^2)$ gives
\begin{equation}
N = \Omega\left(\frac{1}{nat^2}\log\left(\frac{1}{4\delta(1 - \delta)}\right)\right) = \Omega\left(\frac{E}{\varepsilon^2}\log(\delta^{-1})\right).
\end{equation}
\end{proof}
\section{Upper bounds}
We now establish trace-distance guarantees for Algorithms~\ref{alg:mixed}, \ref{alg:nearest} and \ref{alg:pure}. For a Gaussian input state $\rho(\mu, \Sigma)$, all three protocols use heterodyne measurements to obtain $N$ samples:
\begin{equation}
R_1, \ldots R_N\overset{\rm iid}{ \sim } \mathcal{N}(\mu, C), \qquad C = \Sigma + I_{2n}/2.
\end{equation}
The three protocols use the common preprocessing routine in \cref{alg:preprocessing} to obtain the sample mean and covariance:
\begin{equation}
\widehat\mu=\frac1N\sum_{j=1}^N R_j,
\qquad
\widehat C=\frac1{N-1}\sum_{j=1}^N(R_j-\widehat\mu)(R_j-\widehat\mu)^\mathsf{T},
\label{eq:empirical}
\end{equation}

\subsection{Mixed-state tomography}
\label{sec:mixed-upperbound}
Following \cref{alg:mixed}, we first obtain the noisy empirical covariance estimate $\widetilde{\Sigma} = \widehat{C} - \frac{1}{2}I_{2n}$ and then apply the Williamson clipping map to obtain a physical covariance estimate $\widehat{\Sigma}$. For $\widetilde{\Sigma} \succ 0$, the Williamson decomposition is
\begin{equation}
    \widetilde{\Sigma} = S_VD S_V^\mathsf{T},
    \qquad
    D = \operatorname{diag}(\nu_1,\ldots,\nu_n,\nu_1,\ldots,\nu_n)\succ 0.
\end{equation}
The Williamson clipping map is defined as:
\begin{equation}
\Phi_{\rm mix}(V)\coloneqq S_VD_+S_V^\mathsf{T},
\qquad
D_+=\operatorname{diag}(\nu_1^+,\ldots,\nu_n^+,\nu_1^+,\ldots,\nu_n^+),
\qquad
\nu_i^+=\max\{\nu_i,1/2\}.
\label{eq:clipping-map}
\end{equation}
Then $\Phi_{\rm mix}(V)$ is physical. The event $\widetilde{\Sigma} \nsucc  0$ is counted as a failure. The following theorem gives the corresponding sample complexity.
\begin{theorem}[Mixed-state heterodyne tomography]
\label{thm:mixed}
For $0<\varepsilon,\delta<1$, the estimator $\widehat\Sigma = \Phi_{\rm mix}(\widetilde\Sigma)$ satisfies
\begin{equation}
\Pr\!\left[\Dtr\bigl(\rho(\mu,\Sigma),\rho(\widehat\mu,\widehat\Sigma)\bigr)\le\varepsilon\right]\ge1-\delta
\end{equation}
using
\begin{equation}
N=O\!\left(
\frac{nE^2}{\varepsilon^2}
\left[n^2+\log\frac1\delta\right]
\right).
\label{eq:mixed-samples}
\end{equation}
\end{theorem}

The proof controls the relative error $\Sigma^{-1/2}(\widetilde{\Sigma} - \Sigma)\Sigma^{-1/2}$ and its propagation through the reconstruction map $\Phi_{\rm mix}(\widetilde{\Sigma})$. \Cref{thm:agnostic} and \cref{thm:pure} follow the same approach to establish end-to-end guarantees for nearest-pure-state learning and pure-state tomography, using different error propagation bounds for their respective reconstruction maps.
\begin{lemma}
\label{lem:Relative_covariance_error_sympletic_congruence}
For $2n\times 2n$ matrices $V, H$ with $V\succ 0$, let $V' = S^\mathsf{T} V S$ and $H' = S^\mathsf{T} H S$ for a symplectic matrix $S$. Then
\begin{equation}
\norm{V^{-1/2} H V^{-1/2}}_\F = \norm{V'^{-1/2} H' V'^{-1/2}}_\F.
\label{eq:relative_covariance_error_sympletic_congruence}
\end{equation}
\end{lemma}
\begin{proof}
Define the orthogonal matrix $O = V^{1/2} S V'^{-1/2}$. Then $O^\mathsf{T} O = I_{2n}$ and
\begin{equation}
    \norm{V^{-1/2} H V^{-1/2}}_\F = \norm{O^\mathsf{T} V^{-1/2} H  V^{-1/2} O}_\F = \norm{V'^{-1/2} S^\mathsf{T} H S V'^{-1/2}}_\F = \norm{V'^{-1/2} H' V'^{-1/2}}_\F.
\end{equation}
\end{proof}

\begin{lemma}[Williamson clipping correction]
\label{lem:clipping}
For every $n$-mode physical covariance $\Sigma$ and every $V\succ0$,
\begin{equation}
\norm{V^{-1/2}(\Phi_{\rm mix}(V)-V)V^{-1/2}}_\F
\le
\norm{V^{-1/2}(\Sigma-V)V^{-1/2}}_\F.
\label{eq:clip-contract}
\end{equation}
Consequently, if
\begin{equation}
r\coloneqq \|\Sigma^{-1/2}(V-\Sigma)\Sigma^{-1/2}\|_\F<1,
\end{equation}
then
\begin{equation}
\|\Sigma^{-1/2}(\Phi_{\rm mix}(V)-\Sigma)\Sigma^{-1/2}\|_\F
\le\frac{2r}{1-r}.
\label{eq:clip-transfer}
\end{equation}
\end{lemma}
\begin{proof}
Let $V=S_VD S_V^\mathsf{T}$ be a Williamson decomposition of $V$ and set $B=S_V^{-1}\Sigma S_V^{-T}$. By the invariance of relative covariance error under symplectic congruence in \cref{lem:Relative_covariance_error_sympletic_congruence}, we have
\begin{equation}
\|V^{-1/2}(\Sigma-V)V^{-1/2}\|_\F
=\|D^{-1/2}(B-D)D^{-1/2}\|_\F,
\end{equation}
and likewise
\begin{equation}
\|V^{-1/2}(\Phi_{\rm mix}(V)-V)V^{-1/2}\|_\F
=\|D^{-1/2}(D_+-D)D^{-1/2}\|_\F.
\end{equation}
Define $\Lambda = D^{-1/2} B D ^{-1/2}$, with $2\times 2$ canonical blocks $\Lambda_i$ corresponding to the quadratures $(\hat{x}_i, \hat{p}_i)$. The right-hand side of \cref{eq:clip-contract} is $\norm{\Lambda-I_{2n}}_\F$, which is bounded below by the Frobenius norms of its disjoint canonical blocks, satisfying $\nu_i<1/2$:
\begin{equation}
\norm{V^{-1/2}(\Sigma-V)V^{-1/2}}_\F^2 = \norm{\Lambda-I_{2n}}_\F^2 \geq \sum_{\nu_i < 1/2} \norm{\Lambda_i-I_2}_\F^2.
\end{equation}
Let $B_i$ be the canonical $2\times2$ principal blocks of $B$ corresponding to the quadratures $(\hat{x}_i, \hat{p}_i)$. Then $\Lambda_i = \nu_i^{-1} B_i$. Since $B+i\Omega_n /2\succeq0$, each block satisfies
\begin{equation}
B_i+i\Omega_1/2\succeq0 \Rightarrow\det B_i\ge1/4.
\end{equation}
Thus we have:
\begin{equation}\begin{aligned}
    \Lambda_i\succ0, \quad \Tr \Lambda_i \ge 2\sqrt{\det \Lambda_i} = \frac{2}{\nu_i}\sqrt{\det B_i} \geq \frac{1}{\nu_i}, 
\end{aligned}\end{equation}
Using the Frobenius norm inequality $\norm{A}_\F \ge \frac{|\Tr(A)|}{\sqrt{d}}$ for a $d\times d$ matrix $A$, for every $i$ satisfying $\nu_i\leq 1/2$ we obtain
\begin{equation}
\norm{\Lambda_i-I_2}_\F
\ge\frac{|\Tr(\Lambda_i-I_2)|}{\sqrt2}
\ge\sqrt2\left|\frac1{2\nu_i}-1\right|.
\end{equation}
Summing the disjoint canonical blocks gives
\begin{equation}
\norm{D^{-1/2}(B-D)D^{-1/2}}_\F^2
\ge2\sum_{\nu_i<1/2}\left(\frac1{2\nu_i}-1\right)^2
=\|D^{-1/2}(D_+-D)D^{-1/2}\|_\F^2,
\end{equation}
which proves \cref{eq:clip-contract}.

For \cref{eq:clip-transfer}, set $\Xi_{\mathrm{in}}=\Sigma^{-1/2}(V-\Sigma)\Sigma^{-1/2}$. By the triangle inequality, $\|AXB\|_\F\le\|A\|_{\op}\|X\|_\F\|B\|_{\op}$, and \cref{eq:clip-contract}, we have
\begin{equation}\begin{aligned}
\|\Sigma^{-1/2}(\Phi_{\rm mix}(V)-\Sigma)\Sigma^{-1/2}\|_\F 
&\le \|\Xi_{\mathrm{in}}\|_\F
+\|\Sigma^{-1/2}(\Phi_{\rm mix}(V)-V)\Sigma^{-1/2}\|_\F \\
&\le \norm{\Xi_{\mathrm{in}}}_\F + 
\|\Sigma^{-1/2}V^{1/2}\|_{\op}^2
\|V^{-1/2}(\Phi_{\rm mix}(V)-V)V^{-1/2}\|_\F \\
&\leq \norm{\Xi_{\mathrm{in}}}_\F + \norm{\Sigma^{-1/2}V^{1/2}}_{\op}^2\norm{V^{-1/2}(\Sigma-V)V^{-1/2}}_\F.
\end{aligned}\end{equation}
Since $\norm{\Xi_{\mathrm{in}}}_{\op}\le r<1$, we have the following two inequalities:
\begin{gather}
\norm{V^{-1/2}(\Sigma-V)V^{-1/2}}_\F
=\norm{\Xi_{\mathrm{in}}(I_{2n}+\Xi_{\mathrm{in}})^{-1}}_\F\le\frac{r}{1-r}, \\
\norm{\Sigma^{-1/2}V^{1/2}}_{\op}^2
=\norm{\Sigma^{-1/2}V\Sigma^{-1/2}}_{\op}
=\norm{I_{2n}+\Xi_{\mathrm{in}}}_{\op}\le1+r.
\end{gather}
Applying these two inequalities to the preceding bound gives
\begin{equation}
\|\Sigma^{-1/2}(\Phi_{\rm mix}(V)-\Sigma)\Sigma^{-1/2}\|_\F \le r + (1+r) \cdot \frac{r}{1-r} = \frac{2r}{1-r}.
\end{equation}
\end{proof}

\begin{proof}[Proof of \cref{thm:mixed}]
Set $x=\log(5/\delta)$ and
\begin{equation}
r\coloneqq \|\Sigma^{-1/2}(\widetilde\Sigma-\Sigma)\Sigma^{-1/2}\|_\F.
\end{equation}
Since $\widetilde\Sigma-\Sigma=\widehat C-C$, we can upper bound $r$ in terms of the Frobenius norm of the Wishart noise $W = C^{-1/2}(\widehat{C} - C)C^{-1/2}$:
\begin{equation}
r\le\|\Sigma^{-1/2}C^{1/2} W C^{1/2}\Sigma^{-1/2}\|_\F \leq \norm{\Sigma^{-1/2}C^{1/2}}_{\op}^2 \norm{W}_\F \leq (2E+1)\norm{W}_\F.
\end{equation}
Here, we use the identity
\begin{equation}
\norm{\Sigma^{-1/2}C^{1/2}}_{\op}^2 = \norm{I_{2n} + \frac{1}{2}\Sigma^{-1}}_{\op} \leq 2E+1.
\label{eq:energy-relative}
\end{equation}
By \cref{lem:wishart}, with probability at least $1 - 4e^{-x}$:
\begin{equation}
r\le(2E+1)\|W\|_\F
\le(2E+1)C_W\sqrt{\frac{d^2+x}{N-1}}.
\label{eq:mixed-raw-bound}
\end{equation}
The sample complexity in \cref{eq:mixed-samples} ensures $r\le1/5$, and hence $\widetilde\Sigma\succ0$. With
\begin{equation}
\Xi_1\coloneqq \Sigma^{-1/2}(\widehat\Sigma-\Sigma)\Sigma^{-1/2}, \qquad \Xi_2\coloneqq \widehat\Sigma^{-1/2}(\widehat\Sigma-\Sigma)\widehat\Sigma^{-1/2},
\end{equation}
\cref{lem:clipping} bounds $\|\Xi_1\|_\F$ in terms of $r$, while $\norm{\Xi_2}_\F$ is bounded by $\|\Xi_1\|_\F$:
\begin{equation}
\begin{aligned}
\|\Xi_1\|_\F & \le\frac{2r}{1-r}\le\frac{5}{2}r\le\frac12, \\
\norm{\Xi_2}_\F & = \norm{\Xi_1(I_{2n} + \Xi_1)^{-1}}_\F\le2\|\Xi_1\|_\F.
\label{eq:mixed_relative_covariance}
\end{aligned}
\end{equation}

For the mean, \cref{eq:mean-concentration,eq:energy-relative} give, except with probability $e^{-x}$,
\begin{equation}
\|\Sigma^{-1/2}(\widehat\mu-\mu)\|_2 \leq \norm{\Sigma^{-1/2}C^{1/2}}_{\op}\norm{C^{-1/2}(\widehat\mu-\mu)}_2
\le\sqrt{2E+1}\frac{\sqrt d+\sqrt{2x}}{\sqrt N}.
\label{eq:mixed_mean}
\end{equation}
Combining \cref{lem:Bittel-relative}, \cref{eq:mixed_relative_covariance}, and \cref{eq:mixed_mean} and applying the union bound gives, with probability at least $1-5e^{-x}=1-\delta$,
\begin{equation}
\begin{aligned}
\Dtr\bigl(\rho(\mu,\Sigma),\rho(\widehat\mu,\widehat\Sigma)\bigr) 
& \leq \frac{1}{\sqrt{2}}\norm{\Sigma^{-1/2}(\widehat\mu-\mu)}_2 + \frac{1 + \sqrt{3}}{8}(\norm{\Xi_1}_1 + \norm{\Xi_2}_1) \\
& \leq \frac{1}{\sqrt{2}}\norm{\Sigma^{-1/2}(\widehat\mu-\mu)}_2 + \frac{1 + \sqrt{3}}{8}\sqrt{d}(\norm{\Xi_1}_\F + \norm{\Xi_2}_\F) \\
& = O\left(\sqrt{\frac{E}{N}}(\sqrt{d} + \sqrt{x})\right) + O\left(\sqrt{\frac{d E^2 \left(d^2 + x\right)}{N}}\right) \\
& = O\left(\sqrt{\frac{d E^2(d^2 + x)}{N}}\right).
\label{eq:mixed-final-error}
\end{aligned}
\end{equation}
The trace-distance bound is dominated by the covariance term. Substituting $d=2n$ and $x=\log(5/\delta)$ and requiring trace distance at most $\varepsilon$ gives \cref{eq:mixed-samples}.
\end{proof}

\subsection{Nearest-pure-state learning}
\label{sec:nearest-upperbound}
We use \cref{alg:nearest} to learn the nearest pure state of an arbitrary Gaussian state. Starting from the noisy estimate $\tilde{\Sigma} = \widehat{C} - I_{2n}/2$, on the event $\tilde{\Sigma}\succ 0$ we reconstruct the covariance of the nearest pure state using
\begin{equation}
\Phi_{\rm agn}(V)\coloneqq \frac12\left(V\#[\JO{V}]^{-1}\right).
\label{eq:Phi}
\end{equation}
where $A\#B\coloneqq A^{1/2}(A^{-1/2}BA^{-1/2})^{1/2}A^{1/2}$ is the matrix geometric mean, and $\JO{A} = \Omega_n^\mathsf{T}A \Omega_n$ denotes symplectic conjugation. On the event $\widetilde\Sigma\succ0$, \cref{alg:nearest} outputs
\begin{equation}
\widehat\Sigma_{\rm p}\coloneqq \Phi_{\rm agn}(\widetilde\Sigma),
\qquad
\widehat\rho_{\rm p}\coloneqq \rho(\widehat\mu,\widehat\Sigma_{\rm p}).
\label{eq:agnostic-estimator}
\end{equation}
Otherwise, the algorithm declares failure on this event.

We first show that $\Phi_{\rm agn}$ is physical and exactly reconstructs the covariance of the nearest pure state when applied to population moments.

\begin{proposition}[Exact principal pure factor]
\label{prop:principal-factor}
For every $V\succ0$, $\Phi_{\rm agn}(V)$ is a positive pure covariance.  If a physical covariance has Williamson decomposition
\begin{equation}
\Sigma=SD S^\mathsf{T},
\qquad
D=\operatorname{diag}(\nu_1,\ldots,\nu_n,\nu_1,\ldots,\nu_n),
\quad \nu_i\ge\frac12,
\end{equation}
then
\begin{equation}
\Phi_{\rm agn}(\Sigma)=\frac12SS^\mathsf{T}=:\Sigma_{\rm p},
\label{eq:principal-factor}
\end{equation}
and $\rho(\mu,\Sigma_{\rm p})$ is the principal eigenstate identified in \cref{lem:principle_eigenstate_gaussian}.
\end{proposition}
\begin{proof}
Let $G(V)\coloneqq 2\Phi_{\rm agn}(V)$. Covariance under congruence and symmetry of the geometric mean give
\begin{equation}
\JO{G(V)}=\JO{V}\#V^{-1}=G(V)^{-1},
\end{equation}
so $G(V)\Omega G(V)=\Omega$ and $\Phi_{\rm agn}(V)$ is pure.  In Williamson form,
\begin{equation}
\JO{\Sigma}=S^{-T}D S^{-1},
\qquad
[\JO{\Sigma}]^{-1}=SD^{-1}S^\mathsf{T},
\end{equation}
hence
\begin{equation}
2\Phi_{\rm agn}(\Sigma)=S(D\#D^{-1})S^\mathsf{T}=SS^\mathsf{T}.
\end{equation}
\end{proof}
We now establish the end-to-end trace-distance guarantee for nearest-pure-state learning.
\begin{theorem}[Nearest-pure-state learning]
\label{thm:agnostic}
For an arbitrary Gaussian state $\rho(\mu,\Sigma)$ with principal pure covariance $\Sigma_{\rm p}=\Phi_{\rm agn}(\Sigma)$, the estimator \cref{eq:agnostic-estimator} satisfies
\begin{equation}
\Pr\!\left[\Dtr\bigl(\rho(\mu,\Sigma_{\rm p}),\rho(\widehat\mu,\widehat\Sigma_{\rm p})\bigr)\le\varepsilon\right]\ge1-\delta
\end{equation}
using
\begin{equation}
N=O\!\left(
\frac{E^2}{\varepsilon^2}
\left[n^2+\log\frac1\delta\right]
\right).
\label{eq:agnostic-samples}
\end{equation}
\end{theorem}

\begin{lemma}[Relative stability of the pure-factor map]
\label{lem:Phi-stability}
Let $V,\widehat V\succ0$, put
\begin{equation}
\Sigma_{\rm p}\coloneqq \Phi_{\rm agn}(V),
\qquad
\widehat\Sigma_{\rm p}\coloneqq \Phi_{\rm agn}(\widehat V),
\end{equation}
and
\begin{equation}
\Xi_{\mathrm{in}}\coloneqq V^{-1/2}(\widehat V-V)V^{-1/2},
\qquad
\Xi\coloneqq \Sigma_{\rm p}^{-1/2}(\widehat\Sigma_{\rm p}-\Sigma_{\rm p})\Sigma_{\rm p}^{-1/2}.
\end{equation}
If $r\coloneqq \|\Xi_{\mathrm{in}}\|_\F<1$, then
\begin{equation}
\|\Xi\|_\F\le\frac{r}{1-r}.
\label{eq:Phi-stability}
\end{equation}
\end{lemma}
\begin{proof}
We first prove the differential contraction
\begin{equation}
\left\|\Phi_{\rm agn}(V)^{-1/2}\,\partial_H\Phi_{\rm agn}(V)\,\Phi_{\rm agn}(V)^{-1/2}\right\|_\F
\le\|V^{-1/2}HV^{-1/2}\|_\F.
\label{eq:Phi-differential}
\end{equation}
Let $V=SD S^\mathsf{T}$ be a Williamson decomposition and let $H_D=S^{-1}HS^{-T}$. Since $\Phi_{\rm agn}(V)$ is covariant under symplectic congruence,
\begin{equation}
    \Phi_{\rm agn}(V)=S\Phi_{\rm agn}(D)S^\mathsf{T}, \qquad \partial_H\Phi_{\rm agn}(V)=S\,\partial_{H_D}\Phi_{\rm agn}(D)S^\mathsf{T}.
\end{equation}
Applying \cref{lem:Relative_covariance_error_sympletic_congruence} reduces both sides of \cref{eq:Phi-differential} to the Williamson frame, in which $D$ is diagonal, $\JO{D} = D$ and $\Phi_{\rm agn}(D)=\frac12I_{2n}$:
\begin{equation}\begin{aligned}
\norm{V^{-1/2}HV^{-1/2}}_\F
&=\norm{D^{-1/2}H_DD^{-1/2}}_\F,\\
\norm{\Phi_{\rm agn}(V)^{-1/2}\,\partial_H\Phi_{\rm agn}(V)\,\Phi_{\rm agn}(V)^{-1/2}}_\F
&= \norm{\Phi_{\rm agn}(D)^{-1/2}\,\partial_{H_D}\Phi_{\rm agn}(D)\,\Phi_{\rm agn}(D)^{-1/2}}_\F \\
&= 2\norm{\partial_{H_D}\Phi_{\rm agn}(D)}_\F.
\end{aligned}\end{equation}
Define $X=\partial_{H_D}\Phi_{\rm agn}(D)$ and $Y=D^{-1/2}H_DD^{-1/2}$. The geometric-mean identity $X_0=A\#B\Rightarrow X_0B^{-1}X_0=A$ gives
\begin{equation}
\Phi_{\rm agn}(V)\JO{V}\Phi_{\rm agn}(V)=\frac{1}{4} V.
\end{equation}
Differentiating this identity at $V = D$ and using $\Phi_{\rm agn}(D) = \frac{1}{2}I_{2n}$ gives
\begin{equation}
XD \Phi_{\rm agn}(D) + \Phi_{\rm agn}(D) D X = \frac{1}{2}(X D + D X) = \frac{1}{4}(H_D-\JO{H_D}).
\end{equation}
Entrywise,
\begin{equation}
X_{ij}=\frac{\sqrt{\lambda_i\lambda_j}}{\lambda_i+\lambda_j}[P_-(Y)]_{ij}.
\end{equation}
Here, $\lambda_i$ are the diagonal entries of $D$, and $P_-(Y)=(Y-\mathcal J_\Omega(Y))/2$ is the Frobenius-orthogonal projection onto symplectically odd matrices. The scalar coefficients on the right-hand side are at most $1/2$. Together with $\norm{P_-(Y)}_\F \leq \norm{Y}_\F$, this gives $\|X\|_\F\le\frac{1}{2}\|Y\|_\F$, proving \cref{eq:Phi-differential}.

We next extend the differential bound in \cref{eq:Phi-differential} to a bound for finite differences. For $t\in[0,1]$, define
\begin{equation}
V_t=V^{1/2}(I_{2n}+t\Xi_{\mathrm{in}})V^{1/2},
\qquad
\Sigma_{\mathrm{p},t}=\Phi_{\rm agn}(V_t),
\qquad
\Xi_{t}=\Sigma_{\rm p}^{-1/2}(\Sigma_{\mathrm{p},t}-\Sigma_{\rm p})\Sigma_{\rm p}^{-1/2}.
\end{equation}
The invariance of relative covariance error under congruence gives
\begin{equation}
\|V_t^{-1/2}\dot V_tV_t^{-1/2}\|_\F
=\|\Xi_{\mathrm{in}}(I_{2n}+t\Xi_{\mathrm{in}})^{-1}\|_\F\le\frac{r}{1-tr}.
\end{equation}
Combining this with \cref{eq:Phi-differential} and
\begin{equation}
\|\Sigma_{\rm p}^{-1/2}\Sigma_{\mathrm{p} ,t}^{1/2}\|_{\op}^2
=\|I_{2n}+\Xi_t\|_{\op}\le1+\|\Xi_t\|_\F
\end{equation}
yields
\begin{equation}
\|\dot\Xi_t\|_\F\le(1+\|\Xi_t\|_\F)\frac{r}{1-tr}.
\end{equation}
Thus, with $f(t)=\|\Xi_t\|_\F$,
\begin{equation}
f(t)\le\int_0^t\frac{r}{1-sr}[1+f(s)]\,ds.
\end{equation}
The scalar integral form of Gronwall's inequality therefore gives
\begin{equation}
1+f(t)\le\exp\!\left(\int_0^t\frac{r}{1-sr}\,ds\right)=\frac1{1-tr},
\end{equation}
which proves \cref{eq:Phi-stability} at $t=1$.
\end{proof}

\begin{proof}[Proof of \cref{thm:agnostic}]
Set $x=\log(5/\delta)$ and
\begin{equation}
\Xi_{\mathrm{in}}\coloneqq \Sigma^{-1/2}(\widetilde\Sigma-\Sigma)\Sigma^{-1/2}.
\end{equation}
Since $\widetilde\Sigma-\Sigma=\widehat C-C$, let $W = C^{-1/2}(\widehat{C} - C)C^{-1/2}$. Applying \cref{eq:energy-relative} and \cref{lem:wishart} gives, with probability at least $1-4e^{-x}$,
\begin{equation}
\|\Xi_{\mathrm{in}}\|_\F \leq \norm{\Sigma^{-1/2}C^{1/2}}_{\op}^2 \norm{W}_\F
\le(2E+1)\|W\|_\F
\le(2E+1)C_W\sqrt{\frac{d^2+x}{N-1}}.
\label{eq:agnostic-raw-bound}
\end{equation}
The sample complexity in \cref{eq:agnostic-samples} ensures $\norm{\Xi_{\mathrm{in}}}_\F \leq \frac{1}{5}$, and hence $\widetilde\Sigma\succ0$. Define $\Xi = \Sigma_{\rm p}^{-1/2}(\widehat\Sigma_{\rm p} - \Sigma_{\rm p})\Sigma_{\rm p}^{-1/2}$ and apply \cref{lem:Phi-stability} to obtain
\begin{equation}
\|\Xi\|_\F \leq \frac{\|\Xi_{\mathrm{in}}\|_\F}{1-\|\Xi_{\mathrm{in}}\|_\F} \leq \frac{5}{4}\norm{\Xi_{\mathrm{in}}}_\F \leq \frac{1}{4}.
\end{equation}

For the mean, write $\Sigma=SD S^\mathsf{T}$ as above.  Since $\norm{D}_{\op} \le\|\Sigma\|_{\op}\le E$,
\begin{equation}
\Sigma_{\rm p}=\frac12SS^\mathsf{T}\preceq\Sigma\preceq2E\Sigma_{\rm p}.
\end{equation}
The purity of $\Sigma_{\rm p}$ and $\|\Sigma_{\rm p}\|_{\op}\le\|\Sigma\|_{\op}\le E$ implies $I_{2n}/2\preceq2E\Sigma_{\rm p}$, and hence
\begin{equation}
C=\Sigma+I_{2n}/2\preceq4E\Sigma_{\rm p}.
\label{eq:agnostic-mean-order}
\end{equation}
Thus \cref{eq:mean-concentration} implies, with probability at least $1-e^{-x}$,
\begin{equation}
\|\Sigma_{\rm p}^{-1/2}(\widehat\mu-\mu)\|_2 \leq \norm{\Sigma_{\rm p}^{-1/2}C^{1/2}}_{\op}\norm{C^{-1/2}(\widehat\mu-\mu)}_2
\le2\sqrt E\,\frac{\sqrt d+\sqrt{2x}}{\sqrt N}.
\end{equation}
Applying \cref{lem:trace-distance-pure-covariance} and the union bound gives, with probability at least $1-5e^{-x}=1-\delta$,
\begin{equation}\begin{aligned}
\Dtr\bigl(\rho(\mu,\Sigma_{\rm p}),\rho(\widehat\mu,\widehat\Sigma_{\rm p})\bigr)
&\leq \frac{1}{2}\norm{\Sigma_{\rm p}^{-1/2}(\widehat\mu-\mu)}_2 + \frac{1}{2\sqrt{3}}\norm{\Xi}_\F \\
&=O\left(\sqrt{\frac{E}{N}}(\sqrt{d} + \sqrt{x})\right) + O\left(\sqrt{\frac{E^2(d^2 + x)}{N}}\right) \\
&= O\left(\sqrt{\frac{E^2(d^2 + x)}{N}}\right).
\end{aligned}\end{equation}
Substituting $d=2n$ and $x=\log(5/\delta)$ and requiring trace distance at most $\varepsilon$ gives \cref{eq:agnostic-samples}.
\end{proof}

\subsection{Pure-state tomography}
\label{sec:pure-upperbound}
Now assume that $\rho(\mu,\Sigma)$ is pure. Following \cref{alg:pure}, we reconstruct a pure-state estimate $\rho(\widehat{\mu}, \widehat{\Sigma})$ using the following procedure. Define
\begin{equation}P_-(A) = \frac{1}{2}(A - \JO{A}), \qquad 
C_-\coloneqq P_-(C),
\qquad
\widehat C_-\coloneqq P_-(\widehat C),
\end{equation}
and
\begin{equation}
\Phi_{\rm pure}(B)\coloneqq B+\frac12\sqrt{I_{2n}+4B^2},
\qquad
\widehat\Sigma=\Phi_{\rm pure}(\widehat C_-),
\qquad
\widehat\rho\coloneqq \rho(\widehat\mu,\widehat\Sigma).
\label{eq:pure-estimator}
\end{equation}
We first show that the reconstruction is physically valid for every $\widehat{C}$ and population exact for pure inputs.

\begin{proposition}[Exact inverse and physical validity]
\label{prop:pure-map}
For every $n$-mode pure covariance $\Sigma$,
\begin{equation}
\Phi_{\rm pure}(P_-(\Sigma+I_{2n}/2))=\Sigma.
\end{equation}
For every real symmetric $\widehat C$, $\widehat\Sigma$ given in \cref{eq:pure-estimator} is positive and pure.
\end{proposition}
\begin{proof}
Assume that $\Sigma$ is pure. Then $\JO{\Sigma}=\Sigma^{-1}/4$, and hence
\begin{equation}
P_-(C)=\Psi(\Sigma),
\qquad
\Psi(\Sigma)\coloneqq \frac12\Sigma-\frac18\Sigma^{-1}.
\end{equation}
Since
\begin{equation}
I_{2n}+4\Psi(\Sigma)^2=\left(\Sigma+\frac14\Sigma^{-1}\right)^2,
\end{equation}
the principal square root gives $\Phi_{\rm pure}(\Psi(\Sigma))=\Sigma$.  

To prove that the output is pure, note that if $B=P_-(\widehat C)$ and $S_B=\sqrt{I_{2n}+4B^2}$, then $\JO{B}=-B$, $\JO{S_B}=S_B$, and $[B,S_B]=0$, so
\begin{equation}
\Phi_{\rm pure}(B)\JO{\Phi_{\rm pure}(B)}=(B+S_B/2)(-B+S_B/2)=I_{2n}/4.
\end{equation}
Every eigenvalue $b$ of $B$ is mapped to $b+\sqrt{1+4b^2}/2>0$. Thus, $\Phi_{\rm pure}(B)$ is positive and pure.
\end{proof}
We next prove the following end-to-end trace-distance guarantee.
\begin{theorem}[Pure-state heterodyne tomography]
\label{thm:pure}
For $0<\varepsilon,\delta<1$, the estimator \cref{eq:pure-estimator} satisfies
\begin{equation}
\Pr\!\left[\Dtr\bigl(\rho(\mu,\Sigma),\rho(\widehat\mu,\widehat\Sigma)\bigr)\le\varepsilon\right]\ge1-\delta
\end{equation}
using
\begin{equation}
N=O\!\left(
\frac{E}{\varepsilon^2}
\left[n^2+\log\frac1\delta\right]
\right).
\label{eq:pure-samples}
\end{equation}
\end{theorem}
To prove \cref{thm:pure}, we analyze how statistical error propagates through covariance reconstruction. Rather than analyzing $\Phi_{\rm pure}$ directly, we study its inverse map $\Psi(\Sigma)$, which has a simpler form. For $\Delta_-\coloneqq \widehat C_--C_-$, define the linearized relative error $\Xi_{\rm lin}$ by
\begin{equation}
\Delta_-=\mathcal A_\Sigma(\Xi_{\rm lin}),
\qquad
\mathcal A_\Sigma(Y) \coloneqq  \Sigma^{1/2} \partial_{Y} \Psi(\Sigma) \Sigma^{1/2}
=\frac12\Sigma^{1/2}Y\Sigma^{1/2}
+\frac18\Sigma^{-1/2}Y\Sigma^{-1/2}.
\label{eq:pure-linearization}
\end{equation}
Our objective is to control the exact relative covariance error $\Xi = \Sigma^{-1/2}(\widehat\Sigma-\Sigma)\Sigma^{-1/2}$ using $\Xi_{\rm lin}$.

\begin{lemma}[Nonlinear stability of the pure inverse map]
\label{lem:pure-nonlinear}
Let
\begin{equation}
\Xi\coloneqq \Sigma^{-1/2}(\widehat\Sigma-\Sigma)\Sigma^{-1/2}.
\end{equation}
Then
\begin{equation}
\|\Xi-\Xi_{\rm lin}\|_\F
\le\|\Xi^2(I_{2n}+\Xi)^{-1}\|_\F.
\label{eq:pure-secant}
\end{equation}
If $\|\Xi_{\rm lin}\|_\F\le1/8$, then
\begin{equation}
\|\Xi\|_\F\le2\|\Xi_{\rm lin}\|_\F,
\qquad
\|\Xi\|_{\op}\le1/4,
\label{eq:pure-nonlinear-final}
\end{equation}
\end{lemma}
\begin{proof}
From $\widehat\Sigma=\Sigma^{1/2}(I_{2n}+\Xi)\Sigma^{1/2}$ and $\Delta_-=\Psi(\widehat\Sigma)-\Psi(\Sigma)$,
\begin{equation}
\Delta_-=\mathcal A_\Sigma(\Xi)
-\frac18\Sigma^{-1/2}\Xi^2(I_{2n}+\Xi)^{-1}\Sigma^{-1/2}.
\end{equation}
If $\mathcal A_\Sigma(Z)=\Sigma^{-1/2}Y\Sigma^{-1/2}/8$, then in an eigenbasis of $\Sigma$,
$Z_{ij}=Y_{ij}/(1+4s_is_j)$; hence $\|Z\|_\F\le\|Y\|_\F$, proving \cref{eq:pure-secant}.

Next we prove the second claim by contraction and a first-exit argument. Let $r=\|\Xi_{\rm lin}\|_\F\leq \frac{1}{8}$. For $r > 0$, consider the segment $\widehat{C}_-(t) = C_-+t\Delta_-$ for $t\in [0, 1]$. Along this segment, let $\Xi_t$ be the relative error at parameter $t$, thus $\norm{\Xi_t}_\F$ is a continuous function of $t$ with initial value $\norm{\Xi_0}_\F = 0$. Assume that $\norm{\Xi}_\F > 2r$, then there exist first-exit point $t_*\in (0, 1)$ where $\norm{\Xi_{t}}_\F = 2r$ for the first time. since $r\le1/8$, \cref{eq:pure-secant} give a contradiction:
\begin{equation}
r < \norm{\Xi_{t_*}}_\F - t_*\norm{\Xi_{\rm lin}}_\F \leq \|\Xi_{t_*}-t_* \Xi_{\rm lin}\|_\F
\leq \frac{(2r)^2}{1-2r} \leq  \frac{2}{3}r,
\end{equation}
Thus such first-exit point doesn't exist for $r> 0$, therefore satisfying \cref{eq:pure-nonlinear-final}. 
The case $r = 0$ immediately gives $\norm{\Xi}_\F = \norm{\Xi_{\rm lin}}_\F = 0$, also satisfying the two inequalities in \cref{eq:pure-nonlinear-final}.

\end{proof}
Next, we bound the linearized error $\Xi_{\rm lin}$ in terms of the Wishart noise $W=C^{-1/2}(\widehat C-C)C^{-1/2}$.
\begin{lemma}[Heterodyne error propagation on the pure manifold]
\label{lem:pure-W-propagation}
For a real symmetric matrix $\Delta$, a pure covariance $\Sigma$ satisfying $\norm{\Sigma}_{\op} \leq E$, and $C = \Sigma + \frac{1}{2}I_{2n}$, define
\begin{equation}
W = C^{-1/2} \Delta C^{-1/2}, \qquad \Delta_- = P_-(\Delta), \qquad \Xi_{\rm lin} = \mathcal{A}_{\Sigma}^{-1}(\Delta_-), 
\end{equation}
Then
\begin{equation}
\|\Xi_{\rm lin}\|_\F^2
\le8\left(E+\frac12\right)\|W\|_\F^2.
\label{eq:pure-W-propagation}
\end{equation}
\end{lemma}
\begin{proof}
After an orthogonal symplectic change of basis, we can diagonalize the pure covariance $\Sigma$:
\begin{equation}
\Sigma=\frac12\begin{pmatrix}A&0\\0&A^{-1}\end{pmatrix},
\qquad
A=\operatorname{diag}(a_1,\ldots,a_n),
\qquad1\le a_i\le2E.
\end{equation}
the covariance $C=\Sigma+I_{2n}/2$ also becomes diagonal:
\begin{equation}
C=\begin{pmatrix}C_q&0\\0&C_p\end{pmatrix},
\quad
(C_q)_{ii}=u_i\coloneqq \frac{a_i+1}{2},
\quad
(C_p)_{ii}=v_i\coloneqq \frac{a_i+1}{2a_i}.
\end{equation}
In the same basis, express $W$ and $\Delta_- = P_-(\Delta)$ in block form. Since $W, \Delta_-$ are symmetric and $P_-(\Delta_-) = \Delta_-$, we may write, without loss of generality,
\begin{equation}
W=\begin{pmatrix}W_{qq}&W_{qp}\\W_{qp}^\mathsf{T}&W_{pp}\end{pmatrix},
\qquad
\Delta_-=\begin{pmatrix}Q&R\\R&-Q\end{pmatrix}.
\end{equation}
By $\Delta=C^{1/2}WC^{1/2}$, we can solve for the entries of $\Delta_-$ in terms of $W$:
\begin{equation}
Q = \frac{1}{2}(C_q^{1/2} W_{qq} C_q^{1/2} - C_p^{1/2} W_{pp} C_p^{1/2}) \Rightarrow Q_{ij}=\frac12\!\left(\sqrt{u_iu_j}(W_{qq})_{ij}-\sqrt{v_iv_j}(W_{pp})_{ij}\right),
\end{equation}
\begin{equation}
R = \frac{1}{2}(C_q^{1/2} W_{qp} C_p^{1/2} + C_p^{1/2} W_{qp}^\mathsf{T} C_q^{1/2}) \Rightarrow R_{ij}=\frac12\!\left(\sqrt{u_iv_j}(W_{qp})_{ij}+\sqrt{u_jv_i}(W_{qp})_{ji}\right).
\end{equation}
We then express $\Xi_{\rm lin}$ in terms of $\Delta_-$ using the block decomposition $Q$ and $R$:
\begin{equation}
\Xi_{\rm lin}
=\begin{pmatrix}\alpha\circ Q&\beta\circ R\\\beta\circ R&-\alpha\circ Q\end{pmatrix},
\quad
\alpha_{ij}=\frac{4\sqrt{a_ia_j}}{1+a_ia_j},
\quad
\beta_{ij}=\frac{4\sqrt{a_ia_j}}{a_i+a_j}.
\end{equation}
where $\circ$ denotes entrywise multiplication. The coefficients satisfy
\begin{equation}
\alpha_{ij}^2u_iu_j,\ \alpha_{ij}^2v_iv_j\le8,
\qquad
\beta_{ij}^2u_iv_j,\ \beta_{ij}^2u_jv_i\le8\left(E+\frac12\right).
\end{equation}
Summing all entries and using the inequality $(x \pm y)^2 \le 2(x^2 + y^2)$ gives:
\begin{equation}\begin{aligned}
\|\Xi_{\rm lin}\|_\F^2
&=\sum_{ij}\alpha_{ij}^2(Q_{ij}^2+Q_{ji}^2)+\beta_{ij}^2(R_{ij}^2+R_{ji}^2) \\
&\leq \sum_{ij}\alpha_{ij}^2 \left(u_i u_j (W_{qq})_{ij}^2 + v_i v_j (W_{pp})_{ij}^2\right)+ \beta_{ij}^2\left(u_i v_j(W_{qp})_{ij}^2+u_j v_i(W_{qp})_{ji}^2\right) \\
&\le8\sum_{ij}\left((W_{qq})_{ij}^2+(W_{pp})_{ij}^2+2\left(E + \frac{1}{2}\right)(W_{qp})_{ij}^2\right) \\
&\leq 8\left(E+\frac12\right) \|W\|_\F^2.
\end{aligned}\end{equation}
\end{proof}
Finally, we can combine the above lemmas to obtain the sample complexity for learning a pure Gaussian state.
\begin{proof}[Proof of \cref{thm:pure}]
Set $x=\log(5/\delta)$. Applying \cref{lem:pure-W-propagation} and \cref{lem:wishart} gives, with probability at least $1-4e^{-x}$,
\begin{equation}
\|\Xi_{\rm lin}\|_\F \le \sqrt{8(E + 1/2)}\norm{W}_\F
\le\sqrt{8(E+1/2)}\,C_W\sqrt{\frac{d^2+x}{N-1}}.
\end{equation}
Taking $N$ of the order specified in \cref{eq:pure-samples}, with a sufficiently large implied numerical constant, ensures $\norm{\Xi_{\rm lin}}_\F\le1/8$. Then \cref{eq:pure-nonlinear-final} gives $\|\Xi\|_\F\le2\|\Xi_{\rm lin}\|_\F$ and $\|\Xi\|_{\op}\le1/4$.

For the mean, the norm bound in \cref{eq:energy-relative} and the concentration bound in \cref{eq:mean-concentration} imply, except with probability $e^{-x}$,
\begin{equation}
\|\Sigma^{-1/2}(\widehat\mu-\mu)\|_2
\le\sqrt{2E+1}\,\frac{\sqrt d+\sqrt{2x}}{\sqrt N}.
\end{equation}
Using \cref{lem:trace-distance-pure-covariance} and the union bound gives, with probability at least $1-5e^{-x}=1-\delta$,
\begin{equation}\begin{aligned}
\Dtr\bigl(\rho(\mu,\Sigma),\rho(\widehat\mu,\widehat\Sigma)\bigr)
&\leq \frac{1}{2}\norm{\Sigma^{-1/2}(\widehat\mu-\mu)}_2 + \frac{1}{2\sqrt{3}}\norm{\Xi}_\F \\
&= O\left(\sqrt{\frac{E}{N}}(\sqrt{d} + \sqrt{x})\right) + O\left(\sqrt{\frac{E(d^2 + x)}{N}}\right) \\
&= O\left(\sqrt{\frac{E(d^2 + x)}{N}}\right).
\end{aligned}\end{equation}
Taking $d=2n$ and $x=\log(5/\delta)$ and requiring trace distance at most $\varepsilon$ gives \cref{eq:pure-samples}.
\end{proof}
\begin{remark}
\label{rmk:MLE-pure-state-estimator}
The pure-state reconstruction map $\Phi_{\rm pure}$ is closely related to maximum-likelihood estimation over the manifold of pure Gaussian states. The negative log-likelihood of a pure Gaussian state $\rho(\mu,\Sigma)$ given data $R_1, ..., R_N$ is
\begin{equation}
\ell(\mu, \Sigma) = \frac{N}{2}d \log(2\pi) + \frac{N}{2}\log\det(C(\Sigma)) + \frac{1}{2}\sum_{j=1}^N (R_j - \mu)^\mathsf{T} C(\Sigma)^{-1} (R_j - \mu),    
\end{equation}
Optimizing with respect to $\mu$ gives the maximum-likelihood estimate $\mu^* = \widehat{\mu} = \frac{1}{N}\sum_{j=1}^N R_j$. Substituting it into the negative log-likelihood gives
\begin{equation}
    \ell(\widehat{\mu}, \Sigma) = \frac{N}{2}d \log(2\pi) + \frac{N}{2}\log\det(C(\Sigma)) + \frac{N}{2}\Tr(C(\Sigma)^{-1} \widehat{C}_{\rm emp}),
\end{equation}
where $\widehat{C}_{\rm emp} = \frac{1}{N}\sum_{j = 1}^N (R_j - \widehat{\mu}) (R_j - \widehat{\mu})^\mathsf{T}$ is the empirical covariance matrix, which differs from the unbiased sample covariance $\widehat{C}$ by the factor $(N-1)/N$.

It remains to find the pure covariance $\Sigma^*$ that minimizes $\ell(\widehat{\mu}, \Sigma)$. Using a transformation known as the Siegel disk parametrization~\cite{Pantaleoni2026, Chen2026b} or the Cayley transform \cite{Golub1996}, we parametrize the pure covariance $\Sigma$ and the corresponding covariance matrix $C(\Sigma)$ by a symplectically odd parameter $H$:
\begin{equation}
    H = \left(\Sigma - \frac{1}{2}I_{2n}\right)\left(\Sigma + \frac{1}{2}I_{2n}\right)^{-1}, \qquad \Sigma = \frac{1}{2}(I_{2n} + H)(I_{2n} - H)^{-1}, \qquad C(\Sigma) = (I_{2n} - H)^{-1}.
\end{equation}
The purity constraints on $\Sigma$ become linear constraints on $H$, substantially simplifying the optimization. The valid values of $H$ form the set
\begin{equation}
    \mathcal{H}_n = \{H \in \mathbb{R}^{2n \times 2n} : H = H^\mathsf{T}, \qquad H\Omega_n + \Omega_n H = 0, \qquad \norm{H}_{\op} < 1\}.
    \label{eq:H-constraint}
\end{equation}
The maximum-likelihood estimator can be reformulated with $H$ as the parameter:
\begin{equation}
\begin{aligned}
    H^* 
    &= \argmin_{H\in \mathcal{H}_n} \frac{N}{2}\Tr( - \log(I_{2n} - H) + (I_{2n} - H) \widehat{C}_{\rm emp}), \\
    \Sigma^* & = \frac{1}{2}\left(I_{2n} + H^*\right)\left(I_{2n} - H^*\right)^{-1}.
    \label{eq:MLE-objective-H}
\end{aligned}
\end{equation}
Taking the matrix gradient with respect to $H$, first-order optimality requires the derivative at $H^*$ to be orthogonal to the tangent space of $\mathcal{H}_n$, which consists of symmetric, symplectically odd matrices. Therefore,
\begin{equation}
    P_-(\nabla_H \ell)\bigg|_{H=H^*} = \frac{N}{2}P_-\left((I_{2n} - H^*)^{-1} - \widehat{C}_{\rm emp}\right) = 0
    \Rightarrow P_-(C(\Sigma^*)) = P_-(\widehat{C}_{\rm emp}).
\end{equation}
Together with \cref{prop:pure-map}, this gives the maximum-likelihood pure covariance $\Sigma^*$:
\begin{equation}
\Phi_{\rm pure}(P_-(\widehat{C}_{\rm emp})) = \Phi_{\rm pure}(P_-(C(\Sigma^*))) = \Sigma^*.
\end{equation}
Since the objective function in \cref{eq:MLE-objective-H} is strictly convex on $\mathcal{H}_n$, the stationary point is the unique global minimum. Thus, the pure-state reconstruction algorithm agrees with maximum-likelihood estimation over the pure Gaussian manifold, except that it uses the unbiased sample covariance $\widehat{C}$ in place of the empirical covariance $\widehat{C}_{\rm emp}$. These covariances differ by the factor $(N-1)/N$, so the estimators are asymptotically equivalent as $N$ becomes large.
\end{remark}
\subsection{Robustness of the pure estimator to small impurity}
\label{sec:near-pure}
Unlike the nearest-pure-state estimator $\Phi_{\rm agn}$, the pure-state reconstruction $\Phi_{\rm pure}$ does not map a mixed state to its nearest pure state. We show below that when $\rho(\mu, \Sigma)$ has small impurity, the pure-state estimator remains close to the nearest pure state.

Consider a mixed Gaussian input state $\rho(\mu, \Sigma)$, where $\Sigma$ has Williamson decomposition
\begin{equation}
\Sigma=S\left(\frac12I_{2n}+D_{\bar n}\right)S^\mathsf{T},
\qquad
D_{\bar n}\coloneqq \operatorname{diag}(\bar n_1,\ldots,\bar n_n,\bar n_1,\ldots,\bar n_n),
\qquad \bar n_i\ge0,
\label{eq:near-pure-Williamson}
\end{equation}
We now prove that if $\rho$ and its nearest pure state $\rho_\mathrm{p}$ are sufficiently close in trace distance, the pure-state estimator estimates $\rho_{\rm p}$ with small bias.

\begin{theorem}[Near-pure robustness of the pure estimator]
\label{thm:near-pure}
Consider an input state $\rho(\mu, \Sigma)$ with nearest pure state $\rho_{\rm p}$, satisfying the promises $\norm{\Sigma}_{\op}\leq E$ and $\Dtr(\rho, \rho_{\rm p}) \leq \zeta$. For sufficiently small $\zeta$ and a universal constant $c$, the pure-state estimator in \cref{eq:pure-estimator}, applied to data from \cref{eq:near-pure-Williamson}, returns $\widehat{\rho} = \rho(\widehat{\mu}, \widehat{\Sigma})$ satisfying $\Dtr(\rho_\mathrm{p}, \widehat{\rho}) \leq c\zeta + \varepsilon$ with probability at least $1-\delta$, using
\begin{equation}
N=O\!\left(\frac{E}{\varepsilon^2}\left[n^2+\log\frac1\delta\right]\right)  
\label{eq:near-pure-robust-guarantee}
\end{equation}
samples. Consequently, suppose $\zeta\leq b\varepsilon$ for a constant $b$.
\begin{enumerate}
    \item If $b < c^{-1}$, then the sample complexity in \cref{eq:near-pure-robust-guarantee} gives $\Dtr(\rho_\mathrm{p}, \widehat{\rho}) \leq \varepsilon$.
    \item If $b < (1 + c)^{-1}$, then the sample complexity in \cref{eq:near-pure-robust-guarantee} gives $\Dtr(\rho, \widehat{\rho}) \leq \varepsilon$.
\end{enumerate}
\end{theorem}

As in the previous section, we bound the relative covariance estimation error. The linearized error defined in \cref{eq:pure-linearization} now includes a contribution from the difference between $\Sigma$ and $\Sigma_{\rm p}$, in addition to statistical fluctuations.
We define the odd population perturbation and its linearized relative effect around $\Sigma_{\rm p}$ by:
\begin{equation}
\Delta_-^{\rm imp}\coloneqq P_-(\Sigma-\Sigma_{\rm p}),
\qquad
\Xi_{\rm imp}\coloneqq \mathcal A_{\Sigma_{\rm p}}^{-1}(\Delta_-^{\rm imp}),
\label{eq:near-pure-bias-def}
\end{equation}
where $\mathcal A_{\Sigma_{\rm p}}$ is the operator from \cref{eq:pure-linearization}.

\begin{lemma}[Population bias from thermal impurity]
\label{lem:near-pure-bias}

Under \cref{eq:near-pure-Williamson},
\begin{equation}
\|\Xi_{\rm imp}\|_\F\le\eta, \qquad \eta\coloneqq 2\sqrt{2\sum_{i=1}^n\bar n_i^2}.
\label{eq:near-pure-bias}
\end{equation}
\end{lemma}
\begin{proof}
Using the Euler decomposition
\begin{equation}
S=K_1
\begin{pmatrix}A^{1/2}&0\\0&A^{-1/2}\end{pmatrix}K_2,
\qquad A=\operatorname{diag}(a_1,\ldots,a_n),
\end{equation}
with $K_1,K_2$ orthogonal and symplectic, in the $K_1$ frame we have
\begin{equation}
\Sigma_{\rm p}=\frac12\begin{pmatrix}A&0\\0&A^{-1}\end{pmatrix},
\qquad
H\coloneqq \Sigma_{\rm p}^{-1/2}(\Sigma-\Sigma_{\rm p})\Sigma_{\rm p}^{-1/2}
=2K_2D_{\bar n}K_2^\mathsf{T}.
\end{equation}
Thus $\JO{H}=H$ and
\begin{equation}
H=\begin{pmatrix}Q&L\\-L&Q\end{pmatrix},
\qquad Q^\mathsf{T}=Q,\quad L^\mathsf{T}=-L,
\qquad
\|H\|_\F=2\sqrt{2\sum_i\bar n_i^2}\coloneqq \eta.
\end{equation}
A direct block calculation gives
\begin{equation}
(\Delta_-^{\rm imp})_{qq,ij}
=\frac{a_i a_j-1}{4\sqrt{a_i a_j}}Q_{ij},
\qquad
(\Delta_-^{\rm imp})_{qp,ij}
=\frac{a_i-a_j}{4\sqrt{a_i a_j}}L_{ij}.
\end{equation}
Using the entrywise inverse of $\mathcal A_{\Sigma_{\rm p}}$ already obtained in the proof of \cref{lem:pure-W-propagation},
\begin{equation}
\Xi_{\rm imp}=\begin{pmatrix}Z&T\\T&-Z\end{pmatrix},
\qquad
Z_{ij}=\frac{a_i a_j-1}{a_i a_j+1}Q_{ij},
\qquad
T_{ij}=\frac{a_i-a_j}{a_i+a_j}L_{ij}.
\end{equation}
Both scalar multipliers have absolute value at most one, so
\begin{equation}
\|\Xi_{\rm imp}\|_\F^2
=2\|Z\|_\F^2+2\|T\|_\F^2
\le2\|Q\|_\F^2+2\|L\|_\F^2
=\|H\|_\F^2.
\end{equation}
\end{proof}

\begin{lemma}[Statistical fluctuations for mixed inputs]
\label{lem:near-pure-stat-error}
Define $\Xi_{\rm stat}\coloneqq \mathcal A_{\Sigma_{\rm p}}^{-1}\!\left(P_-(\widehat C-C)\right)$, where $\mathcal A_{\Sigma_{\rm p}}$ is defined in \cref{eq:pure-linearization}. Then:
\begin{equation}
\|\Xi_{\rm stat}\|_\F
\le\chi\sqrt{8\left(E+\frac12\right)}\,\|W\|_\F, \qquad \chi\coloneqq 1+2\max_i\bar n_i.
\label{eq:near-pure-stat}
\end{equation}
\end{lemma}
\begin{proof}
By the definitions of $\chi$ and $\frac{1}{2}I_{2n}\preceq \frac{1}{2}I_{2n} + D_{\bar{n}} \preceq \frac{1}{2}\chi I_{2n}$, we have $\Sigma_{\rm p} \preceq \Sigma \preceq \chi \Sigma_{\rm p}$. Define $C_{\rm p} = \Sigma_{\rm p}+I_{2n}/2$, which implies $C_{\rm p}\preceq C\preceq\chi C_{\rm p}$. Applying \cref{lem:pure-W-propagation} with $\Delta \to \widehat{C} - C$ and $\Sigma\to \Sigma_{\rm p}$ gives
\begin{equation}
\|\Xi_{\rm stat}\|_\F \leq \sqrt{8\left(E+\frac12\right)} \norm{C_{\rm p}^{-1/2}(\widehat C-C)C_{\rm p}^{-1/2}}_\F.
\end{equation}
We bound the term $\norm{C_{\rm p}^{-1/2}(\widehat C-C)C_{\rm p}^{-1/2}}_\F$ using $\norm{W}_\F$:
\begin{equation}
\norm{C_{\rm p}^{-1/2}(\widehat C-C)C_{\rm p}^{-1/2}}_\F \leq \norm{C_{\rm p}^{-1/2}C^{1/2}}_{\op}^2 \norm{C^{-1/2}(\widehat C-C)C^{-1/2}}_\F \leq \chi \norm{W}_\F.
\end{equation}
Combining the two inequalities proves \cref{eq:near-pure-stat}.
\end{proof}

Here $\|\Sigma_{\rm p}\|_{\op}\le\|\Sigma\|_{\op}\le E$.  Moreover,
\begin{equation}
C\preceq\chi C_{\rm p}\preceq\chi(1+2E)\Sigma_{\rm p},
\label{eq:near-pure-mean-order}
\end{equation}
because $\Sigma_{\rm p}$ is pure and hence $I_{2n}/2\preceq2E\Sigma_{\rm p}$.

Combining the impurity contribution in \cref{lem:near-pure-bias} with the statistical error in \cref{lem:near-pure-stat-error} gives the final end-to-end bound for applying $\Phi_{\rm pure}$ to a mixed input.

\begin{proof}[Proof of \cref{thm:near-pure}]
Since $P_-(I_{2n}/2)=0$, we decompose the error into contributions from statistical fluctuations and impurity:
\begin{equation}
P_-(\widehat C)-P_-(\Sigma_{\rm p})
=P_-(\Sigma-\Sigma_{\rm p})+P_-(\widehat C-C).
\end{equation}
By linearity of $\mathcal A_{\Sigma_{\rm p}}^{-1}$, the total relative error is 
$\Xi_{\rm lin} = \Xi_{\rm imp}+\Xi_{\rm stat}$. We control the norm of $\Xi_{\rm lin}$ to satisfy the conditions of \cref{lem:pure-nonlinear}. Defining $x= \log(5/\delta)$ and $r_{N,x}\coloneqq C_W\sqrt{\frac{d^2+x}{N-1}}$ and combining \cref{lem:wishart,lem:near-pure-bias,lem:near-pure-stat-error} gives, with probability $1-4e^{-x}$,
\begin{equation}
    \norm{\Xi_{\rm lin}}_{\rm op} \leq \norm{\Xi_{\rm lin}}_\F\leq \norm{\Xi_{\rm imp}}_{\rm F} + \norm{\Xi_{\rm stat}}_{\rm F} \leq \eta + \chi\sqrt{8\left(E+\frac12\right)}\norm{W}_{F} \leq \eta + \chi\sqrt{8\left(E+\frac12\right)} r_{N, x}.
    \label{eq:near-pure-xi-threshold}
\end{equation}
For sufficiently small $\eta$, for example $\eta \leq  \frac{\sqrt{2}}{16}$, we have $\frac{1}{8} - \eta > 0$. Taking $N = O(\chi ^2E(d^2 + x))$ therefore ensures that the bound in \cref{eq:near-pure-xi-threshold} is at most $1/8$.

For the mean, we use the inequality
\begin{equation}
C = \Sigma + I_{2n}/2\preceq\chi \Sigma_{\rm p} + I_{2n}/2\preceq\chi(1+2E)\Sigma_{\rm p}.
\end{equation}
The mean concentration inequality in \cref{eq:mean-concentration} then implies, with probability $1 - e^{-x}$,
\begin{equation}
\|\Sigma_{\rm p}^{-1/2}(\widehat\mu-\mu)\|_2 \leq \norm{\Sigma_{\rm p}^{-1/2}C^{1/2}}_{\op}\norm{C^{-1/2}(\widehat{\mu} - \mu)}_2
\le\sqrt{\chi(1+2E)}\,
\frac{\sqrt d+\sqrt{2x}}{\sqrt N}.
\end{equation}

Applying \cref{lem:trace-distance-pure-covariance} gives the final trace-distance bound:
\begin{equation}
\begin{aligned}
\Dtr\bigl(\rho(\mu,\Sigma_{\rm p}),\rho(\widehat\mu,\widehat\Sigma)\bigr)
&\leq \frac{1}{2}\norm{\Sigma^{-1/2}_{\rm p}(\widehat\mu-\mu)}_2 + \frac{1}{2\sqrt{3}}\norm{\Xi}_\F \\
&\leq \frac{1}{2}\norm{\Sigma^{-1/2}_{\rm p}(\widehat\mu-\mu)}_2 + \frac{1}{\sqrt{3}}\norm{\Xi_{\rm lin}}_\F\\
&= \frac{1}{\sqrt{3}}\eta + O\left(\sqrt{\frac{\chi E}{N}}(\sqrt{d} + \sqrt{x})\right) + O\left(\sqrt{\frac{\chi ^2 E(d^2 + x)}{N}}\right) \\
&= \frac{1}{\sqrt{3}}\eta + O\left(\sqrt{\frac{\chi ^2E(d^2 + x)}{N}}\right).
\label{eq:near-pure-kappa-dependent-trace-bound}
\end{aligned}
\end{equation}
Finally, we control both $\eta \leq \frac{\sqrt{2}}{16}$ and $\chi$ in terms of $\zeta$. By \cref{lem:principle_eigenstate_gaussian}, $\zeta \geq 1 - \prod_{j = 1}^{n} \frac{1}{(1 + \bar{n}_j)}$, so we bound functions of $\bar{n}$ using $\zeta$:
\begin{equation}
\sqrt{\sum_{j=1}^{n} \bar{n}_j^2} \leq \sum_{j=1}^{n} \bar{n}_j \leq  \prod_{j = 1}^{n}(1 + \bar{n}_j) - 1 \leq  \frac{\zeta}{1 - \zeta}, \qquad
(1 + \bar{n}_{\max}) \leq \prod_{j = 1}^{n}(1 + \bar{n}_j) \leq  \frac{1}{1 - \zeta}.
\end{equation}
Hence, $\eta$ and $\chi$ can be bounded by:
\begin{equation}
\eta \leq \frac{2\sqrt{2} \zeta}{(1 - \zeta)}, \qquad \chi \leq \frac{1 + \zeta}{1 - \zeta}.
\end{equation}
Taking $\zeta \leq \frac{1}{33}$ gives $\eta \leq  \frac{33\sqrt{2}}{16}\zeta \leq \frac{\sqrt{2}}{16}$ and $\chi \leq  \frac{17}{16}= O(1)$. Substituting $d = 2n$, $x = \log(5/\delta)$, and $\chi = O(1)$ into \cref{eq:near-pure-kappa-dependent-trace-bound} gives
\begin{equation}
    \Dtr\bigl(\rho(\mu,\Sigma_{\rm p}),\rho(\widehat\mu,\widehat\Sigma)\bigr) \leq \frac{11\sqrt{6}}{16}\zeta +O\!\left(\sqrt{\frac{E[n^2+\log(1/\delta)]}{N}}\right).
\end{equation}
Let $c = \frac{11\sqrt{6}}{16}$. Taking $N$ to have the order specified in \cref{eq:near-pure-robust-guarantee} gives $\Dtr(\rho_{\mathrm{p}}, \widehat{\rho})\leq c\zeta + \varepsilon$.

Now suppose $\zeta \leq b\varepsilon$ for a fixed constant $b$, and let the target statistical precision be $\varepsilon'$. By \cref{eq:near-pure-robust-guarantee}, $N = O\!\left(\frac{E}{\varepsilon'^2}\left[n^2+\log\frac1\delta\right]\right)$ samples give $\Dtr(\rho_{\mathrm{p}}, \widehat{\rho}) \leq c\zeta + \varepsilon'$. Consequently,
\begin{equation}
\Dtr(\rho_\mathrm{p}, \widehat{\rho})\leq c\zeta + \varepsilon' \leq  bc \varepsilon + \varepsilon'.
\end{equation}
Thus, for a constant $b< c^{-1}$, setting $\varepsilon' = (1 - bc)\varepsilon$ and taking the sample complexity in \cref{eq:near-pure-robust-guarantee} gives $\Dtr(\rho_{\mathrm{p}}, \widehat{\rho})\leq \varepsilon$. Similarly, for $\Dtr(\rho, \widehat{\rho})$, we have
\begin{equation}
\Dtr(\rho, \widehat{\rho}) \leq \Dtr(\rho, \rho_{\mathrm{p}}) + \Dtr(\rho_\mathrm{p}, \widehat{\rho}) \leq (1 + c)\zeta + \varepsilon'\leq (1 + c)b\varepsilon + \varepsilon'.
\end{equation}
Thus, for a constant $b< (1 + c)^{-1}$, setting $\varepsilon' = (1 - b(1 + c))\varepsilon$ and taking the same sample complexity in \cref{eq:near-pure-robust-guarantee} gives $\Dtr(\rho, \widehat{\rho})\leq \varepsilon$.
\end{proof}

\bibliographystyle{alpha}
\bibliography{refs}
\end{document}